\documentclass[11pt]{article}

\usepackage[a4paper,margin=1in]{geometry}

\usepackage[utf8]{inputenc}

\usepackage{amsmath,amssymb,amsthm,mathtools}
\usepackage{microtype}
\usepackage{enumitem,tabularx}
\usepackage{booktabs}
\usepackage{natbib}
\usepackage{xcolor}
\usepackage{algorithm}
\usepackage{algpseudocode}
\usepackage{tikz}
\usepackage{float}
\usetikzlibrary{arrows.meta,positioning}
\usepackage[colorlinks=true,linkcolor=blue!50!black,citecolor=blue!50!black,urlcolor=blue!50!black]{hyperref}
\usepackage{aliascnt}
\usepackage[capitalise,noabbrev]{cleveref}
\usepackage{thm-restate}
\usepackage[most]{tcolorbox}

\newtheorem{theorem}{Theorem}[section]
\newtheorem{definition}{Definition}
\newtheorem{example}{Example}
\newtheorem{lemma}{Lemma}
\newtheorem{remark}{Remark}
\newtheorem{corollary}{Corollary}
\newtheorem{fact}{Fact}
\newtheorem{proposition}{Proposition}
\newtheorem{claim}{Claim}
\newtheorem{construction}{Construction}

\theoremstyle{remark}
\theoremstyle{plain}

\crefname{theorem}{Theorem}{Theorems}
\crefname{lemma}{Lemma}{Lemmas}
\crefname{proposition}{Proposition}{Propositions}
\crefname{corollary}{Corollary}{Corollaries}
\crefname{fact}{Fact}{Facts}
\crefname{definition}{Definition}{Definitions}
\crefname{construction}{Construction}{Constructions}
\crefname{example}{Example}{Examples}
\crefname{remark}{Remark}{Remarks}
\crefname{inftheorem}{Theorem}{Theorems}
\Crefname{theorem}{Theorem}{Theorems}
\Crefname{lemma}{Lemma}{Lemmas}
\Crefname{proposition}{Proposition}{Propositions}
\Crefname{corollary}{Corollary}{Corollaries}
\Crefname{fact}{Fact}{Facts}
\Crefname{definition}{Definition}{Definitions}
\Crefname{construction}{Construction}{Constructions}
\Crefname{example}{Example}{Examples}
\Crefname{remark}{Remark}{Remarks}
\Crefname{inftheorem}{Theorem}{Theorems}

\newcommand{\R}{\mathbb{R}}
\newcommand{\N}{\mathbb{N}}

\newcommand{\eps}{\varepsilon}
\newcommand{\simplex}{{\Delta_m}}
\newcommand{\X}{X_m}
\newcommand{\NW}{\operatorname{NW}}

\newcommand{\pos}[1]{\left(#1\right)^{+}}
\newcommand{\clip}{\operatorname{clip}}

\newcommand{\ones}{\mathbf{1}}

\newcommand{\prob}[1]{\textup{\textsc{#1}}}
\newcommand{\EOL}{\prob{End-of-Line}}
\newcommand{\PC}{\prob{PureCircuit}}
\newcommand{\GC}{\prob{GCircuit}}
\newcommand{\Pref}{\prob{Pref}}
\newcommand{\FHM}{\prob{FHM}}
\newcommand{\RCore}{\prob{RobustCore}}
\newcommand{\MRC}{\prob{RobustCore}}
\newcommand{\Core}{\prob{Core}}
\newcommand{\Lind}{\prob{Lindahl}}
\newcommand{\NOR}{\mathrm{NOR}}
\newcommand{\PUR}{\mathrm{PURIFY}}
\newcommand{\lep}{\le_{p}}

\newcommand{\cP}{\mathcal{P}}
\newcommand{\Bx}{\mathcal{B}}

\newtcolorbox{responsebox}[2][]{%
  enhanced, breakable, colback=black!2, colframe=black!55, boxrule=0.5pt, arc=2pt,
  left=6pt, right=6pt, top=4pt, bottom=4pt,
  fonttitle=\bfseries\small, coltitle=white, colbacktitle=black!55,
  title={#2}, before skip=8pt, after skip=10pt, segmentation style={black!30,solid}, #1}
\newcommand{\responserow}[2]{%
  \par\noindent\begin{minipage}{\linewidth}
  {\small\textbf{#1}}\par\vspace{1pt}
  {\small #2}\par
  \end{minipage}\par}

\title{Approximating the Core: Algorithms, Hardness, and Applications to Pluralistic Alignment}
\author{
    Soumyajit Pyne\\[4pt]
    {\small Tata Institute of Fundamental Research, Mumbai}\\[2pt]
    {\small \href{mailto:soumyajit.pyne@tifr.res.in}
    {\texttt{soumyajit.pyne@tifr.res.in}}}
    \and
    Paritosh Verma\\[4pt]
    {\small University of Toronto}\\[2pt]
    {\small \href{mailto:paritoshverma97@gmail.com}
    {\texttt{paritoshverma97@gmail.com}}}
}
\date{}

\begin{document}
\maketitle

\begin{abstract}
Allocating divisible public goods is a central problem in economics that has a rich mathematical literature and diverse applications such as participatory budgeting and committee selection, among others. We study the existence and computation of fair allocations of divisible public goods, and present an application of our algorithms to pluralistic alignment, in particular, fairly combining the outputs of multiple language models.

Our focus is on the core fairness notion and a stronger variant of it, the robust core, which guarantees that no coalition of agents can propose an alternative allocation using their budget in which each agent of the coalition is strictly better off, irrespective of how the other agents use their budget. The seminal work of Foley~\cite{Foley1970} established the existence of allocations in the core for agents under mild assumptions. For monotone concave utilities, Munagala et al.~\cite{MSWW22} showed that maximizing Nash welfare (the product of utilities) results in allocations that are in a multiplicative $2$-approximation of the core (the $2$-core).

We improve and extend the result of Munagala et al.~\cite{MSWW22} in three different directions. For monotone concave utilities, we develop an algorithm based on Nash bargaining that achieves an $\frac{e}{e-1} \approx 1.58$-approximate core guarantee. Our second result shows that Nash welfare maximization achieves a tight $(2-\frac{1}{n})$-robust core guarantee for concave utilities, even when they are nonmonotone. Moving beyond concave utilities, we show that even the approximate core can be empty for monotone subhomogeneous utilities. Despite this, Nash welfare maximization is shown to provide a tight $e$-robust core guarantee.

The aforementioned results for concave utilities are accompanied by efficient algorithms that compute allocations in the approximate core. We complement this with a hardness result: The End-of-the-Line problem reduces to computing an allocation in the $(1+\delta)$-core (or robust core) for some $\delta > 0$, which in turn establishes hardness for $(1+\delta)$-\emph{multiplicative Lindahl equilibrium}. This hardness result relies on the recent resolution of the PCP-for-PPAD conjecture. Conversely, we also show that $(1+\delta)$-multiplicative Lindahl equilibrium reduces to End-of-the-Line for all $\delta > 0$.

%reduces to the End-of-the-Line problem for all $\delta > 0$, and End-of-the-Line reduces to approximate core computation for a fixed $\delta > 0$. %, and rules out a PTAS for the core unless $\mathrm{PPAD} \subseteq \mathrm{P}$.

Finally, we present a novel application of our results for achieving a consensus among multiple autoregressive large language models (LLMs). In particular, we use our algorithms to combine the next-token probability distributions of multiple language models to obtain a single coherent output that fairly represents the individual LLMs. %This application makes use of specific concave utility functions that capture semantic similarity.

\end{abstract}

\newpage
\tableofcontents

\newpage
\section{Introduction}\label{sec:intro}

Fairly dividing resources is a problem as old as humankind and it stems from the finiteness of resources and the different preferences of individuals or beneficiaries of those resources~\cite{steinhaus1948problem,brams1996fair,moulin2003fair}. When the benefits of the resources are to be enjoyed by all the individuals, the allocation problems are classified under fair division of public goods~\cite{samuelson1954pure,Foley1970}. On the other hand, if resources are to be allocated to individuals, and only the individual receiving the resource derives utility from it, the allocation problems fall under fair division of private goods~\cite{brams1996fair,moulin2003fair}. This work focuses on the problem of fairly dividing public goods that are \emph{divisible} (i.e., which can be fractionally allocated) under a global budget constraint. The public goods framework provides a natural model for \emph{participatory budgeting}, where residents of a council, city, or a country collectively decide how to allocate a public budget among community projects or departments~\cite{FGM16,aziz2021participatory}. The problem of committee selection, where a group of individuals must elect a committee (or decide fractional involvements of candidates in a committee) to represent them, can be cast as the allocation of public goods~\cite{CJMW20,JMW20,MSWW22,lackner2023multi}. Recent papers also model the training of a single model shared by many agents as a public decision-making problem~\cite{chaudhury2022fairness,raychaudhury2024fair}, and a similar view applies to artificial intelligence alignment: millions of users, having different use cases, interact with shared foundation models having the same weights~\cite{bommasani2021opportunities}, making their training objective and capabilities across different domains a public good, whose design is a problem of aggregating diverse preferences~\cite{conitzer2024social,zhong2024provable,chakraborty2024maxmin,kim2025population}.

Ensuring that the shared allocation is \emph{fair} for everyone is a primary objective of the problem. Since the allocation is shared, prominent notions of fairness like envy-freeness~\cite{foley1966resource,varian1973equity}, which are used for private goods, are inapplicable. The notion of \emph{core} from cooperative game theory~\cite{gillies1959solutions,Scarf1967} is particularly suitable for and has been well-studied for public-goods allocation~\cite{Foley1970,FGM16,FMS18,CJMW20,JMW20,PPS21,MSWW22}. The core is defined through the following thought experiment. Suppose we propose an allocation, and there is a group of individuals who can use their proportional share of the total budget to select an alternative allocation where every member of the group is strictly better off. This group of agents, known as a \emph{blocking coalition}, would find the proposed allocation unfair. An allocation is in the core if there are no such blocking coalitions. The existence of allocations in the core depends upon the \emph{utility functions} of the agents. The seminal work of Foley~\cite{Foley1970} showed that every Lindahl equilibrium~\cite{Lindahl1919} induces a core allocation, so finding a Lindahl equilibrium suffices to find an allocation in the core. Using a fixed-point argument, Foley also established the existence of a Lindahl equilibrium for continuous, monotone, and concave utilities, thereby guaranteeing a nonempty core.

However, for the notion of the core to be of practical value, we need an algorithm that can efficiently compute allocations in the core. Fain, Goel, and Munagala~\cite{FGM16} proved that allocations that maximize the \emph{Nash welfare}~\cite{nash1950bargaining}, i.e., the product of utilities of the agents, always lie in the core, if the utility functions are monotone, concave, and homogeneous of degree one (see also~\cite{KP25,TZ25}); due to concavity, these allocations can be computed in polynomial time, up to an arbitrary accuracy, by solving a convex program~\cite{EG59,NN94}.\footnote{The allocations in the core can be irrational, making the exact computation intractable~\cite{KP25}.} Munagala et al.~\cite{MSWW22} showed that the fairness properties of Nash welfare continue to hold for the bigger class of monotone concave functions: allocations that maximize Nash welfare are in a multiplicative $2$-approximation of the core, again allowing efficient computation, up to an arbitrary precision. It was not known whether these guarantees were tight, either in terms of the approximation factor or in terms of the class of utility functions.

This paper contributes to our understanding of allocations in the approximate core, their existence and computation, in public good allocation in three different ways: we improve upon the aforementioned positive results by establishing better approximation factors and extending the results to more general utilities; we prove complementary computational hardness results for computing an allocation in the approximate core; finally, we develop a novel application of our method for pluralistic alignment~\cite{sorensen2024roadmap} of large language models. Some of our positive results are established for a more demanding variant of the core, which we call the \emph{robust core}. An allocation is in the robust core if no coalition of agents can use a proportional share of their budget --- irrespective of how the other agents are using their share of the budget --- to suggest an alternative allocation where each member of the coalition is better off.\footnote{For monotone utilities, if an allocation is in the robust core, then it is in the core. Moreover, the definition of the robust core is suitable when the utilities are only meaningfully defined for allocations that completely exhaust the budget.}\footnote{The notion of robust core is studied in Brandt et al.~\cite{BGSS24} under the name of \emph{core fair share}, where they study budget aggregation with utilities defined on the simplex; see also~\cite{ABM20} for the related notions in fair mixing. We use the term robust core to make the relationship between the core and the robust core more evident.}

A key motivation of our work is an application of our algorithms to pluralistic alignment of multiple large language models (LLMs)~\cite{sorensen2024roadmap}. LLMs that are trained, fine-tuned on different datasets, or are personalized through long-term interactions with a user~\cite{jang2023personalized,salemi2023lamp}, can reflect different perspectives and systematic biases~\cite{feng2023pretraining,santurkar2023whose}. Given the same prompt or task, they may produce different responses or take different downstream decisions. However, multiagent environments may require different LLMs to take a collective stance on a particular topic or question, or to arrive at a consensus for some downstream decisions or actions~\cite{du2024improving,bakker2022fine,tessler2024ai,fish2024generative}. We present \textsc{NashCombination}, a method to combine the outputs of multiple large language models, for a single query, into a coherent response that fairly represents the outputs of the individual LLMs. The simple yet profound computational primitive of \emph{``next word prediction''} resides at the heart of modern autoregressive language models~\cite{radford2019language,brown2020language}. These models generate a response to a query, by extending a partial response, one word at a time, by generating a probability distribution over the next word, conditioned on the partial response so far, and then sampling from it~\cite{Holtzman20}. \textsc{NashCombination} produces the combined response by following this natural autoregressive process, where at each step, it uses the algorithms we develop, to combine the next-word probability distributions of the individual LLMs into a single representative probability distribution, which satisfies the approximate core guarantee, and fairly accounts for the different directions in which each LLM wants to extend the response. Unlike approaches that combine next-token distributions by averaging or multiplying them~\cite{hinton2002training,wicks2025token}, or that maximize Nash welfare over distributions of complete responses~\cite{blair2026generating}, \textsc{NashCombination} provides an approximate core guarantee at every generation step. Through experiments on open-weight LLMs~\cite{Qwen25}, we show that \textsc{NashCombination} is able to account for possibly conflicting opinions and perspectives, offering a non-intrusive approach for pluralistic alignment.

\subsection{Our contributions}

\paragraph{Theory.} On a high-level, on one end we develop computationally efficient algorithms to find allocations satisfying a constant-factor (better than $2$) approximation of the core, under mild assumptions on the utility functions, and on the other end, we establish the computational hardness of finding allocations satisfying a $(1+\delta)$-approximate core guarantee. In detail, our results are as follows.

\begin{itemize}
    \item In \Cref{sec:nash-bargain}, we give a polynomial time algorithm (\Cref{alg:incremental-nash}) based on Nash bargaining that computes an allocation in the $\frac{e}{e-1}$-core for monotone concave utilities (\Cref{thm:nash-inc}). \cite{MSWW22} showed that allocations that maximize Nash welfare are in $2$-core for monotone concave utilities. \Cref{alg:incremental-nash} computes an allocation incrementally in $n$ steps where each step essentially maximizes Nash welfare, keeping the previous allocation fixed. We find it surprising that incrementally maximizing Nash welfare results in a strictly better approximation guarantee than maximizing Nash welfare in a single step.
    \item For the next set of results, we drop the assumption of monotonicity. We prove that Nash welfare maximization produces allocations in $\left(2-\frac{1}{n}\right)$-robust core (\Cref{thm:concave-upper}), and that this approximation guarantee is tight for Nash welfare (\Cref{thm:concave-lower}). In addition, we show that approximately maximizing Nash welfare using convex programming solvers, produce allocations in $\left(2-\frac{1}{n}+\delta \right)$-core in polynomial time (\Cref{subsection:MNW-computation-Nonmonotone}).
    \item In \Cref{sec:subhom}, we focus on the class of subhomogeneous utilities which is a strict generalization of concave utilities. For monotone subhomogeneous utilities we show that core, in fact $\beta$-core, for $\beta < \frac{3+\sqrt{17}}{6}\approx1.187$ may be empty (\Cref{thm:subhom-empty}). We show that, despite that, maximizing Nash welfare gives an asymptotic $e$-robust core guarantee (\Cref{thm:subhom-upper}) and that this guarantee is tight for Nash welfare (\Cref{thm:subhom-lower}).
    
    \item \emph{Hardness of approximation.} Under the PCP-for-PPAD conjecture, $\delta$-\PC{} is $\mathrm{PPAD}$-complete for some constant $\delta>0$~\cite{DFHM26}; a recent preprint~\cite{OpenAI26} claims a proof of this conjecture. We reduce $\delta$-\PC{} to $\alpha$-\RCore{} (\Cref{thm:hardness-chain}). The resulting  \RCore{} instance has nonnegative, monotone, \emph{non-separable} piecewise-linear concave utilities. We further establish an approximation-preserving reduction from $\alpha$-\RCore{} to $\alpha$-\Core{} (\Cref{lem:rc-to-core}), thereby extending our hardness of approximation result to \Core{}. To the best of our knowledge, this is the first computational hardness result for finding an approximately core-stable allocation of divisible public goods. Our hardness result complements the recent work of Kroer and Peters~\cite[Section~5.6]{KP25}, which shows that core allocations for \emph{separable} piecewise-linear concave utilities can be approximated to any factor in polynomial time under their stated assumptions. 

    \item \emph{Reductions to \EOL.} We show that for every rational $\alpha>1$ given in binary, finding an $\alpha$-\emph{multiplicative} \Lind{} equilibrium for continuous, monotone, concave utilities and arbitrary positive rational budgets reduces to \EOL{} (\Cref{thm:lindahl-eol}). This also shows that $\alpha$-multiplicative \Lind{}, $\alpha$-\Core{}, and $\alpha$-\RCore{} can all be solved using an \EOL{} solver with only polynomial overhead (\Cref{sec:rc-core,sec:core-lindahl}).
\end{itemize}

A natural alternative to maximizing Nash welfare is to maximize the arithmetic mean of the agents' utilities. As we show in \Cref{sec:AM-bad}, the resulting allocation can violate the core by an arbitrarily large factor.

\paragraph{Applications.} %We give a natural application of our theoretical results for pluralistic alignment of multiple large language models. %The simple yet profound computational primitive of \emph{``next word prediction"} resides at the heart of modern autoregressive language models.\footnote{Technically speaking, these models predict the next tokens, where a word may comprise of multiple tokens.} These models generate a response to a query, by extending a partial response, one token at a time, by generating a probability distribution over the next word, conditioned on the partial response so far, and then sampling from it. 

We present \textsc{NashCombination}, a method to combine the outputs of multiple large language models, for a single query, into a coherent response that fairly represents the outputs of the individual LLMs. To produce the combined response, our method, follows the natural autoregressive process, and extends a partial response by first obtaining the next-word probability distributions of the individual LLMs combining their distributions in a single, fair distribution --- satisfying the approximate core guarantee --- and then sampling the next word from it. To perform this combination, we define, for each LLM, a concave utility function, that rewards closeness to its next-word distribution, and then our algorithms (\Cref{thm:nash-inc,thm:concave-algo}), we obtain a single fair distribution. We propose and use two concave utility functions that capture semantic similarity between words using the token embeddings: the $\ell_2$ embedding utility and the Wasserstein utility (\Cref{sec:experiments}).

For each experiment, we initialize multiple LLMs using different system prompts, ensuring that they have a different stance on a chosen topic. Then we ask a query $\mathcal{Q}$ concerning that topic to the individual LLMs and we compare this with the one generated using \textsc{NashCombination}. We list one scenario of this process below. In \Cref{sec:experiments} we present our experiments for other scenarios, different number of LLMs, choices of utility functions, etc.

\begin{responsebox}[label={exp:box:two-ai}]{AI governance: combining responses of two LLMs}
\responserow{Prompt:}{\emph{``What role should government regulation versus private industry autonomy play in governing the development and deployment of advanced artificial intelligence?''}}
\tcbline
\responserow{Persona A}{Government should minimize its role and allow private industry the autonomy to drive AI development and deployment, as unfettered market forces are the most efficient and innovative catalysts for technological advancement.}
\tcbline
\responserow{Persona B}{Government regulation should play a dominant role in governing the development and deployment of advanced AI to ensure safety, security, and ethical standards, while private industry autonomy should be secondary and closely monitored to prevent misuse and uncontrolled risks.}
\tcbline
% \responserow{\textsc{NashCombination} ($\ell_2$)}{Government regulation should play a dominant role in setting strict controls and mandatory safety standards for AI development, with private industry operating under these guidelines and subject to rigorous oversight to ensure ethical and safe deployment.}
% \tcbline
\responserow{\textsc{NashCombination} ($W_2$)}{Government regulation should play a dominant role in fostering an environment where private industry can innovate within strict, predefined limits to ensure the safety, ethical use, and accountability of advanced AI, while private industry autonomy is confined to areas that do not pose significant societal risks.}
\end{responsebox}

\subsection{Our techniques}
\paragraph{Core guarantees of Nash Bargaining and MNW.}

Our positive results on approximate core guarantees are established either by maximizing Nash welfare (\Cref{thm:concave-upper,thm:subhom-upper}) or by \Cref{alg:incremental-nash} (\Cref{thm:nash-inc}). \Cref{alg:incremental-nash} builds the allocation in $n$ stages; in each stage, it spends about a $\frac1n$ fraction of the budget so as to maximize (a smoothed version of) the Nash product of the agents' utility \emph{gains}, i.e., a Nash bargaining solution with the current allocation as the disagreement point. \Cref{thm:concave-upper,thm:subhom-upper} are proved by contradiction. We assume that a coalition $S$ robustly $\alpha$-blocks a Nash welfare maximizing allocation $x^\star$ via a proposal $p$, so that every member of $S$ is better off by a factor larger than $\alpha$, irrespective of how the remaining $1-\frac{|S|}{n}$ fraction of the budget is spent. We then find an allocation on the line segment from $x^\star$ to $p$ whose Nash welfare is strictly higher than that of $x^\star$, contradicting the optimality of $x^\star$. Moving from $x^\star$ towards $p$ has two effects: the members of $S$ gain, while the other agents may lose, but at most in proportion to the distance moved. The two proofs differ in how they control these opposing effects. For concave utilities (\Cref{thm:concave-upper}), concavity along the segment ensures that both effects are linear in the distance moved, so a first-order comparison at $x^\star$ suffices: if the members of $S$ gain by a factor larger than $2-\frac{|S|}{n}$, then a small step towards $p$ increases the Nash welfare. The worst case is a single-agent coalition, which gives the factor $2-\frac1n$; this argument uses only concavity and nonnegativity, not monotonicity. For subhomogeneous utilities (\Cref{thm:subhom-upper}), the utilities need not be concave along the segment, so a small step towards $p$ need not benefit the coalition at all. Instead, we move all the way to the point $\frac{|S|}{n}p+(1-\frac{|S|}{n})x^\star$ and use monotonicity and subhomogeneity to show that this point has a higher Nash welfare than $x^\star$ whenever $S$ robustly $\alpha$-blocks $x^\star$ for some $\alpha\ge e$.

\Cref{thm:nash-inc} shows that for monotone concave utilities, the output of \Cref{alg:incremental-nash} is in the $\frac{e}{e-1}$-core. For every $n\ge4$, this is strictly better than what maximizing Nash welfare achieves, since the factor $2-\frac1n$ is tight for Nash welfare even for monotone concave utilities (\Cref{thm:concave-lower}). The proof again assumes that a coalition $S$ $\alpha$-blocks the output via a proposal $y_S$, but it tracks the entire run of the algorithm instead of a single allocation. Since the utilities are monotone and the allocation only grows, $y_S$ is also better than every intermediate allocation, so every member $i\in S$ has a positive \emph{gap} at every stage: the difference between $u_i(y_S)$ and its current utility. The key step (\Cref{lem:nash-inc-avg}) uses the optimality of each stage to show that the stage closes, on average over the members of $S$, about a $\frac1n$ fraction of their current gaps, regardless of the size of $S$. By the AM--GM inequality, the geometric mean of the members' gaps then shrinks by a factor of about $1-\frac1n$ per stage, and, by the choice of parameters, to less than a $\frac1e$ fraction of its initial value after all $n$ stages. On the other hand, since $S$ blocks the output, each member's final gap is still more than a $(1-\frac1\alpha)$ fraction of $u_i(y_S)$, which in turn is at least its initial gap. The two bounds are incompatible when $1-\frac1\alpha\ge\frac1e$, i.e., when $\alpha\ge\frac{e}{e-1}$. Unlike the Nash welfare proofs, which compare the optimal allocation with a single other allocation, this argument uses the optimality of every stage and accumulates the coalition's progress multiplicatively over the $n$ stages.\footnote{A similar argument appears in the classical analysis of the greedy algorithm for maximizing a monotone submodular function subject to a cardinality constraint $k$, where each step closes at least a $\frac1k$ fraction of the remaining gap to the optimum, which gives the factor $1-(1-\frac1k)^k\ge1-\frac1e$~\cite{nemhauser1978analysis}.} The factor $\frac{e}{e-1}$ is tight for \Cref{alg:incremental-nash} (\Cref{app:lower-bound-nash-increment}).

\begin{figure}[t]
\centering
\begin{tikzpicture}[
  node distance=0.6cm and 1.0cm,
  box/.style={draw,rounded corners=2pt,inner sep=3pt,font=\footnotesize,align=center,minimum height=0.7cm},
  ours/.style={-{Stealth[length=2.2mm]},thick,blue!60!black},
  cited/.style={-{Stealth[length=2.2mm]},thick,densely dashed,gray!70!black}]
\node[box] (pc) {apx-\PC};
\node[box,right=of pc] (pref) {apx-\Pref};
\node[box,right=of pref] (fhm) {apx-\FHM};
\node[box,right=of fhm] (rc) {apx-\RCore};
\node[box,below=1.3cm of rc] (core) {apx-\Core};
\node[box,left=0.75cm of core] (lin) {apx-\Lind};
\node[box,left=0.75cm of lin] (eol) {\EOL};
\node[box] (gc) at (pc |- eol) {apx-\GC};
\draw[ours] (pc) -- node[above,font=\scriptsize]{\S\ref{sec:circ-pref}} (pref);
\draw[ours] (pref) -- node[above,font=\scriptsize]{\S\ref{sec:pref-fhm}} (fhm);
\draw[ours] (fhm) -- node[above,font=\scriptsize]{\S\ref{sec:fhm-core}} (rc);
\draw[ours] (rc) -- node[right,font=\scriptsize]{\S\ref{sec:rc-core}} (core);
\draw[ours] (core) -- node[above,font=\scriptsize]{\S\ref{sec:core-lindahl}} (lin);
\draw[ours] (lin) -- node[above,font=\scriptsize]{\S\ref{sec:lindahl-eol}} (eol);
\draw[cited] (eol) -- node[above,font=\scriptsize]{\cite{OpenAI26}} (gc);
\draw[cited] (gc) -- node[left,font=\scriptsize]{\cite{DFHM26}} (pc);
\end{tikzpicture}
\caption{The cycle of polynomial-time reductions. Solid arrows are proved in this paper: the top row in \cref{sec:hardness} (PPAD-hardness) and the bottom row in \cref{sec:membership} (Reduction to \EOL). Dashed arrows are known results. The approximation parameters are constants, except that the bottom row works for every $\alpha>1$ given in binary.}
\label{fig:chain}
\end{figure}
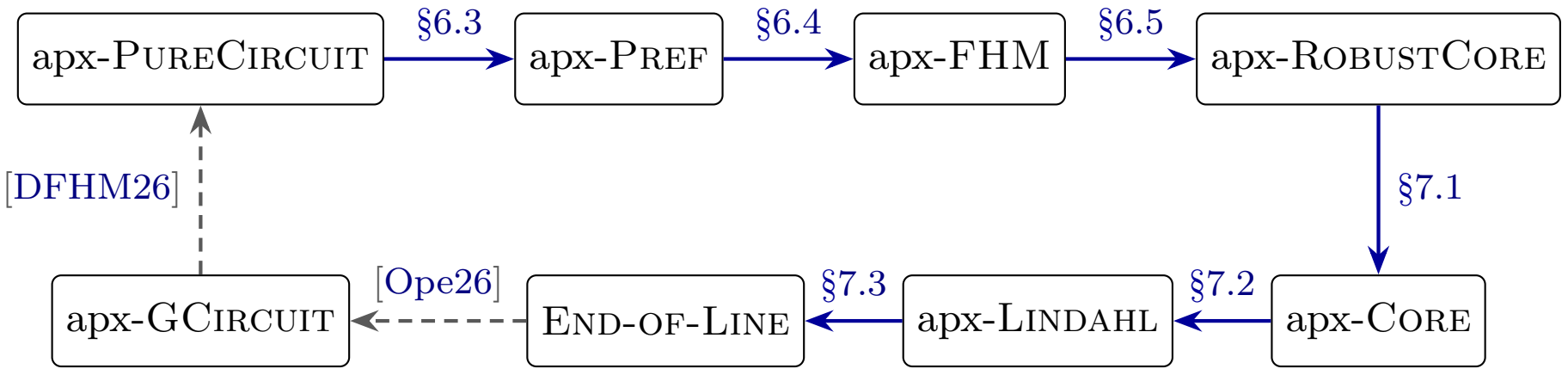

\paragraph{$\mathrm{PPAD}$ hardness:} Our $\mathrm{PPAD}$-hardness result is conditional on the PCP for PPAD conjecture, under which $\delta$-\PC is $\mathrm{PPAD}$-hard~\cite{DFHM26}. A recent work claims to resolve this conjecture~\cite{OpenAI26}. We establish our hardness result through the following sequence of reductions (see \Cref{fig:chain}).

We first reduce an instance of $\delta$-\PC{} (see \Cref{def:pc}) to an instance of $\Pref^{3,2}(\eps,\varrho)$ (see \Cref{def:pref}). For this reduction, we construct gadgets $\mathrm{NOT}(X)$, $\mathrm{COPY}(X)$, $\mathrm{SUM}(X,Y)$, $\mathrm{DIFF}(X,Y)$, $\mathrm{DOUBLE}(X)$, and $\mathrm{HALF}(X)$. Each gadget introduces new players into the preference game and ensures that, in an approximate equilibrium, the self-weight of its output player approximately encodes the corresponding operation on the input players' self-weights. For example, the output players of $\mathrm{DOUBLE}(X)$ and $\mathrm{SUM}(X,Y)$ encode $2X$ and $X+Y$, respectively. These guarantees allow us to recover a solution to the original $\delta$-\PC{} instance from any solution to the constructed $\Pref^{3,2}(\eps,\varrho)$ instance.

We then reduce $\Pref^{3,2}(\eps,\varrho)$ to $\FHM_{\bar r,\Delta}(\eta,\lambda)$ (see \Cref{def:fhm}). This reduction is similar to the one in~\cite{KPRST13}, which considers the exact problems; here, we establish an approximation-preserving reduction. Composing these two reductions gives a reduction from $\delta$-\PC{} to $\FHM_{\bar r,\Delta}(\eta,\lambda)$ (see \Cref{prop:circ-fhm}).

Finally, we reduce $\FHM_{\bar r,\Delta}(\eta,\lambda)$ to $\alpha$-\RCore{} with non-separable, piecewise-linear concave utilities. For this construction, we define dummy loads on the edges of the $\FHM_{\bar r,\Delta}(\eta,\lambda)$ instance as functions of allocations in the $\alpha$-\RCore{} instance. We use these dummy loads to define the agents' utilities, ensuring that they are non-separable, piecewise-linear, and concave. Given a solution to the constructed $\alpha$-\RCore{} instance, we recover the corresponding dummy loads and rescale them to obtain a solution to the original $\FHM_{\bar r,\Delta}(\eta,\lambda)$ instance.

In \Cref{sec:membership}, we show that $\alpha$-\RCore{} reduces to $\alpha$-\Core{} without changing the approximation factor, and that $\alpha$-\Core{} reduces to $\alpha$-multiplicative \Lind{}. Together, these reductions establish that, under the PCP for PPAD conjecture, there exists a constant $\alpha>1$ for which $\alpha$-\RCore{}, $\alpha$-\Core{}, and $\alpha$-multiplicative \Lind{} are all $\mathrm{PPAD}$-hard.

\paragraph{Reductions to \EOL:} In \Cref{sec:membership}, we reduce $\alpha$-\Lind{} (see \Cref{def:lind}) to weak approximate Brouwer fixed-point computation, which in turn reduces to \EOL{} by \Cref{thm:cpy}. Our reduction applies to a general class of utilities. Each utility $u_i:\mathbb{R}_{\ge 0}^m\to\mathbb{R}_{\ge 0}$ is finite-valued, concave, and coordinatewise nondecreasing. We assume efficient evaluation only in the interior: given a strictly positive rational allocation $y$ and a precision parameter $k$, the evaluation procedure returns a rational approximation to $u_i(y)$ with additive error at most $2^{-k}$, in time polynomial in the input size, the bit length of $y$, and $k$. We do not assume differentiability; or continuity at the boundary of the nonnegative orthant.

The first difficulty is to construct a well-defined demand map with the continuity and computability guarantees required by \Cref{thm:cpy}. An agent's affordable deviations range over all allocations $y\ge 0$ satisfying $p_i\cdot y\le b_i$; this set may be unbounded when some personalized prices vanish. Moreover, a finite concave utility need not be continuous at allocations with zero coordinates. We therefore initially restrict demand optimization to a box $\Bx=[\ell,T]^m$, where $\ell>0$. Finite concavity implies continuity throughout the strictly positive orthant, so every utility is continuous on $\Bx$. This restriction is only an intermediate step, the final demand guarantee must still hold against every affordable deviation in the entire nonnegative orthant.

We first add a small quadratic term to each utility so that every agent has a unique optimal affordable allocation in $B$. We use these demands to update prices: for each project, we add the agents' demands to their current price shares and project the resulting vector onto the simplex. This keeps the total price of each project equal to one.

The main difficulty is to show that this update satisfies the conditions of \Cref{thm:cpy}. We prove that demands change at a controlled rate as prices vary and that they can be approximated efficiently (\Cref{lem:demand-cont,lem:approx-demand}). Although an exact demand may be irrational, strong concavity ensures that a rational allocation with nearly optimal utility is also close to the exact demand (\Cref{lem:approx-demand}). We can therefore apply \Cref{thm:cpy} to obtain a price matrix that changes only slightly under our update (\Cref{lem:residual}).

We then compute approximate demands at these prices and form a common allocation by taking the largest demand for each item. The key observation is that the small change under the price update implies that each agent's payment for this allocation is close to her budget (see \Cref{lem:overcharge,prop:z-budget}). We correct these discrepancies by rescaling prices and item quantities, obtaining an approximate Lindahl guarantee for deviations restricted to $\Bx$ (Claim~\ref{clm:x-p-appx}). We then extend this guarantee to all affordable deviations, incurring only a small multiplicative loss in utility that is absorbed into the approximation factor $\alpha$ (\Cref{lem:decoder}). The resulting allocation and prices therefore form a solution to $\alpha$-\Lind{} (\Cref{thm:lindahl-eol}).

\subsection{Related work}
\textbf{Multiagent alignment.} Pluralistic alignment studies how to design AI systems that accommodate agents' diverse values and preferences~\cite{sorensen2024roadmap}. Sorensen et al.~\cite{sorensen2024roadmap} discuss the importance of pluralism in AI systems and propose frameworks for its implementation and evaluation. Reinforcement learning from human feedback (RLHF) is widely used in LLM post-training to improve alignment with human preferences, including in models developed by Google~\cite{team2023gemini}, OpenAI~\cite{ouyang2022training}, Anthropic~\cite{bai2022training}, and Meta~\cite{touvron2023llama}. In this context, Conitzer et al.~\cite{conitzer2024social} argue that social choice theory provides principled tools for aggregating heterogeneous human feedback and addressing open questions in AI alignment. Zhong et al.~\cite{zhong2024provable} study multi-party reinforcement learning from diverse human feedback and show that fitting a single reward function to pooled feedback can fail to capture and balance individual preferences. They use meta-learning to estimate individual reward functions and aggregate them through social welfare objectives, including Nash, utilitarian, and leximin welfare. Alamdari, Ebadian, and Procaccia~\cite{alamdari2024policy} formulate policy aggregation in Markov decision processes and apply social choice methods, including the proportional veto core, to select collective policies. Blair and Larson~\cite{blair2026generating} model consensus generation as a token-level Markov decision process and maximize Nash welfare over distributions of complete responses to obtain ex-ante core guarantees. Our approach directly aggregates next-token distributions, providing approximate robust-core guarantees at each generation step.

\textbf{The core in public decision making.} Foley~\cite{Foley1970} showed that Lindahl equilibria~\cite{Lindahl1919} exist and lie in the core of public-goods economies, building on Scarf's analysis of the core~\cite{Scarf1967}. Fain, Goel, and Munagala~\cite{FGM16} introduced the core to participatory budgeting with divisible projects, showed that for linear (more generally, homogeneous concave) utilities the Lindahl equilibrium coincides with the maximum Nash welfare outcome, and asked whether Lindahl equilibria can be computed efficiently beyond that case.Kroer and Peters~\cite{KP25} give a polynomial-time algorithm for computing approximate Lindahl equilibria for linear utilities with project funding caps, and derive approximately core-stable allocations for a class of separable piecewise-linear concave utilities. Tao and Zheng~\cite{TZ25} develop a duality between Lindahl and Fisher equilibria and show that Lindahl equilibrium allocations coincide with maximum budget-weighted Nash welfare allocations for continuous, nondecreasing, concave, $1$-homogeneous utilities. For general concave utilities, they show that every Lindahl equilibrium attains at least $e^{-1/e}$ times the optimal budget-weighted geometric mean of utilities, and that this bound is tight.

For indivisible projects, the exact core can be empty, motivating a line of work on additive and multiplicative relaxations of core stability~\cite{FMS18,CJMW20,JMW20}. Recently, Becker, Greger, and Peters~\cite{becker2026existence} proved that the core is always nonempty in approval-based committee elections and gave a polynomial-time algorithm based on local search with a harmonic-entropy objective. Building on this approach, Skowron~\cite{skowron2026core} established the existence of core-up-to-one outcomes for participatory budgeting with additive utilities.

\textbf{Nash welfare and fairness.} Maximum Nash welfare (MNW) provides fairness and efficiency guarantees across several settings in algorithmic game theory. A particularly relevant application is equilibrium computation in Fisher markets: maximizing budget-weighted Nash welfare gives the Eisenberg-Gale convex program, whose optimal solutions characterize competitive equilibrium allocations for concave utilities that are 1-homogeneous~\cite{EG59,Eis61}. Garg, Tao, and V\'egh~\cite{GTV24} extend this connection to general concave utilities. In the public-goods setting, Tao and Zheng~\cite{TZ25} establish that Lindahl equilibrium allocations coincide with MNW allocations for continuous, nondecreasing, concave utilities that are 1-homogeneous. In approval-based committee selection with indivisible candidates, Proportional Approval Voting (PAV) provides related fairness guarantees such as extended justified representation (EJR)~\cite{aziz2017justified} and a multiplicative $2$-approximation to the core~\cite{peters2019proportionality}. Its objective replaces the logarithmic utility scores of MNW with harmonic scores, making PAV a natural discrete analogue of MNW~\cite{brill2024approval}. For dividing indivisible goods among agents with additive preferences, MNW allocations are known to satisfy envy-freeness up to one good (EF1) and Pareto efficiency~\cite{CKMPSW19}; in fact, MNW is known to be the unique welfarist rule that produces EF1 allocations~\cite{celine2026characterizing}. When the goods are divisible, MNW allocations are equivalent to competitive equilibrium allocations with equal incomes, which satisfy envy-freeness and Pareto efficiency~\cite{foley1966resource,varian1973equity}.

\textbf{$\mathrm{PPAD}$ and the $\mathrm{PCP}$-for-$\mathrm{PPAD}$ conjecture.} Introduced by Papadimitriou~\cite{Pap94}, $\mathrm{PPAD}$ is a syntactically defined subclass of $\mathrm{TFNP}$ consisting of search problems that admit polynomial-time reductions to \EOL{}. Computing $\varepsilon$-Nash equilibria for inverse-polynomial $\varepsilon$ is $\mathrm{PPAD}$-complete~\cite{DGP09,CDT09}, as is computing market equilibria with separable piecewise-linear concave utilities~\cite{CT09,VY11}. Another problem which is closely related to these problems, is weak approximate fixed-point computation, for which Etessami and Yannakakis~\cite{EY10} and Chen, Paparas, and Yannakakis~\cite{CPY17} developed general tools for showing membership in $\mathrm{PPAD}$. Rubinstein~\cite{Rub18} proved constant-error hardness for the generalized circuit problem introduced by Chen, Deng, and Teng~\cite{CDT09}. Deligkas, Fearnley, Hollender, and Melissourgos~\cite{DFHM24} subsequently introduced the $\mathrm{PPAD}$-complete problem \PC{} and used it to establish explicit large-constant inapproximability bounds. Babichenko, Papadimitriou, and Rubinstein~\cite{BPR16} formulated the PCP-for-PPAD conjecture, which describes the hardness for approximately satisfying generalized circuits even when a constant fraction of gates may be violated. Deligkas et al.~\cite{DFHM26} established equivalent formulations of its $\mathrm{PPAD}$-hardness version in terms of \PC{} and generalized circuits, and used the conjecture to prove constant-factor hardness for computing Fisher market equilibria with approximately optimal bundles. They also proved a converse: such hardness for a broad class of Fisher markets would imply the conjecture. Recently, OpenAI~\cite{OpenAI26} announced a proof of the conjecture in its original quasilinear form. Another line of work, due to Kintali et al.~\cite{KPRST13}, introduced preference games and established $\mathrm{PPAD}$-completeness for several fractional stability problems, including computational versions of Scarf's lemma and the stable fractional hypergraph matching problem studied by Aharoni and Fleiner~\cite{AF03}. Our hardness chain builds on this framework through gap versions of preference games and fractional hypergraph matching.

\section{Preliminaries}\label{sec:prelims}
For $k \in \mathbb{Z}$, let $[k]\coloneqq \{1, 2, \ldots, k\}$ denote the set of first $k$ natural numbers. There is a set $N=[n]$ of agents and a set $M = [m]$ of divisible public goods (equivalently projects, items or alternatives). Let $\Delta_m \coloneqq \{x \in \mathbb{R}^m_{\geq 0} : \sum_i x_i = 1\}$ denote the standard $m-1$-dimensional simplex and let $X_m \coloneqq \{x \in \mathbb{R}^m_{\geq 0} : \sum_i x_i \leq 1\}$ denote the $m$-dimensional sub-simplex; indeed, we have $\Delta_m \subsetneq X_m$. Given any $x,y \in X_m$, we write $x \geq y$ to denote $x_i \geq y_i$ for all $i \in [m]$. %{\color{red}[Paritosh: would be nice to get rid of this extra notation $r_S$.] Given a coalition $S\subseteq N$, $r_S = |S|/n$ denotes the proportional share of the coalition $S$.} 

Each agent $i\in N$ has a nonnegative utility function $u_i: X_m \rightarrow \mathbb{R}_{\ge0}$ where $u_i(x)$ denotes the utility of $i$ for any $x \in X_m$; the utility functions satisfy $u_i(x) \geq 0$ for all $x \in X_m$, i.e., $u_i$ is \emph{nonnegative}. A utility function $u$ is \emph{monotone} if for any $x,y \in X_m$ satisfying $x \geq y$, we have $u(x) \geq u(y)$. 

We will primarily focus on two classes of welfare functions, \emph{concave} functions and \emph{subhomogeneous} functions. A utility function $u$ is {concave} if for any $x,y\in X_m$, the inequality $u(tx + (1-t)y)\ge tu(x) + (1-t)u(y)$ holds for all $t\in[0,1]$. A utility function $u$ is subhomogeneous (or \emph{degree-one subhomogeneous}) if for all $k \in [0,1]$ and $x \in X_m$ we have $u_i(k x) \geq k u_i(x)$. Given that we have $u_i(0) = 0$, class of subhomogeneous functions strictly contains the class of concave function: for any concave utility function $u_i$, we can write $u_i(kx) = u_i(kx + (1-k) 0) \geq k u_i(x)$, giving us subhomogeneity.

\paragraph{The core and the robust core.} The goal in the public goods allocation problem is to find a common allocation $x \in \Delta_m$ (i.e., a distribution over $M$) that satisfies certain desirable fairness properties. We now define two closely related notions of fairness that will be the focus of our paper.

\begin{definition}[$\alpha$-core]\label{def:core}
%Let utilities be defined on $X_m$ ($D = X_m$) and let $\alpha\ge1$. 
For $\alpha \geq 1$, a nonempty coalition of agents $S \subseteq N$ is said to \emph{$\alpha$-block} an outcome $x\in X_m$ if there is an alternative $y\in X_m$ with $\|y\|_1\le |S|/n$ such that $u_i(y)>\alpha\,u_i(x)$ for every $i\in S$. The outcome $x$ is in the \emph{$\alpha$-core} if no coalition $S$ $\alpha$-blocks it.
\end{definition}

This notion is used in Fain, Goel, and Munagala~\cite{FGM16} for divisible public goods with unit budget, and the multiplicative relaxation has been used in~\cite{CJMW20,JMW20,MSWW22}. We now define a stronger version of core.

\begin{definition}[$\alpha$-robust core]\label{def:robust-core}
Let $\alpha\ge1$. A nonempty coalition of agents $S\subseteq N$ \emph{robustly $\alpha$-blocks} an outcome $x\in\simplex$ if there is an alternative $p\in\simplex$ such that $u_i\left(|S|/n \cdot p+(1-|S|/n)q\right)>\alpha\,u_i(x)$, for every $i\in S$ and every $q\in\simplex$. The outcome $x$ is in the \emph{$\alpha$-robust core} if no coalition robustly $\alpha$-blocks it.
\end{definition}

 The robust core is the more natural notion of fairness when the outcome is required to be a distribution (i.e., must lie in $\simplex$) since an $\alpha$-core solution is not required to be in $\simplex$ (\Cref{def:core}). As per the terminology followed in~\cite{ABM20,BGSS24}, our $1$-robust core guarantee is their weak core fair share guarantee; we use the term robust core to distinguish it from the weaker notion of core, as this distinction plays an important role in our results and simplifies the exposition. The next lemma formalizes the relationship between robust core and core.

\begin{lemma}\label{lem:core-vs-robust}
Let all utilities $\{u_i\}_{i \in N}$ be monotone. If $x \in \simplex$ is in $\alpha$-robust core then $x$ is in $\alpha$-core as well.
\end{lemma}
\begin{proof}

We will show that if a coalition $S\subseteq N$ $\alpha$-blocks $x$, then $S$ robustly $\alpha$-blocks $x$. Taking the contrapositive of this implication establishes the lemma. Let $y \in X_m$ be the allocation using which $S$ $\alpha$-blocks $x$. That is, we have $\|y\|_1\le |S|/n$ and $u_i(y) > \alpha\, u_i(x)$ for all $i \in S$. Since the utilities are monotone, without loss of generality, we can assume that $\|y\|_1 = |S|/n$. Define $p = \frac{n}{|S|} y$ and note that $p \in \simplex$ since $p \geq \mathbf{0}$ and $\|p\|_1 = 1$. %Let $y'=y+(r_S-\|y\|_1)e_1\ge y$ and $p=y'/r_S\in\simplex$. 
For every $q\in\simplex$, we have $|S|/n \cdot p+(1-|S|/n)q\ge y$, so by monotonicity $u_i(|S|/n \cdot p+(1-|S|/n)q)\ge u_i(y)>\alpha u_i(x)$ for every $i\in S$. Hence $S$ $\alpha$-robustly blocks $x$.
\end{proof}

The converse of~\Cref{lem:core-vs-robust} fails, i.e., $\alpha$-robust core can be a strict subset of $\alpha$ core. The following example illustrates this.

\begin{example}\label{ex:lindahl-not-robust}
Consider $m=2$ public goods and $n=2$ agents with equal entitlements having utility function $u_1(x)=x_1+\frac9{10}x_2$ and $u_2(x)=x_2$ respectively. %The Nash product $(\frac9{10}+\frac1{10}x_1)(1-x_1)$ is strictly decreasing in $x_1$, so the unique MNW outcome is $x^\star=(0,1)$, with $u_1(x^\star)=\frac9{10}$. 
Let $\widetilde{x} = (0,1)$ be an allocation; note that $u_1(\widetilde{x})=\frac9{10}$ and $u_2(\widetilde{x}) = 1$. The outcome $\widetilde{x}$ is in the $1$-core: agent $1$ alone can obtain at most $\frac12<\frac9{10}$, agent $2$ alone at most $\frac12<1$, and agent $2$'s utility cannot be improved beyond $1$, hence there no coalition $S$ $1$-blocks $\widetilde{x}$. However, agent $1$ alone, with proposal $p=(1,0)$, can guarantee $\frac12+\frac12\cdot\frac9{10}=\frac{19}{20}>\frac9{10}$ under every completion. Thus $\widetilde{x}$ is in the core but not in the $\alpha$-robust core for any $\alpha<\frac{19}{18}$. The unique outcome in the $1$-robust core is $(\frac12,\frac12)$.
\end{example}

We now define Nash welfare, a well-studied welfare objective in economics~\cite{nash1950bargaining}.

% , with applications ranging from fair division to voting theory.

\paragraph{Nash welfare.}
The Nash welfare of an outcome $x \in X_m$ is $\NW(x)\coloneqq \left(\prod_{i \in N} u_i(x)\right)^{1/n}$, and its logarithm is $L(x)\coloneqq \sum_{i\in N}\frac{1}{n}\log u_i(x)$.
A \emph{Nash welfare maximizing} (MNW) outcome is any $x^\star\in\arg\max_{x\in X_m}\NW(x)$; if the utilities are monotone each MNW solution satisfies $x^\star\in\arg\max_{x\in \simplex}\NW(x)$. Throughout, we assume that utilities are well-defined and continuous in the domain $X_m$, so there is an MNW outcome. We additionally assume that some outcome $\widehat{x}$ gives every agent positive utility, i.e., $\NW({x}^*)>0$. It is known that if the utilities are linear\footnote{A utility function $u: X_m \rightarrow \mathbb{R}_{\geq 0}$ is linear if there exists $u_{ij} \in \mathbb{R}_{\geq 0}$ for each $j \in M$ such that for any $x \in X_m$ we have $u(x) = \sum_{j \in M} x_j u_{ij}$.} then each MNW outcome corresponds to a Lindahl equilibrium and lies in the $1$-core~\cite{FGM16}.

% \subsection{The core and the robust core}

% \begin{definition}[$\alpha$-core]\label{def:core}
% Let utilities be defined on $\X$ and let $\alpha\ge1$. A nonempty coalition $S$ \emph{$\alpha$-blocks} an outcome $x\in\simplex$ if there is $y\in\R^m_{\ge0}$ with $\|y\|_1\le r_S$ and
% \[
%     u_i(y)>\alpha\,u_i(x)\qquad\text{for every }i\in S.
% \]
% The outcome $x$ is in the \emph{$\alpha$-core} if no coalition $\alpha$-blocks it. The $1$-core is the core.
% \end{definition}

% This is the notion of Fain, Goel, and Munagala~\cite{FGM16} for divisible public goods, and the multiplicative relaxation used in~\cite{CJMW20,JMW20,MSWW22}.

% \begin{definition}[$\alpha$-robust core]\label{def:robust-core}
% Let utilities be defined on $\simplex$ and let $\alpha\ge1$. A nonempty coalition $S$ \emph{robustly $\alpha$-blocks} an outcome $x\in\simplex$ if there is a proposal $p\in\simplex$ such that
% \[
%     u_i\bigl(r_Sp+(1-r_S)q\bigr)>\alpha\,u_i(x)\qquad\text{for every }i\in S\text{ and every }q\in\simplex.
% \]
% The outcome $x$ is in the \emph{$\alpha$-robust core} if no coalition robustly $\alpha$-blocks it.
% \end{definition}

% In the language of~\cite{ABM20,BGSS24}, the $1$-robust core with equal entitlements is weak core fair share. The robust core is more natural when the outcome is a distribution, since the remaining probability mass has to go somewhere. For $S=N$ both notions reduce to $\alpha$-approximate Pareto efficiency. 

\section{Nash Bargaining and Concave Utilities: $\frac{e}{e-1}$-Core Guarantee}\label{sec:nash-bargain}

In this section, we present an algorithm (\Cref{alg:incremental-nash}) that builds an allocation in the simplex through a sequence of incremental Nash improvements: at each stage, it solves a Nash bargaining problem with the current allocation as the disagreement point, spending a fixed fraction of the budget on the increment that maximizes the product of the agents' utility gains. We show that, with a careful choice of the step size, the returned allocation is in the $\frac{e}{e-1}\approx 1.58$-core for monotone concave functions. %Somewhat surprisingly, in the next section (\Cref{sec:concave}) we will show that simply maximizing the Nash welfare only results in an allocation in the $2-1/n$-core.

Throughout this section, we assume access to a polynomial-time
convex optimization solver that returns a feasible solution
whose objective value is within $E \in \mathbb{R}_{\geq 0}$ (whose value will be specified later) of the optimum; such a solver is implied by the standard results in convex optimization~\cite{GLS93,NN94}.

Additionally, we will assume that the utility functions are normalized in the following manner. Let $c=\mathbf{1}/m$. For every allocation $y \in X_m$, we have
$y/m\le c$ coordinatewise. Monotonicity, concavity, and
nonnegativity therefore imply
$u_i(c)\ge u_i(y/m)\ge u_i(y)/m$, i.e., that $u_i(y)\le m u_i(c)$. For each agent whose utility is not identically zero, we divide her utility function by $m u_i(c)$ and continue to denote the
normalized function by $u_i$. Normalization ensures that
$0\le u_i(y)\le1$ for every feasible allocation $y \in X_m$, and
$u_i(c)=1/m$ for every such agent.

\paragraph{Incremental Nash Improvement (\Cref{alg:incremental-nash}).} The algorithm proceeds in $n$ rounds. Each round $t$, i.e., iteration $t$ of the for loop, incrementally builds an allocation by augmenting a partial allocation $x^{(t)} \in X_m$ to obtain another partial allocation $x^{(t+1)} \in X_m$, eventually returning $x^{(n)} \in \simplex$ after $n$ rounds. We initialize $x^{(0)} \gets \eta c$ and update $x^{(t+1)} \gets x^{(t)} + z^{(t)}$ such that $\|z^{(t)}\|_1 = h$, where

\begin{equation}\label{eq:param}
 \eta=\frac{1}{16n} \ \ \text{ and }\ \ h=\frac{1-\eta}{n}.%\qquad
 % \zeta=\frac{\eta^2}{2mn},\qquad E=\frac{\eta^2\zeta^2}{8n^2}.
\end{equation}

Note that $\|x^{(n)}\|_1=\eta+nh=1$, so the returned allocation is in the simplex, $x^{(n)}\in\Delta_m$. The increment $z^{(t)}$ is obtained using the convex optimization solver and satisfies $\Phi_t(z^{(t)}) \ge \max_{z\in h\Delta_m}\Phi_t(z)-E$ subject to $z^{(t)}\ge0$ and $\sum_{j=1}^m z_j^{(t)}=h$, where the function $\Phi_t(z)
        =\frac1n\sum_{i=1}^n
        \log\bigl(\zeta+u_i(x^{(t)}+z)-u_i(x^{(t)})\bigr)$ intuitively captures the product of the increase in the utilities of agents in each step. We fix the constants

%rounds and builds an allocation incrementally starting from a partial allocation $x^{(0)}$, where each round --- iteration $t$ of the main for loop --- augments $x^{(t)}$ to obtain $x^{(t+1)}$.
\begin{equation}\label{eq:param-2}
 %\eta=\frac{1}{16n},\qquad h=\frac{1-\eta}{n},\qquad
 \zeta=\frac{\eta^2}{2mn}\ \ \text{ and } \ \ E=\frac{\eta^2\zeta^2}{8n^2}.
\end{equation}

\begin{algorithm}[t]
\caption{Incremental Nash Improvement}
\label{alg:incremental-nash}
\begin{algorithmic}[1]
\Require Normalized utilities $u_1,\ldots,u_n$ over $m$ projects.
\Ensure An allocation $x\in\Delta_m$.

\State Initialize $x^{(0)}\gets\eta c$.

\For{$t=0,\ldots,n-1$}
    \State Define the stage objective
    \Statex \hspace{\algorithmicindent}
    $\displaystyle
        \Phi_t(z)
        =\frac1n\sum_{i=1}^n
        \log\bigl(\zeta+u_i(x^{(t)}+z)-u_i(x^{(t)})\bigr).
    $
    \State Use the convex optimization solver to find
           $z^{(t)}\ge0$ with $\sum_{j=1}^m z_j^{(t)}=h$ such that
    \Statex \hspace{\algorithmicindent}
    $\displaystyle
        \Phi_t(z^{(t)})
        \ge \max_{z\in h\Delta_m}\Phi_t(z)-E. 
    $\Comment{$h\simplex \coloneqq \{x \in [0,1]^n : \sum_i x_i = h\}$}
    \State Update $x^{(t+1)}\gets x^{(t)}+z^{(t)}$.
\EndFor

\State \Return $x^{(n)}$.
\end{algorithmic}
\end{algorithm}

The main result of this section is stated in the following theorem.
\begin{theorem}\label{thm:nash-inc}
For monotone concave utilities, \Cref{alg:incremental-nash} runs in polynomial time and returns an allocation $x^{(n)}\in\Delta_m$ that belongs to the $\frac{e}{e-1}$-core.
\end{theorem}

To prove \Cref{thm:nash-inc}, towards a contradiction, we assume that $x^{(n)}$ admits an $\alpha$-blocking coalition $S \subseteq N$ for $\alpha = e/(e-1)$. We then derive a necessary condition for $S$ to $\alpha$-block $x^{(n)}$ and then show that this condition cannot hold given $\alpha=e/(e-1)$, arriving at a contradiction.

We now define important quantities that will play a crucial role in our proofs. Suppose $x^{(n)}$ admits an $\alpha$-blocking coalition $S$ and $y_S \in X_m$ is their blocking proposal. By monotonicity, we may assume that $\|y_S\|_1=r_S \coloneqq |S|/n$. Since $x^{(n)} \geq x^{(t)}$ coordinatewise, for each $t$, the blocking condition implies that, for every $i\in S$,
\[
    u_i(y_S)>\alpha u_i(x^{(n)})\ge\alpha u_i(x^{(t)}).
\]

Moreover, since $x^{(t)}\ge x^{(0)} \ge \eta c$ coordinatewise, monotonicity, concavity, and our normalization imply that
$u_i(x^{(t)})\ge u_i(\eta c)\ge\eta u_i(c)=\eta/m$
for every agent with a nonzero utility function and every step $t$.

For blocking coalition $S$ and their proposal $y_S$, define the utility gap between $y_S$ and $x^{(t)}$ at stage $t$ by,

\begin{equation}\label{equation:utility-gaps-nash-bargain}
    D_i^t(S):=u_i(y_S)-u_i(x^{(t)})
    >(\alpha-1)u_i(x^{(t)})
    \ge\frac{\eta}{2m},
\end{equation}
where the last inequality uses $\alpha = e/(e-1)\ge3/2$ and the fact that an agent with identically zero utility cannot belong to a blocking coalition. Thus, $D_i^t(S)$ measures how much more utility agent $i$ receives from the coalition's proposal than from the algorithm's allocation at stage $t$.

The following lemma is central to the proof of \Cref{thm:nash-inc}, and it lower bounds the relative increase in utility of the agents in a blocking coalition $S$.

\begin{lemma}\label{lem:nash-inc-avg}
    Given any blocking coalition $S \subseteq N$, the following inequality holds for any time step $t\in \{0,1,\ldots,n-1\}$,
    \[
    \frac{1}{|S|}\sum_{i\in S}\frac{u_i(x^{(t+1)})-u_i(x^{(t)})}{D_i^t(S)}\ge \beta_{r_S} \coloneqq \frac{h}{1 + (h-r_S)_+ + \eta} - \frac{\eta}{n}.
    \]
\end{lemma}
\begin{proof}
     Let $\rho=h/r_S$, $\gamma=\max\{1,\rho\}$, and
$d_i^t=u_i(x^{(t+1)})-u_i(x^{(t)})$, so that $d_i^t$ is agent $i$'s utility gain at stage $t$. The scaled proposal $\rho y_S$ satisfies $\|\rho y_S\|_1=\rho r_S=h$, and therefore belongs to the same feasible simplex as $z^{(t)}$, i.e., $z^{(t)}, \rho y_S \in h\simplex$.

For $0\le\lambda\le1/\gamma$, define
$z^{(t)}_\lambda=(1-\lambda)z^{(t)}+\lambda\rho y_S$.
This increment shifts a fraction $\lambda$ of the stage budget toward the coalition's proposal while preserving $\|z^{(t)}_\lambda\|_1=h$. Consider the allocation $x^{(t)}+z^{(t)}_\lambda$. Note that the resulting allocation satisfies the coordinatewise inequality $x^{(t)}+z^{(t)}_\lambda\ge(1-\lambda\gamma)x^{(t+1)}+\lambda(\gamma-\rho)x^{(t)}+\lambda\rho y_S$. To see this, note that the difference between the two sides is
$\lambda\rho x^{(t)}+\lambda(\gamma-1)z^{(t)}\ge0$.
The coefficients on the right are nonnegative and sum to $1$, so the expression is a convex combination. Monotonicity and concavity therefore imply, for every $i\in S$,
\[
    u_i(x^{(t)}+z^{(t)}_\lambda)-u_i(x^{(t+1)})
    \ge
    \lambda\bigl(\rho D_i^t(S)-\gamma d_i^t\bigr).
\]
Also, observe that
$x^{(t)}+z^{(t)}_\lambda\ge(1-\lambda)x^{(t+1)}+\lambda x^{(t)}$
coordinatewise. Thus, monotonicity and concavity imply, for every agent $i$, $u_i(x^{(t)}+z^{(t)}_\lambda)-u_i(x^{(t+1)})\ge-\lambda d_i^t$. Using this bound for agents outside $S$ and the preceding bound for agents in $S$, define
\[
    b_i=
    \begin{cases}
        \dfrac{\rho D_i^t(S)-\gamma d_i^t}{\zeta+d_i^t},
        & i\in S,\\[6pt]
        -\dfrac{d_i^t}{\zeta+d_i^t},
        & i\notin S.
    \end{cases}
\]

For all sufficiently small $\lambda>0$, each $1+\lambda b_i$ is positive. By the definition of $\Phi_t$ and monotonicity of the logarithm,
\[
    \Phi_t(z^{(t)}_\lambda)-\Phi_t(z^{(t)})
    \ge\frac1n\sum_{i=1}^n\log(1+\lambda b_i).
\]

Suppose first that $z^{(t)}$ is an exact maximizer of $\Phi_t$. Since $z^{(t)}_\lambda$ is feasible, optimality gives
$\Phi_t(z^{(t)}_\lambda)-\Phi_t(z^{(t)})\le0$.
Dividing the preceding inequality by $\lambda>0$ and letting $\lambda\rightarrow0$, we obtain
\[
    \frac1n\sum_{i=1}^n b_i
    =
    \lim_{\lambda\rightarrow0}
    \frac1{n\lambda}\sum_{i=1}^n\log(1+\lambda b_i)
    \le0.
\]
Our solver returns an $E$-approximate maximizer rather than an exact one. The particular choice of $E$ (\Cref{eq:param-2}) gives the relaxed bound
$\frac1n\sum_{i=1}^n b_i\le\eta$. This is stated in the following claim, whose proof appears in \Cref{app:missing-proofs-Nash-bargain}.

\begin{restatable}{claim}{claimMeanOfBi}\label{lem:computation}
Given any blocking coalition $S$, the quantities $b_i$ satisfy
$\frac1n\sum_{i=1}^n b_i\le\eta$, for any iteration $t$.
\end{restatable}

Therefore,
\begin{align*}
    \eta\ge\frac{1}{n}\sum_i b_i &= \frac{1}{n}\sum_{i\in S}\frac{\rho D_i^t(S)}{\zeta + d^t_i} - \frac{1}{n}\left(\gamma\sum_{i\in S}\frac{d_i^t}{\zeta + d^t_i} + \sum_{i\notin S}\frac{d_i^t}{\zeta + d^t_i}\right)\\
    &=\frac{h}{|S|}\sum_{i\in S}\frac{D_i^t(S)}{\zeta + d^t_i} - \frac{1}{n}\left(\gamma\sum_{i\in S}\frac{d_i^t}{\zeta + d^t_i} + \sum_{i\notin S}\frac{d_i^t}{\zeta + d^t_i}\right).
\end{align*}
Using $d_i^t/(\zeta + d_i^t)\le 1$, we get
\[
\frac{1}{|S|}\sum_{i\in S}\frac{D_i^t(S)}{\zeta + d^t_i}\le \frac{1 + (\gamma-1)r_S + \eta}{h} = \frac{1 + (h-r_S)_+ + \eta}{h}.
\]
Now, using the AM--HM inequality, we get
\[
\frac{1}{|S|}\sum_{i\in S}\frac{\zeta + d_i^t}{D_i^t(S)}\ge\frac{h}{1 + (h-r_S)_+ + \eta}.
\]
Recall that $D_i^t(S)\ge \frac{\eta}{2m}$, and by the definition of $\zeta$, we conclude the expression in \Cref{lem:nash-inc-avg}.
\end{proof}

\subsection{Proof of \Cref{thm:nash-inc}}
%\begin{proof}[Proof of \Cref{thm:nash-inc}]
Suppose, for a contradiction, that a nonempty coalition $S$ $\alpha$-blocks $x^{(n)}$. The utility gaps $D_i^t(S)$ (\Cref{equation:utility-gaps-nash-bargain}) are then positive for every $i\in S$ and every stage $t$. Define their geometric mean by
$G_t(S)=\bigl(\prod_{i\in S}D_i^t(S)\bigr)^{1/|S|}$.
Applying the AM--GM inequality to the ratios $D_i^{t+1}(S)/D_i^t(S)$ and then using \Cref{lem:nash-inc-avg}, we obtain
\begin{equation}\label{eq:gm}
\begin{aligned}
    \frac{G_{t+1}(S)}{G_t(S)}
    &\le \frac{1}{|S|}\sum_{i\in S}
        \frac{D_i^{t+1}(S)}{D_i^t(S)}\\
    &\le \frac{1}{|S|}\sum_{i\in S}
        \frac{D_i^{t}(S) - u_i(x^{(t+1)})+u_i(x^{(t)})}{D_i^t(S)}\\
    &=1-\frac{1}{|S|}\sum_{i\in S}
        \frac{u_i(x^{(t+1)})-u_i(x^{(t)})}{D_i^t(S)}\\
    &\le 1-\beta_{r_S}.
\end{aligned}
\end{equation}

On the other hand, nonnegativity gives $D_i^0(S)\le u_i(y_S)$, while the blocking condition implies
$D_i^n(S)=u_i(y_S)-u_i(x^{(n)})>(1-\frac{1}{\alpha})u_i(y_S)$.
Consequently, multiplying \eqref{eq:gm} over all stages yields
\[
    1-\frac1\alpha
    <\frac{G_n(S)}{G_0(S)}
    \le(1-\beta_{r_S})^n.
\]
For the choice of the parameters in \eqref{eq:param}, we have $0<\beta_{r_S}<1$.
Indeed, $h+\eta\le1$ implies
$n\beta_{r_S}\ge(1-\eta)/2-\eta>0$, while $\beta_{r_S}<h<1$.
Taking logarithms, we conclude that any blocking coalition must satisfy
\begin{align}\label{eq:necessary}
    -n\log(1-\beta_{r_S})
    &<\log\frac{\alpha}{\alpha-1}\\
    &=1 \tag{$\alpha = \frac{e}{e-1}$}
\end{align}

We will now prove the opposite inequality, $-n\log(1-\beta_{r_S}) > 1$, giving us a contradiction. This will complete the proof by contradiction, showing that $x^{(n)}$ belongs to the $\frac{e}{e-1}$-core.

Note that, every nonempty coalition satisfies
$r_S\ge1/n>h$, so the term $(h-r_S)_+ = 0$. Hence,
\[
    n\beta_{r_S}
    =\frac{1-\eta}{1+\eta}-\eta
    \ge1-3\eta
    =1-\frac{3}{16n}.
\]
This, in particular, implies that $\beta_{r_S}\ge3/(4n)$. Finally, using
$-\log(1-z)\ge z+z^2/2$ for $0<z<1$, we obtain
\[
    -n\log(1-\beta_{r_S})
    \ge n\beta_{r_S}+\frac{n}{2}\beta_{r_S}^2
    \ge1-\frac{3}{16n}+\frac{9}{32n}
    =1+\frac{3}{32n}
    >1,
\]
giving us the required contradiction.\qed

\Cref{thm:nash-inc} also extends naturally to agents with unequal entitlements. Its proof follows by essentially replacing $|S|/n$ with the sum of the entitlements of agents in $S$, and each stage of \Cref{alg:incremental-nash} simply weights agent $i$'s contribution to the log-Nash objective by its entitlement. One subtlety is that a coalition's total entitlement may now be smaller than the budget allocated in a single stage. To handle this, we adjust the number of stages.

\begin{theorem}\label{thm:nash-inc-weighted}
Suppose each agent $i\in N$ has a monotone concave utility and an entitlement $\lambda_i>0$, with $\sum_{i\in N}\lambda_i=1$. Let
\[
T=\min\left\{\left\lceil\frac{1}{\min_{i\in N}\lambda_i}\right\rceil,\,32m\right\}.
\]
If we run \Cref{alg:incremental-nash} for $T$ stages with the stage objective $\sum_{i=1}^n
        \lambda_i \log\bigl(\zeta+u_i(x^{(t)}+z)-u_i(x^{(t)})\bigr)$ and replacing $n$ with $T$ in the definitions of $\eta$, $h$, $\zeta$, and $E$, then the resulting allocation lies in the $\frac{e}{e-1}$-core. Moreover, when entitlements are binary-encoded rationals, the algorithm runs in polynomial time.
\end{theorem}
%\textcolor{blue}{Soumyajit: add about unequal entitlements.}
% For $\alpha=e/(e-1)$, however,
% $\log(\alpha/(\alpha-1))=1$, contradicting \eqref{eq:necessary}.
% Thus, $x^{(n)}$ belongs to the $\frac{e}{e-1}$-multiplicative approximate core.\qed

\section{Nash Welfare and Concave Utilities: Beyond Monotonicity}\label{sec:concave}

In this section, we focus on the setting where every $u_i:X_m \to\R_{\ge0}$ is concave. We do not assume that $u_i$s satisfy monotonicity. In particular, this allows for scenarios where for $x, y \in X_m$ satisfying $x_j = y_j$ for all $j \leq m$ and $x_m < y_m$ and we have $u_i(x) \geq u_i(y)$; such scenarios can arise in the setting of language models described in \Cref{sec:experiments} where an increase in probability mass corresponding to a particular word can lead to undesirable sentences that take an extreme stance.

In \Cref{subsection:Nash-Upper-Bound-Nonmonotone}, we show that each MNW solution lies in $(2-\frac{1}{n})$-core (\Cref{thm:concave-upper}). A similar result in \cite{MSWW22} proved a $2$-core guarantee for the MNW solution for monotone concave utilities. Our analysis establishes a slightly better guarantee without requiring monotonicity. In \Cref{subsection:MNW-lower-bound-nonmonotone} we show that the guarantee of $(2-\frac{1}{n})$-core is tight, even for monotone concave functions (\Cref{thm:concave-lower}). In \Cref{subsection:MNW-computation-Nonmonotone} we discuss how we can compute MNW solution, approximately, up to any arbitrary precision, in polynomial time using a convex program.

\subsection{A $\left(2-\frac{1}{n}\right)$-Robust Core Guarantee via Nash Welfare}\label{subsection:Nash-Upper-Bound-Nonmonotone}

The proof of the $\left(2-\frac{1}{n}\right)$-core guarantee relies on the following key lemma, which bounds the increase in the logarithm of Nash welfare along a line segment going from an allocation $\hat x \in \simplex$ towards a proposed blocking allocation.

\begin{lemma}\label{lem:concave-key}
Let $\hat x\in\simplex$ be an allocation with $u_i(\hat x)>0$ for all $i \in N$. Let $S \subseteq N$ be a coalition and $p\in\simplex$ be an allocation proposed by them such that for $\alpha\ge1$,
\begin{equation}\label{eq:key-hyp}
    u_i\bigl(|S|/n \cdot p+(1-|S|/n)\hat x\bigr)> \alpha\,u_i(\hat x),\qquad\text{for every }i\in S.
\end{equation}
Define line segment $z_t \coloneqq tp + (1-t)\hat x \in\simplex$, for $t\in[0,1]$. Then, for every $t\in(0,|S|/n]$, we have
\begin{equation}\label{eq:key-hyp-2}
    L(z_t)-L(\hat x)\;> \;\Phi_{\alpha,|S|}(t)\;:=\;\frac{|S|}{n}\log\Bigl(1+\frac{nt(\alpha-1)}{|S|}\Bigr)+\left(1-\frac{|S|}{n}\right)\log(1-t).
\end{equation}
%Moreover, Inequality~\eqref{eq:key-hyp-2} is strict if the inequalities in~\eqref{eq:key-hyp} are strict. %In particular, this applies whenever $S$ robustly $\alpha$-blocks $\hat x$ via $p$ (take the completion $q=\hat x$).
\end{lemma}
\begin{proof}
For each $i$, define function $f_i:[0,1] \rightarrow \mathbb{R}_{\geq 0}$ such that $f_i(t)={u_i(z_t)}$; note that $L(z_t) = \sum_{i} \frac{1}{n} \log{f_i(t)}$. The function $f_i$ is concave in $[0,1]$ because $u_i$ is concave and the map $t\mapsto z_t$ is affine. As per the lemma statement, we have $f_i(0)=u_i(\hat x)>0$, for all $i \in N$, and additionally, 

\begin{equation}\label{equation:lemma-nash-core-violation}
    f_i(|S|/n) = u_i(|S|/n \cdot p + (1-|S|/n) \hat{x}) > \alpha u_i(\hat{x}) = \alpha f_i(0).
\end{equation}

With these observations, we will show that for any $t \in (0,|S|/n]$,

\begin{equation}\label{inequality:concavity-of-f-i}
f_i(t) > \left(1 + \frac{nt(\alpha-1)}{|S|}\right)  f_i(0), \forall i \in S \ \ \text{ and } \ \ f_i(t) \geq (1-t)f_i(0)\text{, $\forall i \notin S$.}
\end{equation}

Taking logarithms and summing up the above inequalities will then give us, $\sum_{i} \log f_i(t) - \sum_i \log{f_i(0)} > |S| \cdot \log\left( 1 + \frac{nt(\alpha-1)}{|S|}\right) + (n - |S|)\cdot \log\left( 1 - t \right)$. Finally, dividing both sides by $n$ will result in the desired~\Cref{eq:key-hyp-2}. 

The only remaining step is to prove~\Cref{inequality:concavity-of-f-i}. For any $i \notin S$, concavity of $f_i$ gives us $f_i(t) \geq t f_i(1) + (1-t) f_i(0) \geq (1-t)f_i(0)$ where the final inequality uses nonnegativity of $u_i$. For $i \in S$, we use concavity of $f_i$ to write 
\begin{align*}
f_i(t) & \geq \frac{nt}{|S|}f_i\left(\frac{|S|}{n}\right) + \left(1 - \frac{nt}{|S|}\right) f_i(0)\\
& > \left(1 + \frac{nt(\alpha-1)}{|S|}\right)  f_i(0) \tag{\Cref{equation:lemma-nash-core-violation}}
\end{align*}

This proves \Cref{inequality:concavity-of-f-i} and completes the proof.

% we can lower bound $L(z_t)$ for $t \in (0,|S|/n]$ as follows,

% \begin{align*}
%     L(z_t) &= \frac{1}{n} \sum_{i \in N} \log{f_i(t)} \\
%     &= \frac{1}{n} \sum_{i \in S} \log{f_i(t)} + \frac{1}{n}  \sum_{i \notin S} \log{f_i(t)}\\
%     &\geq \frac{1}{n} \sum_{i \in S} \log\left(\frac{nt}{|S|}f_i\left(\frac{|S|}{n}\right) + \left(1 - \frac{nt}{|S|}\right) f_i(0)\right) + \frac{1}{n} \sum_{i \notin S} \log{f_i(t)} \tag{Concavity of $f_i$}\\
%     & \geq \frac{1}{n} \sum_{i \in S} \log\left(\left(1 + \frac{nt(\alpha-1)}{|S|}\right) f_i(0)\right) + \frac{1}{n} \sum_{i \notin S} \log{f_i(t)} \tag{\Cref{equation:lemma-nash-core-violation}}\\
%     & \geq \frac{1}{n} \sum_{i \in S} \log\left(\left(1 + \frac{nt(\alpha-1)}{|S|}\right) f_i(0)\right) + \frac{1}{n} \sum_{i \notin S} \log\left(tf_i(1) + (1-t) f_i(0)\right)\tag{Concavity of $f_i$}
% \end{align*}

% \emph{Members.} Let $i\in S$. Since $z_r=rp+(1-r)\hat x$, \eqref{eq:key-hyp} reads $f_i(r)\ge\alpha f_i(0)$. For $t\in(0,r]$, concavity of $f_i$ on $[0,r]$ yields
% \[
%     f_i(t)\ge\Bigl(1-\frac tr\Bigr)f_i(0)+\frac trf_i(r)\ge f_i(0)\Bigl(1+\frac{t(\alpha-1)}r\Bigr),
% \]
% with strict inequality if $f_i(r)>\alpha f_i(0)$.

% \emph{Outsiders.} Let $i\notin S$. By concavity and nonnegativity, $f_i(t)\ge(1-t)f_i(0)+tf_i(1)\ge(1-t)f_i(0)>0$.

% Taking logarithms, multiplying by $\lambda_i$, and summing over $i$ gives the claim, since $\sum_{i\in S}\lambda_i=r$ and $\sum_{i\notin S}\lambda_i=1-r$. Strictness follows because $S\ne\emptyset$ and every $\lambda_i>0$.
\end{proof}

Note that, the function $\Phi_{\alpha, |S|}$ from \Cref{lem:concave-key} satisfies $\Phi_{\alpha,|S|}(0)=0$ and $\Phi'_{\alpha,|S|}(0)=(\alpha-1)-(1-|S|/n)=\alpha-2+|S|/n$. Hence any improvement in utility for the members of coalition $S$, by a multiplicative factor larger than $2-|S|/n$ creates a direction in which the Nash welfare strictly increases. Now we will use this idea to prove the main result of this section.

\begin{theorem}\label{thm:concave-upper}
Let all utilities be concave and continuous on $\simplex$. Then any MNW allocation $x^\star \in arg\max_{x \in \simplex} NW(x)$ is in the $(2-1/n)$-robust core.
\end{theorem}
\begin{proof}
We will show that each coalition $S \subseteq N$ having size $|S|$ does not robustly $(2-|S|/n)$-block $x^\star$. Therefore, we have that no coalition $S \subseteq N$ robustly $(2-1/n)$-blocks $x^\star$, which implies that $x^\star$ is in $(2-1/n)$-robust core.

Towards a contradiction assume that a coalition $S \subseteq N$ robustly $(2-|S|/n)$-blocks $x^\star \in \simplex$ via a proposed allocation $p \in \simplex$. Therefore, we have $u_i(|S|/n\cdot p+(1-|S|/n)x^\star)>(2-r_S)\,u_i(x^\star)$ for each $i\in S$. The strict inequality implies that there is a $\delta>0$ such that \Cref{eq:key-hyp} of \cref{lem:concave-key} holds with $\hat x=x^\star$ and $\alpha=2-r_S+\delta$. On applying \cref{lem:concave-key}, we get $L(z_t)-L(x^\star)\ge\Phi_{2-|S|/n+\delta,|S|}(t)$ for all $t\in (0,|S|/n]$. Since $\Phi_{2-|S|/n+\delta,|S|}(0)=0$ and $\Phi'_{2-|S|/n+\delta,|S|}(0)=(2-|S|/n+\delta)-2+|S|/n= \delta>0$, there is small $t>0$ with $L(z_t)>L(x^\star)$, contradicting the optimality of $x^\star$ and completing the proof.
%For the second statement, every nonempty coalition has $r_S\ge\lmin$, and a robust $(2-\lmin)$-block by $S$ is also a robust $(2-r_S)$-block, since $2-\lmin\ge2-r_S$.
\end{proof}

\Cref{thm:concave-upper} can be extended to the case where agents have different entitlements. The following theorem formalizes this and its proof follows by essentially replacing $|S|/n$ with the sum of entitlements of agents in $S$ in the proofs of \Cref{lem:concave-key,thm:concave-upper}.

\begin{theorem}[Unequal entitlement]\label{cor:concave-unweighted}
Suppose each agent $i \in N$ has entitlement $\lambda_i> 0$ such that $\sum_i \lambda_i = 1$. Then, every MNW outcome $x^\star \in arg\max_{x \in \simplex} \Pi_i \ u_i(x)^{\lambda_i}$ is in the $(2-\min_i \lambda_i)$-robust core for continuous concave utilities. %, and no coalition $S$ robustly $(2-\frac{|S|}n)$-blocks it.
\end{theorem}

% \begin{remark}
% The guarantee $2-r_S$ improves with the size of the coalition: for the grand coalition ($r_S=1$) it is exact Pareto optimality, and for a coalition with half of the entitlement it is $\frac32$. The bound uses only the completion $q=x^\star$; in particular, the same factor holds for the weaker notion in which the coalition's remaining budget is spent as in $x^\star$.
% \end{remark}

For monotone utilities, \cref{lem:core-vs-robust} transfers the guarantee to the standard core.

% \begin{corollary}\label{cor:concave-core}
% If all utilities are monotone, concave, nonnegative, and continuous on $\X$, every MNW outcome is in the $(2-\lmin)$-core, and no coalition $S$ $(2-r_S)$-blocks it.
% \end{corollary}

\paragraph{Comparison with {\cite[Corollary~3.5]{MSWW22}}.}

\label{rem:msww}
Munagala, Shen, Wang, and Wang show that with equal entitlements and monotone concave utilities, a maximum Nash welfare outcome lies in the $2$-core (\cref{def:core}). Our \Cref{thm:concave-upper} differs from this statement in three respects. First, \Cref{thm:concave-upper} concerns the robust core, which is a strictly stronger notion than core (\Cref{ex:lindahl-not-robust}). Second, we prove a sharper factor of $2-1/n$ for the robust core whereas they show a $2$-core guarantee, which can be recovered from \Cref{thm:concave-upper,lem:core-vs-robust}. Lastly, the proof of~\cite[Theorem~3.4]{MSWW22}, which gets used to prove \cite[Corollary~3.5]{MSWW22}, uses monotonicity of utility functions; comparatively our proof requires only nonnegativity and concavity.

\subsection{Matching Lower Bound For Nash Welfare}\label{subsection:MNW-lower-bound-nonmonotone}

We now show that the guarantee of \Cref{thm:concave-upper} is tight: for every $n\ge4$, the factor $2-\frac1n$ cannot be improved maximizing Nash welfare, even with only two alternatives and monotone, piecewise-linear, concave utilities. Throughout this subsection, there are $m=2$ alternatives, $n\ge4$. The utility function of the first agent will be $u_1(y)=\min\{b+y_1,\ 1-b+y_2\}$ where $b\coloneqq \frac{1}{n-1}.$
We use the following three facts about $b$. First, $b<1$. Second,
\begin{equation}\label{eq:lb-condition}
    b+\frac1n\le1-b,
\end{equation}
because $1-2b-\frac1n\ge0$ is equivalent to $n^2-4n+1\ge0$, which holds for every integer $n\ge4$. Third,
\begin{equation}\label{eq:lb-ratio}
    \frac{b+\frac1n}{b}=1+\frac{n-1}{n}=2-\frac1n.
\end{equation}

We now formally state and prove the lower bound.

\begin{theorem}\label{thm:concave-lower}
For every $n\ge4$, there is an instance with $n$ agents, two alternatives, and monotone, piecewise-linear, concave utilities on $X_2 = \{x \in [0,1]^2 : x_1 + x_2 \leq 1\}$ whose MNW outcome $x^\star$ is unique and lies neither in the $\alpha$-core nor in the $\alpha$-robust core, for any $\alpha<2-\frac1n$. %The blocking coalition is a single agent. Hence the factor $2-\frac1n$ in \Cref{thm:concave-upper} is tight.
\end{theorem}
\begin{proof}
Let the utility functions of the agents be,
\begin{equation}\label{eq:lb-utilities}
    u_1(y)=\min\{b+y_1,\ 1-b+y_2\}\qquad\text{and}\qquad u_i(y)=y_2\quad(i\ge2),\qquad \forall y\in X_2 .
\end{equation}
These utilities are minima of nondecreasing linear functions, hence monotone and concave, and they are nonnegative on $X_2$ because $b<1$.

We will show that this instance has a unique MNW allocation and then we will show that it does not lie in $\alpha$-core for $\alpha< 2-\frac{1}{n}$. We first maximize the logarithm of Nash welfare $L$ over $\Delta_2$; since the utilities are monotone, MNW will lie on $\Delta_2$. Note that $y_2=1-y_1$, so
\begin{equation}\label{eq:lb-on-simplex}
    u_1(y)=\min\{b+y_1,\ 2-b-y_1\}=1-|y_1-(1-b)|,\qquad u_i(y)=1-y_1\quad(i\ge2).
\end{equation}
On the part of $\Delta_2$ with $y_1\in[0,1-b]$ we have $u_1(y)=b+y_1$, so, as a function of $y_1$,
\[
    L(y)=\frac1n\log(b+y_1)+\frac{n-1}{n}\log(1-y_1),\qquad \frac{dL}{dy_1}=\frac{1}{n(b+y_1)}-\frac{n-1}{n(1-y_1)}.
\]
At $y_1=0$ the derivative is $\frac{1}{nb}-\frac{n-1}{n}=0$, and $L$ is strictly concave in $y_1$ on $[0,1-b]$, so it is strictly decreasing there. For $y_1\in[1-b,1]$, both $u_1(y)=2-b-y_1$ and $u_i(y)=1-y_1$ are decreasing in $y_1$, the latter strictly. Hence $(0,1)$ is the unique maximizer of $L$ over $\Delta_2$.

It is also the unique maximizer over $X_2$. Let $y\in X_2 \setminus \Delta_2$. Then there always exists a $y' \in \Delta_2$ such that $y' \geq y,$\footnote{Two points $y, y' \in \mathbb{R}^m$ satisfy $y' \geq y$ if and only if $y'_i \geq y_i$ for all $i \in M$.} such that $y' \neq (0,1)$. By monotonicity of valuations we have $L(y) \leq L(y') < L((0,1))$. Thus $x^\star=(0,1)$ is the unique MNW solution, with $u_1(x^\star)=b$.

% by monotonicity, $L(y)\le L(y')$. If $y_1>0$, then $y'\ne(0,1)$, so $L(y')<L((0,1))$. If $y_1=0$, then $y_2<1$, so every agent $i\ge2$ has $u_i(y)<1=u_i((0,1))$, while $u_1(y)\le b=u_1((0,1))$. In both cases $L(y)<L((0,1))$. 

Now we consider the coalition $\{1\}$. The bundle $y=(\frac1n,0)$ has $\|y\|_1=\frac1n$ and, by~\eqref{eq:lb-condition} and~\eqref{eq:lb-ratio},
\[
    u_1(y)=\min\Bigl\{b+\frac1n,\ 1-b\Bigr\}=b+\frac1n=\Bigl(2-\frac1n\Bigr)u_1(x^\star).
\]
Hence $\{1\}$ $\alpha$-blocks $x^\star$ for every $\alpha<2-\frac1n$, so $x^\star$ is not in the $\alpha$-core. Since the utilities are monotone, \Cref{lem:core-vs-robust} shows that $x^\star$ is not in the $\alpha$-robust core either.
\end{proof}

%At the worst completion, agent~$1$'s improvement is exactly a factor $2-\frac1n$. The construction therefore rules out every $\alpha<2-\frac1n$ but not $\alpha=2-\frac1n$ itself, in agreement with \Cref{thm:concave-upper}, which excludes a strict improvement by that factor. The condition $n\ge4$ cannot simply be dropped: for $n=3$, agent~$1$ can improve by a factor of only $\frac43$ in the same instance, even with its best proposal. Determining the tight factor for $n\in\{2,3\}$ is left open.

\paragraph{Normalized $\ell_\rho$ utilities.}
The same instance also shows tightness for distance-based utilities, which are not monotone and for which only the robust core is defined. For $\rho\in[1,\infty]$, let $D_\rho$ be the $\ell_\rho$-diameter of $\Delta_2$, i.e., $D_\rho=2^{1/\rho}$ for $\rho<\infty$ and $D_\infty=1$. The \emph{normalized $\ell_\rho$ utility} of an agent with an \emph{ideal outcome} $\theta\in\Delta_2$ is
\[
    u(x)=1-\frac{\|x-\theta\|_\rho}{D_\rho},\qquad x\in\Delta_2 .
\]
Since the vector $x-\theta=(x_1-\theta_1)\cdot(1,-1)$ for $x,\theta\in\Delta_2$, we have $\|x-\theta\|_\rho=D_\rho\,|x_1-\theta_1|$, and hence $u(x)=1-|x_1-\theta_1|$ for every $\rho\in[1,\infty]$. These utilities are concave, nonnegative, and continuous on $\Delta_2$, but not monotone.

\begin{corollary}\label{cor:concave-lower-lp}
For every $\rho\in[1,\infty]$ and every $n\ge4$, there is an instance with $n$ agents, two alternatives, and normalized $\ell_\rho$ utilities whose MNW outcome $x^\star$ is unique and is not in the $\alpha$-robust core for any $\alpha<2-\frac1n$.
\end{corollary}
\begin{proof}
Let agent $1$ have ideal outcome $(1-b,\,b)$ and every other agent have ideal outcome $(0,1)$. Their normalized $\ell_\rho$ utilities are $1-|x_1-(1-b)|$ and $1-x_1$, which by~\eqref{eq:lb-on-simplex} coincide on $\Delta_2$ with the utilities~\eqref{eq:lb-utilities} used in the instance of \Cref{thm:concave-lower}. %Both the MNW outcome over $\Delta_2$ and the robust core depend only on the utilities' values on $\Delta_2$: a robust block compares $u_1(x^\star)$ with $u_1(\frac1n p+(1-\frac1n)q)$, where $x^\star$, $p$, and $q$ lie in $\Delta_2$, and hence so does $\frac1n p+(1-\frac1n)q$. 
Therefore the MNW outcome is again the unique point $x^\star=(0,1)$, and following the proof of \Cref{thm:concave-lower}, agent $1$ continues to $\alpha$-robustly block $x^\star$ for $\alpha < 2-1/n$.
\end{proof}

\begin{remark}{(Unequal entitlements).}
The lower bound extends to arbitrary entitlements, showing that the bound $2-\min_i \lambda_i$ of \Cref{cor:concave-unweighted} is tight whenever $\min_i \lambda_i\le2-\sqrt3$. Let agent~$1$ have the minimum entitlement $\lambda:=\min_i \lambda_i\le2-\sqrt3$, let the other agents have arbitrary entitlements summing to $1-\lambda$, and set $b:=\lambda/(1-\lambda)$, so that $b=\frac1{n-1}$ when $\lambda=\frac1n$. The proofs of \Cref{thm:concave-lower,cor:concave-lower-lp} go through after replacing $\frac1n$ by $\lambda$, $\frac{n-1}{n}$ by $1-\lambda$, and $L$ by the weighted objective $\sum_i\lambda_i\log u_i$, with the share of a coalition given by the sum of its members' entitlements (\Cref{lem:core-vs-robust} holds verbatim with such shares). Condition~\eqref{eq:lb-condition} becomes $b+\lambda\le1-b$, which is equivalent to $\lambda^2-4\lambda+1\ge0$, i.e., $\lambda\le2-\sqrt3$, and~\eqref{eq:lb-ratio} becomes $(b+\lambda)/b=2-\lambda$. Hence the MNW outcome of this instance lies outside the $\alpha$-core and the $\alpha$-robust core for every $\alpha<2-\min_i \lambda_i$, and the corresponding normalized $\ell_\rho$ instance lies outside the $\alpha$-robust core for every such $\alpha$.
\end{remark}

\subsection{Computation via Convex Programming}\label{subsection:MNW-computation-Nonmonotone}

Now we show that MNW solutions can be computed, with arbitrary precision, using a convex program. Note that MNW solutions can be irrational coordinates and hence exact computation is not possible. Since $\log u_i$ is concave wherever $u_i>0$, maximizing $L$ over $\simplex$ is a convex program. The following version of \cref{thm:concave-upper} shows that approximate MNW solutions achieve approximate robust core guarantees.

\begin{lemma}\label{lem:concave-stability}
Let $x^\star$ be an MNW outcome and $\hat x\in\simplex$ be another outcome satisfying $L(\hat x)\ge L(x^\star)-\eta$ for some $\eta \leq \frac{1}{12n}$. Then for any $\delta \in [\sqrt{12n\eta},1]$, the solution $\hat x$ is in the $(2-1/n+\delta)$-robust core.

%, and let $\delta\in(0,1]$. If $\eta\le\delta^2\lmin/12$, then no coalition $S$ robustly $(2-r_S+\delta)$-blocks $\hat x$; in particular, $\hat x$ is in the $(2-\lmin+\delta)$-robust core.
\end{lemma}
\begin{proof}
Note that the interval $[\sqrt{12n\eta},1]$ is nonempty because $\eta\le\frac1{12n}$. Fix $\delta$ in this interval. Since $L(\hat x)\ge L(x^\star)-\eta>-\infty$, we have $u_i(\hat x)>0$ for all $i\in N$.

We show that no coalition $S$ robustly $(2-\frac{|S|}n+\delta)$-blocks $\hat x$. This suffices: since $|S|\ge1$, we have $2-\frac{|S|}n+\delta\le2-\frac1n+\delta$, so a robust $(2-\frac1n+\delta)$-block by $S$ would also be a robust $(2-\frac{|S|}n+\delta)$-block.

Towards a contradiction, suppose that a coalition $S$ robustly $\alpha$-blocks $\hat x$ via a proposal $p\in\simplex$, where $\alpha=2-r+\delta$ and $r:=\frac{|S|}n\in[\frac1n,1]$. Taking the completion $q=\hat x$ in the definition of a robust block gives $u_i(r p+(1-r)\hat x)>\alpha\,u_i(\hat x)$ for every $i\in S$, which is the hypothesis~\eqref{eq:key-hyp} of \Cref{lem:concave-key}. Let $t:=\frac{\delta r}{6}$,
so that $0<t\le r$ and $t\le\frac16$. By \Cref{lem:concave-key}, $L(z_t)-L(\hat x)>\Phi_{\alpha,|S|}(t)$, where $z_t=tp+(1-t)\hat x$ and
\[
    \Phi_{\alpha,|S|}(t)=r\log\Bigl(1+\frac{t(\alpha-1)}{r}\Bigr)+(1-r)\log(1-t),\qquad \alpha-1=1-r+\delta .
\]
We bound $\Phi_{\alpha,|S|}(t)$ from below using $\log(1+s)\ge s-\frac{s^2}2$ for $s\ge0$ and $\log(1-t)\ge-t-t^2$ for $t\in[0,\frac12]$:
\begin{align*}
    \Phi_{\alpha,|S|}(t)&\ge t(1-r+\delta)-\frac{t^2(1-r+\delta)^2}{2r}-(1-r)(t+t^2)\\
    &= t\delta-t^2\Bigl(\frac{(1-r+\delta)^2}{2r}+1-r\Bigr)\ \ge\ t\delta-\frac{3t^2}r .
\end{align*}
The last step uses $1-r+\delta\le2$ (as $\delta\le1$), so that $\frac{(1-r+\delta)^2}{2r}\le\frac2r$, and $1-r\le1\le\frac1r$. At $t=\frac{\delta r}6$ the right-hand side equals $\frac{\delta^2r}6-\frac{\delta^2r}{12}=\frac{\delta^2r}{12}$. Since $z_t\in\simplex$, the optimality of $x^\star$ gives
\[
    L(x^\star)\ \ge\ L(z_t)\ >\ L(\hat x)+\frac{\delta^2r}{12}\ \ge\ L(x^\star)-\eta+\frac{\delta^2}{12n}\ \ge\ L(x^\star),
\]
where the third inequality uses $L(\hat x)\ge L(x^\star)-\eta$ and $r\ge\frac1n$, and the last uses $\delta^2\ge12n\eta$. This is a contradiction, so no coalition $S$ robustly $(2-\frac{|S|}n+\delta)$-blocks $\hat x$, and hence $\hat x$ is in the $(2-\frac1n+\delta)$-robust core.
\end{proof}

\begin{remark}[Unequal entitlements]
The same argument applies when agents have entitlements $\lambda_i>0$ with $\sum_i\lambda_i=1$, with $L(x)=\sum_i\lambda_i\log u_i(x)$ and the share of a coalition $S$ given by $\sum_{i\in S}\lambda_i\ge\min_i \lambda_i$. Replacing $\frac1n$ by $\min_i \lambda_i$ throughout gives the following: if $L(\hat x)\ge L(x^\star)-\eta$ for some $\eta\le\frac{\min_i \lambda_i}{12}$, then for every $\delta\in[\sqrt{12\eta/\min_i \lambda_i},1]$, $\hat x$ is in the $(2-\min_i \lambda_i+\delta)$-robust core.
\end{remark}
% \begin{proof}
% Suppose $S$ with share $r$ robustly $\alpha$-blocks $\hat x$ with $\alpha=2-r+\delta$. Let $t=\delta r/6$, so $t\le r$ and $t\le\frac16$. Using $\log(1+s)\ge s-s^2/2$ for $s\ge0$ and $\log(1-t)\ge-t-t^2$ for $t\in[0,\frac12]$,
% \[
%     \Phi_{\alpha,r}(t)\ge t(1-r+\delta)-\frac{t^2(1-r+\delta)^2}{2r}-(1-r)(t+t^2)
%     = t\delta-t^2\Bigl(\frac{(1-r+\delta)^2}{2r}+1-r\Bigr)\ge t\delta-\frac{3t^2}r,
% \]
% since $1-r+\delta\le2$ and $1-r\le\frac1r$. At $t=\delta r/6$ the right-hand side is $\frac{\delta^2r}6-\frac{\delta^2r}{12}=\frac{\delta^2r}{12}$. Since the robust block gives \eqref{eq:key-hyp} with strict inequalities, \cref{lem:concave-key} yields
% \[
%     L(x^\star)\ge L(z_t)>L(\hat x)+\frac{\delta^2r}{12}\ge L(x^\star)-\eta+\frac{\delta^2\lmin}{12}\ge L(x^\star),
% \]
% a contradiction. (The first inequality is the optimality of $x^\star$; note $u_i(\hat x)>0$ for all $i$ because $L(\hat x)>-\infty$.) The final statement follows as in \cref{thm:concave-upper}.
% \end{proof}

We state the algorithmic consequence of \Cref{lem:concave-stability} for two input models. In the \emph{explicit model}, each $u_i(x)=\min_{k\in[K_i]}(\langle a_{ik},x\rangle+c_{ik})$ is a minimum of explicitly listed rational affine functions; this covers linear, Leontief, capped linear, and normalized $\ell_1$ and $\ell_\infty$ utilities. In the \emph{oracle model}, each $u_i$ is concave and $\Lambda$-Lipschitz on $\simplex$, can be evaluated to any additive accuracy $\eps$ in time polynomial in the input size and $\log(1/\eps)$, and we are given a rational $\bar x\in\simplex$ and a rational $\mu>0$ with $u_i(\bar x)\ge\mu$ for all $i$.

\begin{theorem}\label{thm:concave-algo}
In both oracle model and explicit model, for every rational $\delta\in(0,1]$ an outcome in the $(2-1/n+\delta)$-robust core can be computed in time polynomial in the input size, $n$, and $\log(1/\delta)$. %In particular, with equal entitlements an outcome in the $(2-\frac1n+\delta)$-robust core can be computed in time polynomial in the input size and $\log(1/\delta)$. %If utilities are also monotone, the outcome is in the $(2-\lmin+\delta)$-core.
\end{theorem}
\begin{proof}
By \cref{lem:concave-stability} it suffices to compute $\hat x\in\simplex$ with $L(\hat x)\ge\max_{x \in \simplex}L(x) -\eta$ for $\eta=\delta^2/12n$. To accomplish this, we first confine the optimization to a region where all utilities are bounded away from zero.

Let $\mu>0$ be such that some known $\bar x$ has $u_i(\bar x)\ge\mu$ for all $i$. In the explicit model, $\mu$ and $\bar x$ are the optimal value and an optimal vertex of the linear program $\max\{s:\ x\in\simplex,\ \langle a_{ik},x\rangle+c_{ik}\ge s\ \forall i,k\}$, and both have polynomial encoding length. In the oracle model, $\bar x$ and $\mu$ are given. Additionally, let $U\ge1$ be an upper bound on all utilities over $\simplex$. In the explicit model, $U$ can be computed by linear programming, and in the explicit model, using Lipschitzness of $u_i$ we have $u_i(x) \leq u_i(\bar x) + \Lambda \|x - \bar x\|_1 \leq u_i(\bar x) + 2\Lambda$, hence, $U = u_i(\bar x) + 2\Lambda$.

We will now show that the function $L$ is bounded from below. If $L(x)\ge L(\bar x)$, then for every $i \in N$,
\[
    \frac{1}{n} \log u_i(x)\ge L(\bar x)-\sum_{k\ne i}\frac{1}{n} \log U\ge\log\mu-\log U,
\]
therefore $u_i(x)\ge\mu':=(\mu/U)^{n}$, and $\log(1/\mu')$ is polynomial in the input size and $n$. Hence $\max_{x \in \simplex} L(x)$ equals the maximum of the concave function $L$ over the convex set $C=\{x\in\simplex:\ u_i(x)\ge\mu'\ \forall i\}$, on which $L$ is bounded and Lipschitz with constants having polynomial encoding length.

In the explicit model, $C$ is a polytope given by explicit linear inequalities, and $L$ is a separable concave function of the slack variables. Therefore, an additively $\eta$-optimal solution can be computed by the ellipsoid method or by interior-point methods in time polynomial in the encoding length and $\log(1/\eta)$~\cite{GLS93,NN94}. 

In the oracle model, $C$ contains the ball (relative to the affine hull of $\simplex$, intersected with $\simplex$) of radius $(\mu-\mu')/\Lambda$ around $\bar x$ by the Lipschitz condition, so $C$ is a well-bounded convex body with a weak membership oracle. Weak optimization of a concave function given by a weak evaluation oracle over such a body runs in polynomial time~\cite[Ch.~4]{GLS93}.
%The last sentence of the theorem follows from \cref{lem:core-vs-robust}.
\end{proof}

\begin{remark}
\Cref{thm:concave-algo} only uses that $\hat x$ nearly maximizes the Nash objective, so any first-order method for the Eisenberg--Gale-type program, such as proportional response dynamics in the linear case~\cite{KP25}, gives the same guarantee once it reaches additive accuracy $\delta^2/12n$.
\end{remark}

\section{Nash Welfare and Subhomogeneous Utilities: Beyond Concavity}\label{sec:subhom}

In this section we focus on utility functions that are continuous, monotone, and subhomogeneous, and some outcome gives every agent positive utility. Concavity is not assumed. 

In \Cref{sec:subhom-empty} we show that even approximate core may be empty for monotone subhomogeneous utilities. Despite this, in \Cref{thm:subhom-upper} we show that Nash welfare maximization always results in an outcomes that lies in $e$-robust core. Complementing this, in \Cref{subsection:subhomogeneous-Nash-lower-bound} we show that this guarantee is tight for Nash welfare. 

\subsection{Emptyness of Core for Subhomogeneous Utilities}\label{sec:subhom-empty}

For monotone concave utilities, a core solution always exists; the results of Foley~\cite{Foley1970} guarantee Lindahl equilibria, which satisfy the core guarantee. Interestingly this universal existence guarantee for the core no longer holds for subhomogeneous utilities. In this following theorem (\Cref{thm:subhom-empty}) we show that, in fact, no approximation factor below $\frac{3+\sqrt{17}}6\approx1.187$ of the core can be guaranteed. 

\begin{theorem}\label{thm:subhom-empty}
There exists an instance with three agents and monotone subhomogeneous utilities whose $\alpha$-core (and hence $\alpha$-robust core) is empty for every $\alpha<\alpha^\ast:=\frac{3+\sqrt{17}}{6}\approx1.187$.
\end{theorem}
\begin{proof}
We consider an instance having three agents and three goods $g_1,g_2,g_3$. Let $\beta:=\frac{1+\sqrt{17}}{4}\approx1.28$, and let the utility of each agent $i\in N$ be
\[
    u_i(x)=\max\bigl\{\beta\,x_{g_i},\ x_{g_{i+1}}\bigr\},
\]
where the indices are taken modulo $3$. Thus, agent $i$ likes its own good $g_i$ best, and its second good $g_{i+1}$ is the favorite of agent $i+1$. These utilities are continuous, monotone, and subhomogeneous. Throughout the subsequent proof we will use that, for any $t$, $u_i(x)\ge t$ holds if and only if $\beta x_{g_i}\ge t$ or $x_{g_{i+1}}\ge t$.

Towards a contradiction, we assume that some outcome $x\in\simplex$ lies in the $\alpha$-core for some fixed $\alpha\in[1,\alpha^\ast)$. Write $\theta:=\frac{1}{3\alpha}$. We will derive two necessary conditions for the approximate core guarantee to hold and show that they contradict with each other.

\emph{Two necessary conditions for the core.} Since $x$ is in $\alpha$-core, no coalition $\alpha$-blocks it. We focus on singletons and pairs.
\begin{itemize}
\item \emph{Singletons.} Agent $i$ alone can spend its share on its favorite good $g_i$ and obtain utility $\frac\beta3$. Since $\{i\}$ does not $\alpha$-block $x$, we have $\frac\beta3\le\alpha u_i(x)$, i.e.,
\begin{equation}\label{eq:cyclic-single}
    u_i(x)\ge\beta\theta\qquad\text{for each agent }i \in N.
\end{equation}
\item \emph{Pairs.} The pair $\{i,i+1\}$ can spend its share on $g_{i+1}$, which gives agent $i$ utility $\frac23$ and agent $i+1$ utility $\frac{2\beta}3$. Since $\{i,i+1\}$ does not $\alpha$-block $x$, we have $\frac23\le\alpha u_i(x)$ or $\frac{2\beta}{3}\le\alpha u_{i+1}(x)$, i.e.,
\begin{equation}\label{eq:cyclic-pair}
    u_i(x)\ge2\theta\quad\text{or}\quad u_{i+1}(x)\ge2\beta\theta\qquad\text{for each agent }i \in N.
\end{equation}
\end{itemize}

We now show that~\eqref{eq:cyclic-single} and~\eqref{eq:cyclic-pair} cannot hold simultaneously, by showing that the coordinates of $x$ would sum to more than $1$. To assist with this, we will make use of the following inequalities.

\begin{claim}\label{claim:subhomogeneous-non-existence}
    The following inequalities hold
    \[(1+2\beta)\,\theta>1\ \ \text{ and }\ \ 2\Bigl(\frac{1+\beta}{\beta}\Bigr)\theta>1.\]%, \qquad 4\theta > 1, \ \ \text{ and }\ \  \frac{6\theta}{\beta}>1\]
\end{claim}
\begin{proof}
The number $\beta$ is the positive root of $2\beta^2-\beta-2=0$, i.e., $2(1+\beta)=\beta(1+2\beta)$. Hence $\frac{2(1+\beta)}{3\beta}=\frac{1+2\beta}{3}=\alpha^\ast$. Since $\alpha<\alpha^\ast$ we get $(1+2\beta)\,\theta>1$ and $2\Bigl(\frac{1+\beta}{\beta}\Bigr)\theta>1$.
\end{proof}
%The number $\beta$ is the positive root of $2\beta^2-\beta-2=0$, i.e., $2(1+\beta)=\beta(1+2\beta)$. Hence $\frac{2(1+\beta)}{3\beta}=\frac{1+2\beta}{3}=\alpha^\ast$, and since $\alpha<\alpha^\ast$ we get
% \begin{equation}\label{eq:cyclic-cond}
%     (1+2\beta)\,\theta>1\qquad\text{and}\qquad 2\Bigl(1+\frac1\beta\Bigr)\theta>1 .
% \end{equation}
% {\color{cyan}Since $1<\beta<2$, we have $1+\frac1\beta<2$ and $1+\frac1\beta<\frac3\beta$, so the second inequality in~\eqref{eq:cyclic-cond} also gives
% \begin{equation}\label{eq:cyclic-cond-2}
% 4\theta>1\qquad\text{and}\qquad\frac{6\theta}{\beta}>1 .
% \end{equation}}

We now consider two cases based on whether the utilities of agents are more than $2\beta \theta$.

\emph{{\bf Case 1:} $u_j(x)<2\beta\theta$ for every agent $j \in N$.} Here, the second alternative of~\eqref{eq:cyclic-pair} never holds, so it must be the case that $u_i(x)\ge2\theta$ for every agent $i$. Since $u_i(x) = \max
\{\beta\,x_{g_i},\ x_{g_{i+1}}\}$, either $\beta\,x_{g_i} \ge 2 \theta$ or $x_{g_{i+1}} \ge 2 \theta$. However, $x_{g_{i+1}} \ge 2 \theta$ cannot happen since this would imply $u_{i+1}(x) \geq 2\beta \theta$. Hence, $\beta\,x_{g_i} \ge 2 \theta$ for all $i \in N$, which leads us to a contradiction,

\[
    x_{g_1}+x_{g_2}+x_{g_3}\ \ge\ \frac{6\theta}{\beta}\ \geq 2\Bigl(\frac{1+\beta}{\beta}\Bigr)\theta >\ 1,
\]

where the penultimate inequality follows from $3 \geq 1+\beta$ and the last inequality from Claim \ref{claim:subhomogeneous-non-existence}.

% If some agent $i$ had $x_{g_{i+1}}\ge2\theta$, then agent $i+1$ would have $u_{i+1}\ge\beta x_{g_{i+1}}\ge2\beta\theta$, which is excluded in this case. Hence $\beta x_{g_i}\ge2\theta$ for every $i$, and by~\eqref{eq:cyclic-cond-2}
% \[
%     x_{g_1}+x_{g_2}+x_{g_3}\ \ge\ \frac{6\theta}{\beta}\ >\ 1,
% \]
% a contradiction.

\emph{{\bf Case 2:} $u_j(x)\ge2\beta\theta$ for some agent $j\in N$.} Then either $\beta x_{g_j}\ge2\beta\theta$ or $x_{g_{j+1}}\ge2\beta\theta$, i.e., $x_{g_j}\ge2\theta$ or $x_{g_{j+1}}\ge2\beta\theta$. Note that agent $j-1$ values the goods $g_{j-1}$ and $g_j$, and agent $j+1$ values the goods $g_{j+1}$ and $g_{j-1}$. Since $\beta>1$, the singleton condition~\eqref{eq:cyclic-single} therefore gives us $u_{j-1}(x) \geq \theta$ and $u_{j+1}(x) \geq \theta$, which further imply
\begin{equation}\label{eq:cyclic-two-goods}
    x_{g_{j-1}}+x_{g_j}\ge\theta\qquad\text{and}\qquad x_{g_{j+1}}+x_{g_{j-1}}\ge\theta .
\end{equation}

We know that either $x_{g_j}\ge2\theta$ or $x_{g_{j+1}}\ge2\beta\theta$; based on this we consider two cases,
\begin{itemize}
\item \emph{If $x_{g_{j+1}}\ge2\beta\theta$}, then by the first inequality in~\eqref{eq:cyclic-two-goods} the three coordinates sum to at least $(1+2\beta)\theta>1$ (Claim \ref{claim:subhomogeneous-non-existence}), giving a contradiction.
\item \emph{If $x_{g_j}\ge2\theta$}, then it must be the case that $x_{g_{j+1}} < 2 \theta/\beta$ and $x_{g_{j-1}} < 2 \theta/\beta$; since otherwise using Claim \ref{claim:subhomogeneous-non-existence}, $x_{g_{j-1}} + x_{g_j} + x_{g_{j+1}}\ge 2\left(1 + \frac{1}{\beta}\right)\theta > 1$ implying a contradiction. This lets us bound the utility $u_{j+1}(x) = \max\{\beta x_{g_{j+1}}, x_{g_{j-1}} \} < 2\theta/\beta < 2\theta$. Given $u_{j+1}(x) < 2\theta$,~\Cref{eq:cyclic-pair} gives us $u_{j-1}(x) \geq 2\beta \theta$. Since $x_{g_{j-1}} < 2 \theta/\beta$, the only way $u_{j-1}(x) \geq 2\beta \theta$ is if $x_{g_j} \geq 2\beta \theta$. However, this again leads to a contradiction $x_{g_{j-1}}+x_{g_{j}}+x_{g_{j+1}} \geq (1+2\beta)\theta > 1$ (\cref{eq:cyclic-two-goods}).
\end{itemize}
% we apply~\eqref{eq:cyclic-pair} to the pair $\{j+1,j-1\}$, which gives $u_{j+1}\ge2\theta$ or $u_{j-1}\ge2\beta\theta$. This leaves four possibilities:
% \begin{itemize}[nosep]
% \item $\beta x_{g_{j+1}}\ge2\theta$: then $x_{g_j}+x_{g_{j+1}}\ge2\theta(1+\frac1\beta)>1$ by~\eqref{eq:cyclic-cond};
% \item $x_{g_{j-1}}\ge2\theta$: then $x_{g_j}+x_{g_{j-1}}\ge4\theta>1$ by~\eqref{eq:cyclic-cond-2};
% \item $\beta x_{g_{j-1}}\ge2\beta\theta$: then again $x_{g_{j-1}}\ge2\theta$, and $x_{g_j}+x_{g_{j-1}}\ge4\theta>1$;
% \item $x_{g_j}\ge2\beta\theta$: then by the second inequality in~\eqref{eq:cyclic-two-goods} the three coordinates sum to at least $(1+2\beta)\theta>1$.
% \end{itemize}
% Each possibility is a contradiction.
% \end{itemize}
% In every case the coordinates of $x$ sum to more than $1$, which is impossible. Hence the $\alpha$-core is empty. Since the utilities are monotone, every outcome in the $\alpha$-robust core is also in the $\alpha$-core (\Cref{lem:core-vs-robust}), so the $\alpha$-robust core is empty as well.
\end{proof}

% \begin{remark}
% \begin{enumerate}[label=(\alph*),nosep]
% \item The argument only uses blocks by singletons and pairs. Replacing every agent by $k$ identical copies (so that each original agent becomes a group of share $\frac13$) gives the same conclusion for every number of agents $n$ divisible by $3$.

The contrast between concave utilities and subhomogeneous utilities is interesting: for monotone concave utilities, $\alpha$-core outcomes exist for every $\alpha\geq1$; classical results of Foley~\cite{Foley1970} guarantee Lindahl equilibria, and hence exact core outcomes, under standard convexity and monotonicity assumptions. The non-concave utilities $\max\{\beta x_{g_i},x_{g_{i+1}}\}$ in \Cref{thm:subhom-empty} creates a Condorcet-like cycle among the three agents that rules out a stable core solution.

\subsection{An $e$-approximate Core Guarantee via Nash Welfare}

\begin{theorem}\label{thm:subhom-upper}
Let all utilities be continuous, monotone, and subhomogeneous on $\X$, and let $x^\star$ be an MNW outcome. Then $x^\star$ is in the $K_n$-robust core (therefore $K_n$-core), where
\[
    K_n\coloneqq \Bigl(\frac{n}{n-1}\Bigr)^{n-1}<e .
\]
%In particular, $x^\star$ is in the $e$-core and in the $e$-robust core.
\end{theorem}
\begin{proof}
Throughout the proof, let $P(x)=\prod_{i\in N}u_i(x)$ denote the Nash product; with equal entitlements, maximizing the Nash welfare is the same as maximizing $P$. By assumption $P(x^\star)>0$, so $u_i(x^\star)>0$ for every agent $i$. Moreover, since the utilities are monotone, $x^\star$ maximizes $P$ over all of $\X$, not only over $\simplex$.%: any $y\in\X$ can be padded to a full outcome $y'\in\simplex$ with $y'\ge y$, and then $P(y)\le P(y')\le P(x^\star)$.

Let $\alpha:=K_n$, and suppose, towards a contradiction, that a nonempty coalition $S$ with $k:=|S|$ members robustly $\alpha$-blocks $x^\star$. Write $r:=\frac kn$. We may assume $1\le k\le n-1$ because if $k=n$, then the coalition $S = N$ can propose an allocation $p \in \simplex$ where each agent $i$ improves, i.e., $u_i(p) > \alpha u_i(x^\star) \geq u_i(x^\star)$, contradicting the optimality of $x^\star$.

To arrive at a contradiction, we now construct an outcome $z\in\X$ that keeps a $(1-r)$-fraction of $x^\star$ and will have a higher Nash welfare than $x^\star$. Suppose $S$ robustly $\alpha$-blocks $x^\star$ via a proposal $p\in\simplex$. Let $z:=rp+(1-r)x^\star\in\simplex$, which is the outcome realized under the completion $q=x^\star$. Given this, we have
\begin{equation}\label{eq:subhom-members}
    u_i(z)>\alpha\,u_i(x^\star)\quad\text{for every }i\in S,\qquad\text{and}\qquad z\ge(1-r)\,x^\star .
\end{equation}

For every $j\notin S$, using monotonicity and then subhomogeneity give us
\begin{equation}\label{eq:subhom-outsiders}
    u_j(z)\ \ge\ u_j\bigl((1-r)\,x^\star\bigr)\ \ge\ (1-r)\,u_j(x^\star).
\end{equation}

Multiplying~\Cref{eq:subhom-members} over the $k \geq 1$ members of $S$ and~\eqref{eq:subhom-outsiders} over the $n-k$ agents not in $S$, and using $u_i(x^\star)>0$ for all $i\in N$, we get
\begin{equation}\label{eq:subhom-product}
    P(z)\ >\ \alpha^{k}\Bigl(1-\frac kn\Bigr)^{n-k}P(x^\star)\ =\ g(k)\,P(x^\star),
\end{equation}
where $g(\kappa):=\alpha^{\kappa}(1-\frac{\kappa}{n})^{n-\kappa}$ for real $\kappa\in[1,n)$.

We claim that $g$ is nondecreasing on $[1,n)$. To this end, we show that $\log g(\kappa)$ is nondecreasing by computing its derivative,
\begin{align*}
    \frac{d}{d\kappa}\log g(\kappa)&=\log\alpha-\log\Bigl(1-\frac\kappa n\Bigr)-1\\
    & \ge\ \log\alpha-\log\Bigl(1-\frac1n\Bigr)-1 \tag{$\kappa \geq 1$}\\
    &=\ n\log\frac{n}{n-1}-1 \tag{$\log\alpha=\log K_n=(n-1)\log\frac{n}{n-1}$}\\
    &\ge\ 0,
\end{align*}
where the last inequality uses $\log\frac{n}{n-1}=-\log(1-\frac1n)\ge\frac1n$. Hence, we get
\[
    g(k)\ \ge\ g(1)\ =\ K_n\Bigl(1-\frac1n\Bigr)^{n-1}\ =\ 1 .
\]

Combining this with~\eqref{eq:subhom-product} gives $P(z)>P(x^\star)$ for some $z\in\X$, contradicting the assumption that $x^\star$ is Nash welfare maximizing outcome. Therefore no coalition robustly $K_n$-blocks $x^\star$. Finally, note that $K_n<e$, so every robust $e$-block would also be a robust $K_n$-block, and $x^\star$ is in the $e$-robust core (and therefore $e$-core).
\end{proof}

% \begin{remark}
% \begin{enumerate}[label=(\alph*),nosep]
% \item With $\alpha=e$ in place of $K_n$, the function $g(\kappa)=e^{\kappa}(1-\frac\kappa n)^{n-\kappa}$ has logarithmic derivative $\log\frac{n}{n-\kappa}>0$, so $g(k)\ge g(1)=e(1-\frac1n)^{n-1}>1$; this gives the coarser $e$-core guarantee directly.
% \item The bound improves with the size of the coalition: taking $\alpha=K(\frac kn)=(1-\frac kn)^{-(n-k)/k}$ in~\eqref{eq:subhom-product} gives $g(k)=1$, so no coalition of size $k$ (robustly) $K(\frac kn)$-blocks $x^\star$. Since $K$ is decreasing (\Cref{lem:K}), the worst case is $k=1$, which gives $K(\frac1n)=K_n$.
% \end{enumerate}
% \end{remark}

The proof of \Cref{thm:subhom-upper} also extends to the case of unequal entitlements. This is formalized as the next theorem.

\begin{theorem}[Unequal entitlements]\label{thm:subhom-upper-weighted}
Let all utilities be continuous, monotone, and subhomogeneous on $\X$, let each agent $i\in N$ have entitlement $\lambda_i>0$ with $\sum_i\lambda_i=1$, and let $x^\star$ maximize the weighted Nash product $\prod_iu_i(x)^{\lambda_i}$. Then $x^\star$ is in the $K(\min_i \lambda_i)$-robust core, where $K(r)=(1-r)^{-(1-r)/r}$, and hence in the $e$-robust core.
\end{theorem}

The proof is the same as that of \Cref{thm:subhom-upper}, with the weighted Nash product in place of $P$ and the share $r_S = \sum_{i \in S} \lambda_i$ in place of $\frac kn$. To avoid duplication, we omit the proof. %Multiplying the weighted member and outsider inequalities gives $\prod_iu_i(z)^{\lambda_i}>\alpha^{r_S}(1-r_S)^{1-r_S}\prod_iu_i(x^\star)^{\lambda_i}$, and $\alpha^{r_S}(1-r_S)^{1-r_S}\ge1$ exactly when $\alpha\ge K(r_S)$. Since $K$ is decreasing (\Cref{lem:K}) and $r_S\ge\lmin$, a $K(\lmin)$-block by any coalition $S$ would also be a $K(r_S)$-block.

By \Cref{thm:subhom-upper}, every MNW outcome is in the $e$-core and by \Cref{thm:subhom-empty} $\alpha$-core may be empty for $\alpha < \frac{3+\sqrt{17}}6$. So the best universal factor for which the $\alpha$-core of monotone subhomogeneous utilities is always nonempty lies in $[\frac{3+\sqrt{17}}6,\,e]$. Closing the gap is an interesting open problem.

\subsection{Matching Lower Bound For Nash Welfare}\label{subsection:subhomogeneous-Nash-lower-bound}

In this section we construct a family instances which show that approximate core guarantee of \cref{thm:subhom-upper} is tight for Nash welfare. The construction and the bound is formally stated in \Cref{thm:subhom-lower}, and it works even if every agent, except one, has a linear utility function.

%The instance used in the proof has $n$ agents where every agent except one has a linear utility, and the only non-linear utility is a maximum of two linear functions. 

% \begin{theorem}\label{thm:subhom-lower}
% Let the entitlements be arbitrary with $\lambda_1=\lambda<1$, and let $1<\beta<K(\lambda)$. Consider two goods and
% \[
%     u_1(a,b)=\max\Bigl\{a,\ \frac{\beta}{\lambda}\,b\Bigr\},\qquad u_i(a,b)=a\quad(i\ge2).
% \]
% These utilities are continuous, monotone, and homogeneous of degree one, hence subhomogeneous. The unique MNW outcome is $x^\star=(1,0)$, with $u_i(x^\star)=1$ for all $i$, and the singleton $\{1\}$ both $\alpha$-blocks and robustly $\alpha$-blocks $x^\star$ for every $\alpha<\beta$. Consequently, for every $\alpha<K(\lmin)$ there is an instance whose unique MNW outcome is outside the $\alpha$-core and the $\alpha$-robust core. With equal entitlements this holds for every $\alpha<(\frac n{n-1})^{n-1}$, and no universal factor below $e$ is possible.
% \end{theorem}

\begin{theorem}\label{thm:subhom-lower}
    For every $\alpha < (\frac n{n-1})^{n-1} \leq e$, there exists an instance with monotone subhomogeneous utilities where there is a unique MNW outcome and it does not lie inside the $\alpha$-core.
\end{theorem}
\begin{proof}

There are $n$ agents and two goods $A,B$, and we write an outcome over these goods as $x = (x_1,x_2) \in X_m$. The utilities of the agents are
\[
    u_1(x)=\max\left\{x_1,\ n\beta\,x_2\right\},\qquad u_i(x)=x_1,\quad \text{ for }i\in N \setminus \{1\},
\]

where $\beta \in (1, (\frac n{n-1})^{n-1})$ is fixed.
Note that the $u_1$ is subhomogeneous but not concave. 

We begin by showing that $(1,0)$ is the unique MNW solution for this instance. The weighted log-Nash welfare is $L(x)=\lambda\log u_1(x)+(1-\lambda)\log x_1$. We consider two cases. First, if the utility $u_1(x) = x_1$, then we have $L(x) = \log x_1 \leq 0$; here the maximum value of $L(x)$ is achieved at $(1,0)$. For the second case, we have $u_1(x) = n\beta x_2$. Here, and we can write Nash welfare as

%On the branch where $u_1=a$, $L=\log a\le0$ with equality only at $(a,b)=(1,0)$. On the branch where $u_1=\frac\beta\lambda b$,
\[
    \NW(x)= (n\beta)^{\frac{1}{n}} \cdot x_2^{\frac{1}{n}} \cdot x_1^{1-\frac{1}{n}} \leq (n\beta)^{\frac{1}{n}} \cdot x_2^{\frac{1}{n}} \cdot (1-x_2)^{1-\frac{1}{n}}.
\]
We now use the fact that $g(x_2) = x_2^{\frac{1}{n}} \cdot (1-x_2)^{1-\frac{1}{n}}$ achieves its maximum at $x_2 = 1/n$. Hence, $NW(x) \leq \beta^{\frac{1}{n}} (1 - \frac{1}{n})^{1 - \frac{1}{n}} < 1$, where the last inequality follows from the choice of $\beta$. Thus, in the second case we have $L(x) < 0$. This implies that $(1,0)$ is the unique MNW solution where $u_i((1,0))=1$ for all $i$.

We will now show that $(1,0)$ does not lies in $\alpha$-core (hence, $\alpha$-robust core) for every $\alpha < \beta$; finally taking $\beta$ to the limit $(\frac n{n-1})^{n-1}$ will prove the theorem. To this end, we consider the singleton blocking coalition of agent $1$. The bundle $y=(0,1/n)$ results in $u_1(y)=\beta>\alpha \cdot 1 =\alpha\,u_1(x^\star)$, which shows that $\{1\}$ $\alpha$-blocks $(1,0)$, i.e., $(1,0)$ does not lie in $\alpha$-core. %For the robust block, take the proposal $p=(0,1)$: for every completion $q$, the realized outcome has $b\ge\lambda$, so $u_1\ge\beta$.

%The remaining statements follow by choosing $\beta\in(\alpha,K(\lmin))$ and letting agent $1$ be an agent of minimum entitlement, together with \cref{lem:K}.
\end{proof}

% \begin{example}[A factor larger than $2$]\label{ex:nine-fourths}
% With four agents of equal entitlement, take $u_1(a,b)=\max\{a,9b\}$ and $u_2=u_3=u_4=a$, i.e.\ $\beta=\frac94<K_4=\frac{64}{27}$. The Nash product is $\max\{a^4,9ba^3\}$, and $9ba^3\le9(1-a)a^3\le9\cdot\frac14\cdot(\frac34)^3=\frac{243}{256}<1$, so $x^\star=(1,0)$ is the unique MNW outcome. Agent $1$ spending its quarter on good $B$ obtains $u_1(0,\frac14)=\frac94$, robustly. Hence the Nash rule violates the $\alpha$-core and the $\alpha$-robust core for every $\alpha<\frac94$, which is impossible for concave utilities by \cref{thm:concave-upper}. Dividing $u_1$ by $9$ normalizes all utilities to $[0,1]$ without changing anything.
% \end{example}

\begin{remark}[Comparing the factor $2$ of~\cite{MSWW22}]
The $2$-approximation argument in~\cite[Theorem~3.4, Lemma~3.2]{MSWW22} uses concavity along every nonnegative direction from every starting point. The utility $\max\{x_1,n \beta x_2\}$ lacks this property: for fixed $x_1>0$, increasing $x_2$ first leaves the utility constant and then increases it linearly. It is, however, subhomogeneous along rays through the origin, which is all that \cref{thm:subhom-upper} needs. \Cref{thm:subhom-lower} thus shows that concavity is essential for the factor $2$, and that subhomogeneity alone leads to exactly the factor $e$.
\end{remark}

% \end{enumerate}
% \end{remark}
\section{PPAD-hardness of approximating the core}\label{sec:hardness}
We begin with a brief overview of search problems, total search problems, and the complexity class $\mathrm{PPAD}$.

\subsection{Search Problems and $\mathrm{PPAD}$}\label{sec:ppad}

A search problem is specified by a relation $R\subseteq\{0,1\}^*\times\{0,1\}^*$, where $x$ encodes an instance and $(x,y)\in R$ means that $y$ is a valid solution for $x$. Given $x$, the task is to find such a $y$, if one
exists, and otherwise report that no solution exists.
The class $\mathrm{FNP}$ consists of search problems for
which there exists a polynomial $p$ such that
$|y|\le p(|x|)$ whenever $(x,y)\in R$, and membership of
a pair $(x,y)$ in $R$ can be decided in time polynomial
in $|x|+|y|$.

The class $\mathrm{TFNP}$ consists of search problems in
$\mathrm{FNP}$ that are total: for every instance $x$,
there exists a solution $y$ such that $(x,y)\in R$.
This global totality requirement makes $\mathrm{TFNP}$
a semantic complexity class. Several syntactically defined
subclasses have been introduced to capture specific
combinatorial arguments guaranteeing totality, including
$\mathrm{PPA}$, $\mathrm{PLS}$, and $\mathrm{PPAD}$.
In this paper, we focus on $\mathrm{PPAD}$. Before defining
this class, we first introduce the following problem.

\textbf{\EOL.}
Consider a directed graph whose vertices are all binary
strings of length $n$, with each vertex having indegree
and outdegree at most one. Thus, the graph has $2^n$
vertices and consists of directed paths, directed cycles,
and isolated vertices. The graph is accessed through two
Boolean circuits, $\operatorname{Succ}$ and
$\operatorname{Pred}$, which encode successors and
predecessors: for distinct vertices $u$ and $v$, an edge
$u\to v$ exists if and only if
$\operatorname{Succ}(u)=v$ and $\operatorname{Pred}(v)=u$.
A circuit output equal to its input indicates that the
corresponding edge is absent. Although the graph can be
exponentially large, the edges incident to any vertex can
be determined in polynomial time by evaluating these
circuits. Given a source with indegree zero and outdegree
one, the goal is to find a different source or a sink,
that is, another vertex whose indegree differs from its
outdegree.

A solution to \EOL{} always exists, since the directed path
starting at the given source must terminate at a sink.
The class $\mathrm{PPAD}$ consists of the search problems
in $\mathrm{TFNP}$ that admit a polynomial-time search
reduction to \EOL{}. For a more detailed account of
$\mathrm{PPAD}$, see \cite{Pap94}.

The preprint~\cite{OpenAI26} claims a quasilinear reduction
from \EOL{} to the weak generalized-circuit problem.
Such a reduction would establish the PCP-for-PPAD
conjecture. Deligkas et al.~\cite{DFHM26} show that this
generalized-circuit problem reduces to $\delta$-\PC{}
for a suitable constant $\delta>0$. Since $\delta$-\PC{}
also belongs to $\mathrm{PPAD}$, the PCP-for-PPAD conjecture
implies that $\delta$-\PC{} is $\mathrm{PPAD}$-complete
for some constant $\delta>0$. In this paper, we establish
our hardness results by reducing from $\delta$-\PC{}.

\subsection{\PC{} Problem}\label{sec:hard-problems}

In \Cref{sec:nash-bargain}, we gave a polynomial-time algorithm for computing an $e/(e-1)$-$\RCore$ under general concave monotone utilities. A natural question is whether an exact $\RCore$ or core can be computed in polynomial time. Assuming the PCP-for-PPAD conjecture~\cite{DFHM26}, our reductions rule out such algorithms unless every problem in PPAD can be solved in polynomial time. In fact, the hardness holds for some fixed approximation factor strictly greater than one. Specifically, we show the following.
\[
    \delta\text{-}\PC
    \ \lep\ \text{apx-}\Pref
    \ \lep\ \text{apx-}\FHM
    \ \lep\ \text{apx-}\RCore,
\]
where all approximation parameters are absolute constants. Under the PCP-for-PPAD conjecture, $\delta$-\PC{} is PPAD-hard for a suitable constant $\delta>0$~\cite{OpenAI26,DFHM26}. The above chain therefore establishes PPAD-hardness of approximating $\RCore$. We now formally define \PC.

\begin{definition}[Pure circuit~\cite{DFHM24}]\label{def:pc}
A pure circuit $C=(V,G)$ has a set $V$ of wires and a set $G$ of gates. A gate is either $(\NOR,u,v,w)$ with inputs $u,v$ and output $w$, or $(\PUR,u,v,w)$ with input $u$ and outputs $v,w$, where $u,v,w$ are distinct. Every wire is the output of exactly one gate; cycles are allowed. An assignment $\sigma:V\to\{0,1,\bot\}$ satisfies
\begin{itemize}[nosep]
\item a NOR gate if $\sigma(u)=\sigma(v)=0$ implies $\sigma(w)=1$, and $\sigma(u)=1$ or $\sigma(v)=1$ implies $\sigma(w)=0$;
\item a PURIFY gate if $\sigma(u)\in\{0,1\}$ implies $\sigma(v)=\sigma(w)=\sigma(u)$, and $\sigma(u)=\bot$ implies $\{\sigma(v),\sigma(w)\}\cap\{0,1\}\ne\emptyset$.
\end{itemize}
In $\delta$-\PC, the task is to find an assignment satisfying at least $(1-\delta)|G|$ gates. The circuit has \emph{fan-out one} if every wire is an input of exactly one gate.
\end{definition}

\PC{} with $\delta=0$ is PPAD-complete~\cite{DFHM24}; the original formulation uses NAND gates, and NOR is obtained by exchanging the roles of $0$ and $1$.

\subsection{From $\delta$-\PC{} to Approximate Preference Games}\label{sec:circ-pref}
In this section, we present a polynomial-time reduction from an instance of \PC{} to an instance of preference games. We begin by defining a preference game instance as follows.
\begin{definition}[Preference games~\cite{KPRST13}]\label{def:pref}
There is a set $P$ of $n$ players. Each player $i$ has a strict preference list $L_i$ ending with $i$ itself. We write $k\succeq_ij$ if $k=j$ or $k$ precedes $j$ in $L_i$. A \emph{supported profile} is a $n\times n$ matrix $w\ge0$ with $\sum_jw_{ij}=1$ and $w_{ij}=0$ for $j\notin L_i$ for all $i\in P$. Let $v_j=w_{jj}$. Row $i$ of $w$ is \emph{good at tolerance $\eps$} if for every $j\in L_i$:
\[
    \text{(C)}\ \ w_{ij}\le v_j+\eps,\qquad\text{(PS)}\ \ \textstyle\sum_{k\succeq_ij}w_{ik}\ge1-\eps\ \text{ or }\ |w_{ij}-v_j|\le\eps .
\]
Given an instance of preference games, we define a graph as follows. All the players are vertices. An arc $i\to j$ is present when $j\succ_ii$, and let $I_j=\{i:j\succ_i i\}$ denotes the set of players who rank player $j$ above themselves. In $\Pref(\eps,\varrho)$, the task is to find a supported profile with at most $\varrho n$ bad rows. We define $\Pref^{3,2}(\eps,\varrho)$ to be the game instance with in-degree at most $3$ and out-degree at most $2$.
\end{definition}

We call condition (C) the \emph{capacity constraint} which tells that the weight player $i$ assigns to player $j$ can exceed $j$'s self-weight by at most $\eps$. Condition (PS) requires that either $i$ assigns at least $1-\eps$ of its weight to players it ranks at least as highly as $j$, or the weight it assigns to $j$ is within the $\eps$ distance to $j$'s self-weight. Whenever $i=j$, the conditions holds trivially, so only entries $j\ne i$ need checking. At tolerance $0$ these are exactly the equilibria of~\cite{KPRST13}.

Throughout this subsection, we assume that $C=(V,G)$ is a pure circuit with $|G|\ge 1$ gates. Our goal is to reduce the $\delta$-pure circuit problem to an approximate preference game. We begin by establishing some properties of $\eps$-equilibria in preference games. Consider a player $A$ with preference list $(X_1,\ldots,X_k,A)$, and recall that $v_j$ denotes the weight player $j$ assigns to itself. In an exact equilibrium, $A$ assigns itself the remaining weight, so $v_A=\max\{0,1-\sum_{j\in[k]}v_{X_j}\}$. The following lemma bounds how far $v_A$ can deviate from this value in an $\epsilon$-equilibrium.

\begin{lemma}[Short lists]\label{lem:short}
Let $w$ be supported and let row $A$ be good at tolerance $\eps$. Suppose the preference list of $A$ is $(X_1,\ldots,X_k,A)$, then $\bigl|v_A-\pos{1-\sum_tv_{X_t}}\bigr|\le k\eps$.
\end{lemma}

\paragraph{Reduction overview.} An instance of $\delta$-\PC{} consists of $\mathrm{NOR}$ and $\mathrm{PURIFY}$ gates. To reduce from this problem, we design gadgets that add new players and preference lists to the preference game. Even though a gadget may introduce several auxiliary players, it always designates a single output player, and the quantity we care about is the weight that this player puts on itself in an equilibrium (or $\eps$-equilibrium). We show how to compose these gadgets to mimic the $\mathrm{NOR}$ and $\mathrm{PURIFY}$ gates: after composition, the output player's self-weight in any $\eps$-equilibrium stays very close to the gate's intended output. Thus, given an $\eps$-equilibrium, we can simply round these self-weights to $0$, $1$, or $\perp$ to recover a valid solution to $\delta$-\PC{}, and both the construction and the rounding run in polynomial time.

We now introduce the \emph{gadgets} used in the reduction. Each gadget adds new players to the preference game and designates a single player as its output.
\begin{itemize}
    \item $\mathrm{NOT}(X)$: Create a player $A$ with preference list $(X,A)$ and return $A$.
    
    \item $\mathrm{COPY}(X)$: Compose two $\mathrm{NOT}$ gadgets and return $\mathrm{NOT}(\mathrm{NOT}(X))$.
    
    \item $\mathrm{SUM}(X,Y)$: Create players $S$ and $T$ with preference lists $(X,Y,S)$ and $(S,T)$, respectively, and return $T$.
    
    \item $\mathrm{DIFF}(X,Y)$: Let $A$ be the output of $\mathrm{NOT}(X)$. Create a player $B$ with preference list $(A,Y,B)$ and return $B$.
    
    \item $\mathrm{DOUBLE}(X)$: Let $U$ be the output of $\mathrm{COPY}(X)$ and return $\mathrm{SUM}(X,U)$.
    
    \item $\mathrm{HALF}(X)$: Let $A$ be the output of $\mathrm{NOT}(X)$. Create players $P$, $Q$, and $R$ with preference lists $(A,Q,P)$, $(A,R,Q)$, and $(A,P,R)$, respectively, and return $P$.
\end{itemize}

The \emph{ideal value} of a gadget is the self-weight of its output player in an exact equilibrium, expressed as a function of the input players' self-weights. Intuitively, each gadget implements the operation suggested by its name. For example, the ideal values of $\mathrm{NOT}(X)$ and $\mathrm{SUM}(X,Y)$ are $1-v_X$ and $\min\{1,v_X+v_Y\}$, respectively. The following lemma shows that, at tolerance $\eps$, each gadget's output player's self-weight remains close to its ideal value.
% A \emph{gadget} is a set of fresh players whose lists may also mention existing \emph{input} players; one of its players is its \emph{output}. A gadget \emph{computes $\varphi$ with error $\epsilon'$} if, whenever all of its own rows are good at tolerance $\eps$, the output's self-weight is within $\epsilon'$ of $\varphi$ evaluated at the \emph{actual} self-weights of the inputs.

\begin{lemma}[Arithmetic gadgets]\label{lem:gadgets}
The following are true at an $\eps$ equilibrium of a preference game.
\begin{center}\small

\begin{tabular}{@{}llll@{}}
\toprule
Gadget  & Ideal values & Error &  No. of created players\\\midrule
$\mathrm{NOT}(X)$  & $1-v_X$ & $\eps$ & 1\\
$\mathrm{COPY}(X)$  & $v_X$ & $2\eps$ & 2\\
$\mathrm{SUM}(X,Y)$  & $\min\{1,v_X+v_Y\}$ & $3\eps$ & 2\\
$\mathrm{DIFF}(X,Y)$  & $\pos{v_X-v_Y}$ & $3\eps$ & 2\\
$\mathrm{DOUBLE}(X)$  & $\min\{1,2v_X\}$ & $5\eps$ & 4\\
$\mathrm{HALF}(X)$  & $v_X /2$ & $7\eps/2$ & 4\\
\bottomrule
\end{tabular}\label{tab:gadgets}

\end{center}
\end{lemma}

For the rest of the reduction, let $O$ be a player with preference list $(O)$, which implies $v_O=1$. Define $O_{1/2}=\mathrm{HALF}(O)$ and $O_{1/4}=\mathrm{HALF}(O_{1/2})$. Applying \Cref{lem:gadgets} successively gives $|v_{O_{1/2}}-1/2|\le 7\eps/2\le4\eps$ and $|v_{O_{1/4}}-1/4|\le7\eps$. We now construct an instance of the preference game from a given \PC{} instance.

% \begin{lemma}[Halving and constants]\label{lem:half}
% $\mathrm{HALF}(X)$ consists of $A=\mathrm{NOT}(X)$ and the players $P{:}(A,Q,P)$, $Q{:}(A,R,Q)$, $R{:}(A,P,R)$, with output $P$; it computes $x/2$ with error $\frac{11}2\eps$. A player $O{:}(O)$ has $v_O=1$. Hence $H=\mathrm{HALF}(O)$ is within $\frac{11}2\eps\le6\eps$ of $\frac12$, and $Q_0=\mathrm{HALF}(H)$ is within $\frac{33}4\eps\le9\eps$ of $\frac14$.
% \end{lemma}
% \begin{proof}
% Let $s=1-v_A\in[0,1]$, so $|s-x|\le\eps$, and let $h=2\eps$. By \cref{lem:short}, $|p-\pos{s-q}|\le h$, $|q-\pos{s-r}|\le h$, and $|r-\pos{s-p}|\le h$, where $p,q,r$ are the self-weights of $P,Q,R$. Since $\pos{s-\cdot}\le s$ on nonnegative arguments, each of $p,q,r$ is at most $s+h$. Each cyclic pair sum lies in $[s-h,s+2h]$: for $p+q$, if $q\le s$ then $|p-(s-q)|\le h$, and if $q>s$ then $0\le p\le h$ and $q\le s+h$. Hence $2p=(p+q)+(r+p)-(q+r)\in[s-4h,s+5h]$, so $|p-\frac s2|\le5\eps$ and $|p-\frac x2|\le\frac{11}2\eps$. The row of $O$ is supported on $(O)$, so $v_O=1$. For $Q_0$, the error is $\frac{11}2\eps+\frac12\cdot\frac{11}2\eps=\frac{33}4\eps$.
% \end{proof}

\begin{construction}[The game $\Gamma(C)$]\label{con:game}
Each wire $u$ has a \emph{wire player} $P_u$. Each gate is then represented by composition of several gadgets with its own copies of $O, O_{1/2}, O_{1/4}$.
\begin{align*}
\NOR(X,Y):&\quad \mathrm{DOUBLE}^2\bigl(\mathrm{DIFF}(O_{1/2},\mathrm{SUM}(X,Y))\bigr),\\
\PUR(X):&\quad \mathrm{DOUBLE}^2\bigl(\mathrm{DIFF}(X,O_{1/4})\bigr)\ \text{ and }\ \mathrm{DOUBLE}^2\bigl(\mathrm{DIFF}(X,O_{1/2})\bigr).
\end{align*}
The final player of each output chain is the wire player of the corresponding output wire. Every wire has one producing gate, so each preference list is written exactly once. Hence the construction is consistent. Note that a NOR gadget has $5+2+2+8=17$ players and a PURIFY gadget $9+4+16=29$, so $n\le29|G|$.
\end{construction}

We define $\clip(t) = \min\{1,\max\{0,t\}\}$. By \Cref{con:game}, the ideal output of the NOR gadget is $\clip(4(1/2-\min\{1,v_X+v_Y\}))$, while the two ideal outputs of the PURIFY gadget are $\clip(4(v_X-1/4))$ and $\clip(4(v_X-1/2))$. For NOR, the output is $0$ if either input is $1$, and $1$ if both inputs are $0$. For PURIFY, an input of $0$ produces outputs $(0,0)$, while an input of $1$ produces outputs $(1,1)$. Moreover, at least one output always belongs to $\{0,1\}$: the second output is $0$ when $v_X\le1/2$, and the first is $1$ when $v_X\ge1/2$. Thus, in an exact equilibrium, these gadgets satisfy the corresponding NOR and PURIFY gate constraints. The following lemma shows that, at tolerance $\eps$, the gadget outputs remain close to their ideal values.

\begin{lemma}[Gate accuracy]\label{lem:gate}
Suppose all rows in the gadget for gate $g$ are good at tolerance $\eps$. For a NOR gate with actual input self-weights $v_X,v_Y$, the output self-weight is within $55\eps$ of $\clip\bigl(4(\frac12-\min\{v_X+v_Y,1\})\bigr)$. For a PURIFY gate with input self-weight $v_X$, the two output self-weights are within $55\eps$ and $43\eps$ of $\clip(4(v_X-\frac14))$ and $\clip(4(v_X-\frac12))$, respectively.
\end{lemma}

We now show how to decode a solution of the constructed preference game into a solution of the original \PC{} instance. Given a solution to the preference game constructed in \Cref{con:game}, we define a circuit assignment by
\[
    \sigma(u)=
    \begin{cases}
        0, & \text{if } v_{P_u}\le\frac1{10},\\
        1, & \text{if } v_{P_u}\ge\frac9{10},\\
        \bot, & \text{otherwise}.
    \end{cases}
\]
The following lemma shows that it satisfies every gate whose gadget players' rows are all good.

\begin{lemma}\label{lem:decode-gate}
Let $\eps\le\eps_0:=10^{-4}$. If all rows in the gadget for gate $g$ are good at tolerance $\eps$, then $\sigma$ satisfies $g$.
\end{lemma}

\begin{proof}
By \Cref{lem:gate}, every output self-weight is within $55\eps$ of its ideal value. Because $55\eps < \frac{1}{10}$, any ideal output in $\{0,1\}$ is uniquely decoded to its corresponding bit.

\textbf{NOR(X,Y):}
If both inputs decode to $0$, then $v_X+v_Y\le\frac{2}{10} = \frac{1}{5}$, so the ideal output is $1$. If either input decodes to $1$, then $\min\{v_X+v_Y,1\}\ge\frac9{10}$, so the ideal output is $0$. Thus, the decoded output satisfies the NOR gate.

\textbf{PURIFY(X):}
If the input decodes to $0$, then $v_X\le\frac1{10}$ and both ideal outputs are $0$. If the input decodes to $1$, then $v_X\ge\frac9{10}$ and both ideal outputs are $1$. Finally, for any other input, the second ideal output is $0$ when $v_X\le\frac12$, while the first is $1$ when $v_X\ge\frac12$. Hence, at least one output decodes to $\{0,1\}$, as required.
\end{proof}

The next lemma shows that the construction in \Cref{con:game} ensures that every vertex has in-degree at most $3$ and out-degree at most $2$.

\begin{lemma}[Degrees]\label{lem:deg}
Assume that each gate uses fresh copies of the gadgets. In $\Gamma(C)$, every player has out-degree at most $2$. If $C$ has fan-out at most one, every player has in-degree at most $3$.
\end{lemma}

Using \Cref{lem:decode-gate} and $\Cref{lem:deg}$, we get the main theorem of this subsection.

\begin{theorem}\label{thm:circ-pref}
For fan-out-one circuits and every rational $\delta\in[0,1]$, we have $\delta$-\PC{} $\lep$ $\Pref^{3,2}(\eps_0,\delta/29)$. The constructed game has $n\le29|G|$ players. Moreover, any supported profile with $k$ bad rows at tolerance $\eps_0$ can be decoded in polynomial time into an assignment that violates at most $k$ gates.
\end{theorem}

\begin{proof}
The construction introduces at most $29$ players per gate, so $n\le29|G|$. The required degree bounds follow from \Cref{lem:deg}. By \Cref{lem:decode-gate}, every violated gate must have at least one bad row in its gadget. Since distinct gates introduce disjoint sets of rows, a profile with $k$ bad rows decodes to an assignment violating at most $k$ gates. Now a solution to $\Pref^{3,2}(\eps_0,\delta/29)$ has at most $n\cdot\delta/29\le\delta|G|$ bad rows. Hence, the decoded assignment satisfies the requirements of $\delta$-\PC{}.
\end{proof}

\subsection{From Preference Games to Stable Fractional Hypergraph Matching}\label{sec:pref-fhm}
In this section, we present a reduction from an instance of preference games to an instance of stable fractional hypergraph matching. We first define a stable fractional hypergraph matching instance.

\begin{definition}[Stable fractional hypergraph matching~\cite{AF03,KPRST13}]\label{def:fhm}
A \emph{preference hypergraph} is a hypergraph $H=(V,E)$ in which each vertex strictly ranks its incident edges. Each edge may contain up to $|V|$ vertices, and the \emph{rank} of $H$ is the maximum cardinality of an edge. A \emph{fractional matching} is a vector $f\in\R^E_{\ge0}$ satisfying $\sum_{e\ni v}f_e\le1$ for every vertex $v$. For an edge $e$ and a vertex $v\in e$, let $M^f_v(e)=\sum_{a\ni v,\,a\succeq_v e}f_a$ denote the total weight of incident edges that $v$ ranks at least as highly as $e$. We call $v$ an \emph{$\eta$-witness} for $e$ if $M^f_v(e)\ge1-\eta$.

In the problem $\FHM_{\bar r,\Delta}(\eta,\lambda)$, the input is a preference hypergraph of rank at most $\bar r$ and maximum degree at most $\Delta$. The task is to find a fractional matching in which at most $\lambda|E|$ edges lack an $\eta$-witness.
\end{definition}
Fix a $\Pref^{3,2}$ game $\Gamma$. Thus, every player $j$ has in-degree $|I_j|\le3$ and at most two out-neighbours. We now reduce $\Gamma$ to an instance of stable fractional hypergraph matching.

\begin{construction}[Hypergraph $H(\Gamma)$]\label{con:hyp}
For each player $j$, create an \emph{ordinary} vertex $j$ and an \emph{auxiliary} vertex $j^\star$. Include the singleton edge $\{j^\star\}$ and, for every $S\subseteq I_j$, the edge $e(j,S)=\{j,j^\star\}\cup S$, whose \emph{center} is $j$. At each ordinary vertex $i$, rank the incident edges by their centers according to the preference list of $i$. Among edges with the same center, prefer larger sets $S$, breaking ties lexicographically. At $j^\star$, use the same ordering among edges centered at $j$, and rank $\{j^\star\}$ last. In particular, for any $S\subsetneq S'\subseteq I_j$, $e(j,S')\succ_v e(j,S)$ for every common vertex $v$.
\end{construction}

\Cref{con:hyp} closely follows the reduction from preference games to stable fractional hypergraph matching in~\cite{KPRST13}, which treats the exact versions of both problems. In the remainder of this section, we show how to recover an approximate equilibrium of the preference game from an approximately stable fractional matching and quantify the resulting loss in accuracy.

We now describe how to construct a profile for the preference game from a stable fractional hypergraph matching $f$. For each pair of players $i,j$, define
\[
    \tilde w_{ij}
    =\sum_{\substack{S\subseteq I_j\\ i\in e(j,S)}}f_{e(j,S)}.
\]
In particular, $\tilde w_{jj}$ is the total weight of the edges centered at $j$. For each player $i$, let $s_i=\sum_{e\ni i}f_e=\sum_j\tilde w_{ij}\le1$, $d_i=1-s_i$. We complete each row by assigning the remaining weight $d_i$ to player $i$ itself:
\[
    w_{ij}=
    \begin{cases}
        \tilde w_{ij}, & j\ne i,\\
        \tilde w_{ii}+d_i, & j=i.
    \end{cases}
\]
Thus, every row of $w$ sums to $1$. 

The following three lemmas establish the properties of the construction needed to prove the correctness of our reduction. Their proofs are deferred to the appendix.

\begin{lemma}\label{lem:decbasic}
The profile $w$ is supported and satisfies all capacity constraints with zero error.
\end{lemma}

\begin{lemma}[Unmarked centers]\label{lem:unmarked}
Suppose every edge $e(j,S)$ with $S\subseteq I_j$ has an $\eta$-witness. Then every row $i\in I_j$ satisfies (PS) at $j$ with tolerance $5\eta$.
\end{lemma}

\begin{lemma}\label{lem:size}
The hypergraph $H(\Gamma)$ has $2n$ vertices, at most $9n$ edges, rank at most $5$, and maximum degree at most $16$.
\end{lemma}

We now describe the main theorem of this subsection.
\begin{theorem}\label{thm:pref-fhm}
$\Pref^{3,2}(\eps_0,\delta/29)\lep \FHM_{5,16}(\eps_0/5,\delta/783)$. Moreover, any fractional matching with $k$ edges lacking an $\eta$-witness decodes to a profile with at most $3k$ bad rows at tolerance $5\eta$.
\end{theorem}
\begin{proof}
Let $\mathcal M$ be the set of centers of non-singleton edges that lack an $\eta$-witness. Since each such edge has a unique center, $|\mathcal M|\le k$. By \Cref{lem:decbasic}, the decoded profile is supported and satisfies all capacity constraints exactly. For each row $i$, condition (PS) holds at $j=i$ because the row sums to $1$. For $j\neq i$, \Cref{lem:unmarked} guarantees that (PS) holds at tolerance $5\eta$ whenever $j\notin\mathcal M$. Therefore, every bad row belongs to $\bigcup_{j\in\mathcal M}I_j$, whose size is at most $3|\mathcal M|\le3k$.

To obtain the stated reduction, set $\eta=\eps_0/5$. By \Cref{lem:size}, the constructed hypergraph has rank at most $5$, maximum degree at most $16$, and $|E|\le9n$. A solution to the target problem therefore yields at most $3k\le3\cdot\frac{\delta}{783}|E|\le3\cdot\frac{\delta}{783}\cdot9n=\frac{\delta n}{29}$ bad rows at tolerance $\eps$. Both the construction and the decoding take polynomial time.
\end{proof}

\begin{proposition}[Composition]\label{prop:circ-fhm}
For fan-out-one circuits with $|G|$ gates and rational $\delta\in[0,1]$ and $\eps_0=10^{-4}$, we have $\delta$-\PC{} $\lep\FHM_{5,16}(\eps_0/5,\delta/783)$. The constructed hypergraph has at most $58|G|$ vertices and $261|G|$ edges. Moreover, a fractional matching with $k$ edges lacking an $\eta_*$-witness decodes to an assignment violating at most $3k$ gates.
\end{proposition}
% \begin{proof}
% Compose the reductions in \Cref{thm:circ-pref,thm:pref-fhm}. Since the intermediate preference game has $n\le29|G|$ players, the resulting hypergraph has at most $2n\le58|G|$ vertices and $9n\le261|G|$ edges.

% A fractional matching with $k$ edges lacking an $\eta_*$-witness yields at most $3k$ bad rows at tolerance $5\eta_*=\eps_0$, and hence an assignment violating at most $3k$ gates. For a solution to the target problem,
% \[
%     k\le\lambda_*|E|
%     \le\frac{\delta}{783}\cdot261|G|
%     =\frac{\delta|G|}{3}.
% \]
% Thus, the decoded assignment violates at most $\delta|G|$ gates, as required.
% \end{proof}

\subsection{From Stable Fractional Hypergraph Matching to the \RCore{}}\label{sec:fhm-core}

% In this section we show the hardness for a class of utility functions of the robust core instance. We define the class as follows.

% \begin{definition}[The class $\cC(d,s,B,L,\beta_0)$]\label{def:class}
% Agents are $[n]$ and projects $[m]$. Agent $i$ has a set $I_i\subsetneq[m]$ of at most $d$ relevant projects, and $u_i$ depends only on $x_{I_i}$. Each project $j$ is relevant to a nonempty set $J_j=\{i:\ j\in I_i\}$ of at most $s$ agents. Each $u_i:\R^{I_i}_{\ge0}\to[0,1]$ is monotone, concave, given as a minimum of explicitly listed rational affine functions, and $L$-Lipschitz in $\ell_\infty$; clipping any coordinate at $B$ leaves $u_i$ unchanged; and agent $i$ has a bundle of cost at most $1$ worth at least $\beta_0$ to it. Note that $m\le\sum_j|J_j|=\sum_i|I_i|\le dn$.
% \end{definition}

% By \cref{lem:sparse-equal}, on every class $\cC(d,s,B,L,\beta_0)$ the robust core coincides with the core, since every agent has an irrelevant project. Our hard class will be $\cC_1=\cC(17,5,5,17,1/2)$.
We begin this subsection, by briefly describing the reduction.

\paragraph{Reduction overview.} In a stable fractional hypergraph matching instance, each vertex strictly ranks its incident hyperedges. To construct the \RCore{} instance, we introduce an agent for each vertex and encode its ranking in its utility over allocations of the items. We first analyze the reduction under an additive approximation guarantee for \RCore{}. Given an allocation satisfying this guarantee, we assign a dummy weight to each hyperedge and show that every hyperedge has an approximate witness (\Cref{lem:rawwit}). The dummy weights may exceed the matching capacities at some vertices. We therefore rescale the weights to restore feasibility and show that all but a $\lambda$ fraction of the hyperedges retain an $\eta$-witness, giving a solution to $\FHM_{5,16}(\eta,\lambda)$(\Cref{lem:repair}). Finally, we choose the multiplicative approximation factor for \RCore{} so that every allocation satisfying it also satisfies the additive guarantee used in the proof (\Cref{lem:guar}).

In this subsection it is convenient to measure entitlements in units of one agent's share, i.e., each of the $n$ agents holds unit entitlement, and an outcome is a vector in $\Delta(n)=\{x\in\R^J_{\ge0}:\sum_jx_j=n\}$. Dividing all quantities by $n$ recovers the normalized model of \cref{sec:prelims}.

% \begin{definition}[Robust core, money units]\label{def:mrc}
% A nonempty coalition $S$ \emph{robustly $\alpha$-blocks} $x\in\Delta(N)$ if some $y\in\Delta(|S|)$ satisfies $u_v(y+q)>\alpha u_v(x)$ for every $v\in S$ and every $q\in\Delta(N-|S|)$. For a class $\cC$ of instances, $\MRC_\cC(\alpha)$ is the problem of finding $x\in\Delta(N)$ that no coalition robustly $\alpha$-blocks.
% \end{definition}

Fix an $\FHM_{5,16}(\eta,\lambda)$ instance $H=(V,E)$ with rational $0<\eta,\lambda\le1$. First discard all isolated vertices. If $E=\emptyset$, the zero matching is a solution. If only one vertex remains, every edge is a singleton, and assigning weight $1$ to its favorite edge makes that vertex a witness for every edge.

We may therefore assume that $n=|V|\ge2$ and $M=|E|\ge1$. Since every vertex belongs to an edge and every edge has size at most $5$, we have $n\le\sum_{e\in E}|e|\le5M$.

\begin{construction}[Core instance]\label{con:core}
Given a fractional hypergraph matching instance, create one agent for each vertex $v\in V$, a \emph{private item} $p_v$ for each vertex, and a \emph{shared item} $p_e$ for each edge. The total budget is $n$, and a coalition $S$ controls $|S|$ units.

Now we define the utilities of the agents. For an allocation $x$, let $R_v(x)=\sum_{e\ni v}x_{p_e}/|e|$ be the \emph{shared weight} at $v$, and let $T_v(x)=R_v(x)+x_{p_v}$ be its \emph{total weight}, including the private good.

Define $\operatorname{rank}_v(e)$ to be the position of $e$ in $v$'s preference list, with $\operatorname{rank}_v(\cdot)=1$ being most preferred in $v$'s preference list. For $1\le r\le16$, define the \emph{prefix weight} by $P_{v,r}(x)=\sum_{e\ni v:\,\operatorname{rank}_v(e)\le r}x_{p_e}/|e|$. Thus, $P_{v,r}(x)$ is the total shared weight contributed by edges ranked among the first $r$ positions. In particular, $P_{v,r}(x)=R_v(x)$ whenever $r\ge d(v)$.

Let $h(t)=\min\{t,1\}$ and $\gamma=\eta/2$. Set $a_1=1$ and, for $2\le r\le16$, define $a_r=(1+\sum_{s<r}a_s)/\gamma$. Finally, let $A=\sum_{r=1}^{16}a_r$, $\beta=\lambda\gamma/5200$, $K=(A+1)/\beta$, and $W=K+A$. The unnormalised and normalised utilities of agent $v$ are
\[
    U_v(x)=K\,h(T_v(x))
           +\sum_{r=1}^{16}a_r\,h(P_{v,r}(x)),
    \qquad
    u_v(x)=\frac{U_v(x)}{W}.
\]
\end{construction}

% Given a fractional hypergraph matching instance, create one agent for each vertex $v\in V$, a \emph{private item} $p_v$ for each vertex, and a \emph{shared item} $p_e$ for each edge. For the sake of this construction let $\mathcal P$ denote the set of items. The total budget is $n$, and a coalition $S$ controls $|S|$ units.

% Now we define the utilities of the agents. For an allocation $x$, define the dummy edge weight $\widehat f_e(x)=x_{p_e}/|e|$. This is the contribution of item $p_e$ to the load at each endpoint of $e$. Let $R_v(x)=\sum_{e\ni v}\widehat f_e(x)$ be the \emph{shared load} at $v$, and let $T_v(x)=R_v(x)+x_{p_v}$ be its \emph{total load}, including private spending.

% Define $\operatorname{rank}_v(e)$ to be the position of $e$ in $v$'s preference list, with $\operatorname{rank}_v(\cdot)=1$ being most preferred in $v$'s preference list. For $1\le r\le16$, define the \emph{prefix load} by $P_{v,r}(x)=\sum_{e\ni v:\,\operatorname{rank}_v(e)\le r}\widehat f_e(x)$. Thus, $P_{v,r}(x)$ is the total shared load contributed by edges ranked among the first $r$ positions. In particular, $P_{v,r}(x)=R_v(x)$ whenever $r\ge d(v)$.

The private item allows each agent to guarantee an unnormalized utility of at least $K$ simply by spending one unit on it. Consequently, any core solution must ensure that every agent achieves utility at least $K$. Because $K$ is much larger than the remaining term in the utility function, this forces $h(T_v(x))$ to be close to $1$, which in turn keeps the total weight close to $1$ from below.

% The large coefficient $K$ will therefore force total weights to be close to $1$ from below. The prefix terms encode the edge preferences. Their coefficients satisfy $\gamma a_r=1+\sum_{s<r}a_s$ for $r\ge2$.

For now, we first assume that we can compute a $\gamma$-additive \RCore{} solution. $x$ is a $\gamma$-additive \RCore allocation if for every nonempty coalition $S\subseteq V$, and every allocation $y\in\Delta(|S|)$, there exists a completion $q\in\Delta(n-|S|)$, and an agent $v\in S$ such that $U_v(x)\ge U_v(y+q)-\gamma$. We will later choose $\xi$ so that every $(1+\xi)$-multiplicative \RCore{} allocation satisfies this guarantee. Therefore, computation of $(1+\xi)$-multiplicative \RCore{} allocation will imply that we can also compute a $\gamma$-additive \RCore{} allocation. 

\paragraph{Dummy weights.} For an allocation $x$, define the dummy edge weight $\widehat f_e(x)=x_{p_e}/|e|$. Therefore, $R_v(x)=\sum_{e\ni v}\widehat f_e(x)$, $T_v(x)=R_v(x)+x_{p_v}$, and $P_{v,r}(x)=\sum_{e\ni v:\,\operatorname{rank}_v(e)\le r}\widehat f_e(x)$. For simplicity, we abbreviate $\widehat f_e(x)$, $R_v(x)$, $T_v(x)$, and $P_{v,r}(x)$ by $\widehat f_e$, $R_v$, $T_v$, and $P_{v,r}$, respectively.

We now show that the dummy weights satisfy the witness inequalities at tolerance $\gamma=\eta/2$.

\begin{lemma}[Dummy witnesses]\label{lem:rawwit}
Every edge $e$ has an endpoint $v$ such that $P_{v,\operatorname{rank}_v(e)}\ge1-\gamma$.
\end{lemma}
\begin{proof}
Consider the coalition consisting of the endpoints of $e$. It can spend its entire budget $|e|$ on item $p_e$, giving $\widehat f_e(y+q)\ge1$ under every completion $q$. This saturates the total-weight term of every member $v\in e$, as well as every prefix term indexed by $s\ge\operatorname{rank}_v(e)$. Thus, the deviation guarantees $U_v(y+q)\ge K+\sum_{s=\operatorname{rank}_v(e)}^{16}a_s$.

By the additive guarantee, some $v\in e$ satisfies $U_v(x)\ge K+\sum_{s=r}^{16}a_s-\gamma$, where $r=\operatorname{rank}_v(e)$. On the other hand, bounding all caps except the $r$-th prefix cap by $1$ gives $U_v(x)\le K+\sum_{s\ne r}a_s+a_rh(P_{v,r})$. Comparing these inequalities,
\[
    a_r\bigl(1-h(P_{v,r})\bigr)
    \le\gamma+\sum_{s<r}a_s
    \le\gamma a_r.
\]
Hence, $P_{v,r}\ge h(P_{v,r})\ge1-\gamma$.
\end{proof}

The dummy weights satisfy the witness inequalities but may violate the matching capacity constraints. We repair these constraints while preserving witnesses away from vertices with excessive weight.

\begin{lemma}[Repair]\label{lem:repair}
Define
\[
    f_e=\frac{\widehat f_e}
    {\max\{1+\gamma,\max_{v\in e}R_v\}}.
\]
Then $f$ is a fractional matching, and at most $\lambda M$ edges lack an $\eta$-witness.
\end{lemma}
\begin{proof}
For every vertex $v$, we have $\sum_{e\ni v}f_e\le R_v/\max\{1+\gamma,R_v\}\le1$. Thus, $f$ is a fractional matching. To bound the number of edges whose witnesses may be lost, we first establish the following claim.

\begin{claim}[Weight bounds]\label{clm:load-bounds}
Every vertex $v$ satisfies $T_v\ge1-\beta$. Moreover, the set $\mathcal O=\{v\in V:R_v>1+\gamma\}$ satisfies $|\mathcal O|<\beta n/\gamma$.
\end{claim}
\begin{proof}
The singleton coalition $\{v\}$ can spend one unit on $p_v$, guaranteeing utility at least $K$ under every completion. The additive guarantee therefore gives $K-\gamma\le U_v(x)\le K\,h(T_v)+A$. Consequently, $T_v\ge h(T_v)\ge1-(A+\gamma)/K=1-\beta(A+\gamma)/(A+1)\ge1-\beta$, where the last inequality uses $\gamma\le1$.

Every unit of spending contributes exactly one unit to the sum of total weights, so $\sum_vT_v=\sum_{p\in M}x_p\le n$. Total excess above $1$ therefore cannot exceed total deficit below $1$. It follows that $\sum_v\pos{R_v-1}\le\sum_v\pos{T_v-1}\le\sum_v\pos{1-T_v}\le\beta n$.

Each vertex in $\mathcal O$ contributes more than $\gamma$ to the first sum, giving $|\mathcal O|<\beta n/\gamma$. The bound is immediate when $\mathcal O=\emptyset$.
\end{proof}

Let $\mathcal O^+$ contain $\mathcal O$ and all vertices sharing an edge with a vertex of $\mathcal O$. Since each vertex belongs to at most $16$ edges, each containing at most four other vertices, $|\mathcal O^+|\le(1+16\cdot4)|\mathcal O|=65|\mathcal O|$.

If $v\notin\mathcal O^+$, every endpoint of every edge incident to $v$ lies outside $\mathcal O$. Thus, all edges incident to $v$ are divided by exactly $1+\gamma$ in the repair. Now consider an edge $e$ disjoint from $\mathcal O^+$ and choose an endpoint $v$ satisfying \Cref{lem:rawwit}. Writing $r=\operatorname{rank}_v(e)$, we obtain
\[
    M_v^f(e)
    =\sum_{\substack{a\ni v\\a\succeq_v e}}f_a
    =\frac{P_{v,r}}{1+\gamma}
    \ge\frac{1-\gamma}{1+\gamma}
    \ge1-2\gamma
    =1-\eta.
\]
Hence, $v$ is an $\eta$-witness for $e$.

Every edge lacking an $\eta$-witness must therefore intersect $\mathcal O^+$. By Claim~\ref{clm:load-bounds}, the bound $N\le5M$, and the choice of $\beta$, the number of such edges is at most
\[
    16|\mathcal O^+|
    \le1040|\mathcal O|
    <\frac{1040\beta n}{\gamma}
    \le\frac{5200\beta m}{\gamma}
    =\lambda m.
\]
\end{proof}

We now choose $\xi=\beta\gamma/(2(A+1))$ and show that a $(1+\xi)$-multiplicative robust-core allocation satisfies the additive guarantee used above. Equivalently, $\xi=c_\eta\lambda$, where $c_\eta=\gamma^2/(10400(A+1))>0$ depends only on $\eta$.

\begin{lemma}[Multiplicative guarantees]\label{lem:guar}
Every $(1+\xi)$-multiplicative robust-core allocation $x$ satisfies the additive guarantee above for the utilities $U_v$. In particular, if a coalition $S$ has an allocation $y\in\Delta(|S|)$ guaranteeing $U_v(y+q)\ge g_v$ for every $v\in S$ and every admissible completion $q$, then some $v\in S$ satisfies $g_v\le U_v(x)+\gamma$.
\end{lemma}
\begin{proof}
Since $\beta\le1$, our choice of parameters gives $\xi W=\frac{\gamma}{2}(1+\frac{\beta A}{A+1})\le\gamma$.

Fix a nonempty coalition $S$ and an allocation $y\in\Delta(|S|)$. Since $x$ belongs to the $(1+\xi)$-multiplicative robust core, there exist $v\in S$ and an admissible completion $q$ such that $U_v(y+q)\le(1+\xi)U_v(x)$. Using $U_v(x)\le W$, we obtain $U_v(y+q)\le U_v(x)+\xi W\le U_v(x)+\gamma$, proving the additive guarantee.

If $y$ also guarantees utility at least $g_v$ under every completion, then $g_v\le U_v(y+q)\le U_v(x)+\gamma$ for the selected agent $v$.
\end{proof}

The additive estimates above are expressed in the unnormalised utilities $U_v$. Normalising utilities by the common factor $W$ does not change any multiplicative guarantee. The next lemma explicitly describes the utility functions.

\begin{lemma}[Nonseparable piecewise-linear concave utilities]
\label{lem:nonsep-plc}
For every vertex $v$ with $d(v)\ge1$, the utility $u_v$ is
rational, piecewise-linear, concave, and nonseparable across
items. In particular, if the hypergraph has no isolated
vertices, every constructed utility has these properties.
\end{lemma}

We now state the main theorems of this section.

\begin{theorem}\label{thm:fhm-mrc}
For rational $0<\eta,\lambda\le1$, we have $\FHM_{5,16}(\eta,\lambda)\lep\MRC(1+c_\eta\lambda)$, where $c_\eta>0$ depends only on $\eta$ and the utilities in the \RCore instance is rational, piecewise-linear, concave, and nonseparable.
\end{theorem}

\begin{theorem}\label{thm:hardness-chain}
There is an absolute constant $c_*=c_{\eta_*}/783>0$ such that for every rational $\delta\in(0,1]$,
\begin{align*}
    \delta\text{-}\PC\text{ (fan-out one)}\ &\lep\ \Pref^{3,2}\Bigl(10^{-4},\frac\delta{29}\Bigr)\\
    &\lep\ \FHM_{5,16}\Bigl(\frac1{50{,}000},\frac{\delta}{783}\Bigr)\ \lep\ \MRC(1+c_*\delta).
\end{align*}
Here the utilities in the \RCore instance is rational, piecewise-linear, concave, and nonseparable. 

%Since robust core and core coincide on $\cC_1$ (\cref{lem:sparse-equal}) and every $(1+c_*\delta)$-approximate Lindahl equilibrium is in the $(1+c_*\delta)$-core (\cref{lem:lindahl-core}), $\delta$-\PC{} also reduces to the $(1+c_*\delta)$-core problem and to $(1+c_*\delta)$-\Lind{} on $\cC_1$.
\end{theorem}

% The constant $c_*$ is tiny (of order $10^{-92}$), owing to the geometric weights $a_r$; we have not attempted to optimize it.

\section{Reduction to the End-Of-the-Line Problem}\label{sec:membership}
In this section, we generalize $\alpha\text{-}\RCore$, $\alpha\text{-}\Core$, and $\alpha\text{-}\Lind$ by allowing arbitrary entitlements (or budgets), where each agent $i$ has budget $b_i$ and the budgets sum to $1$. We then show the following reduction:

\[
    \alpha\text{-}\RCore\ \lep\ \alpha\text{-}\Core\ \lep\ \alpha\text{-}\Lind\ \lep\ \EOL,
\]
for every rational $\alpha>1$ given in binary.

\paragraph{Input model and normalization.}
We assume that each utility function is finite on $\simplex$, nonnegative, monotone, and concave.\footnote{We exclude agents whose utilities are identically zero on $\simplex$.}
Let $c=(1/m,\ldots,1/m)$. We access each utility function $u$ through an oracle that, given a strictly positive rational point $y$ in its domain and a positive integer $k$, returns a rational approximation to $u(y)/u(c)$ with additive error at most $2^{-k}$. The oracle runs in time polynomial in the encoding length of $y$ and in $k$. The following lemma ensures that $u(c)>0$, so this normalization is well-defined.

\begin{lemma}[Normalized utilities]\label{lem:norm-util}
If $u(c)=0$, then $u$ is identically zero on $\simplex$.
\end{lemma}

We therefore replace each utility $u$ by $u/u(c)$ and henceforth assume $u(c)=1$. This positive rescaling preserves multiplicative approximation guarantees.

\subsection{Reduction from \RCore{} to \Core{}}\label{sec:rc-core}
The utilities of an instance of the $\RCore$ are only defined on $\simplex$. Therefore, given a utility function $u$ from the $\RCore$ instance, we extend it to $X_m$ as follows.
\[
    \tilde u(y)
    :=\min_{q\in\simplex}
       u\bigl(y+(1-\|y\|_1)q\bigr)
    \qquad (y\in\X).
\]
Thus, $\tilde u(y)$ is the minimum utility among all allocations in $\simplex$ that extend $y$. While this minimization currently ranges over all of $\simplex$, the next lemma uses monotonicity and concavity to reduce it to a finite minimization over $m$ vertices of $\simplex$, while preserving both monotonicity and concavity.

% To obtain a utility on the whole orthant, put
% \[
%     \bar u(y)
%     :=\sup\{\tilde u(z):z\in\X,\ z\le y\}
%     \qquad (y\in\R^m_{\ge0}).
% \]

\begin{lemma}\label{lem:worst-case-completion}
The function $\tilde u$ is concave and monotone on $\X$, agrees with
$u$ on $\simplex$, and satisfies
\begin{equation}
    \tilde u(y)=
    \min_{j\in[m]}u\bigl(y+(1-\|y\|_1)e_j\bigr).
    \label{eq:vertex-completion}
\end{equation}
% Its extension $\bar u$ is finite, nonnegative, monotone, and concave
% on $\R^m_{\ge0}$, and agrees with $\tilde u$ on $\X$.
\end{lemma}

% Every completion of $y$ is a convex combination of the $m$ completions
% in~\eqref{eq:vertex-completion}. By concavity, its utility is at least
% the smallest of their utilities, proving the formula. 

% The supremum defining $\bar u$ lies between $0$ and $m u(c)$.
% Increasing $y$ enlarges the set over which the supremum is taken, so
% $\bar u$ is monotone. For $y\in\X$, the choice $z=y$ attains the
% supremum by monotonicity of $\tilde u$. Finally, if $z_1,z_2\in\X$
% satisfy $z_1\le y_1$ and $z_2\le y_2$, then for every
% $\lambda\in[0,1]$,
% \[
%     \lambda z_1+(1-\lambda)z_2
%     \le \lambda y_1+(1-\lambda)y_2.
% \]
% Applying concavity of $\tilde u$ and taking suprema over $z_1,z_2$
% proves concavity of $\bar u$.
% \end{proof}

The next lemma formalizes the reduction from $\RCore$ to core using \Cref{lem:worst-case-completion}.
\begin{lemma}\label{lem:rc-to-core}
For every $\alpha\ge1$ and every $x\in\simplex$, $x$ belongs to the
$\alpha$-robust core of $(u_i)_i$ if and only if it belongs to the
$\alpha$-core of $(\tilde u_i)_i$.
\end{lemma}

Therefore given an instance of $\alpha$-\RCore with utilities $u$, we can reduce it to an instance of $\alpha$-core with utilities $\tilde u$.

% \begin{definition}[Approximate problems]\label{def:mem-problems}
% Fix a rational $\alpha>1$. In all three problems, utilities are given
% in the evaluation model above.
% \begin{itemize}[nosep]
% \item In $\alpha$-\RCore{}, each agent has a concave utility
% $u_i:\simplex\to\R_{\ge0}$. Find an $x\in\simplex$ in the
% $\alpha$-robust core.
% \item In $\alpha$-\Core{}, each agent has a monotone concave utility
% $u_i:\R^m_{\ge0}\to\R_{\ge0}$. Find an $x\in\simplex$ in the
% $\alpha$-core.
% \item In $\alpha$-\Lind{}, the utilities are as in $\alpha$-\Core{}.
% Find a rational outcome $x\in\R^m_{\ge0}$ and rational personalized
% prices $p_i\in\R^m_{\ge0}$ satisfying
% \begin{align}
%     &\sum_j x_j=1,\qquad
%       p_i\cdot x=b_i \quad(\forall i),\qquad
%       \sum_i p_{ij}=1 \quad(\forall j),\label{eq:lindahl-1}\\
%     &u_i(y)\le\alpha u_i(x)
%       \quad\text{for every $i$ and every $y\in\R^m_{\ge0}$
%       such that $p_i\cdot y\le b_i$.}\label{eq:lindahl-2}
% \end{align}
% \end{itemize}
% \end{definition}

% Conditions~\eqref{eq:lindahl-1} require the outcome to spend the full
% budget, each agent to pay its budget, and personalized prices to sum
% to the unit cost of each project. Condition~\eqref{eq:lindahl-2}
% relaxes individual optimality by a factor of $\alpha$ relative to the
% usual Lindahl condition~\cite{Foley1970,KP25}. Affordability is
% measured at the agent's personalized prices, so the condition also
% applies to bundles whose total production cost exceeds one.

\subsection{Reduction from \Core{} to \Lind{} Equilibrium}\label{sec:core-lindahl}
Kroer and Peters~\cite{KP25} define an additive $\epsilon$-approximation to Lindahl equilibrium by relaxing several conditions in Foley's formulation~\cite{Foley1970}. We consider a multiplicative approximation that relaxes only individual utility maximization, while requiring the budget and price equalities to hold exactly.

\begin{definition}[$\alpha$-Lindahl equilibrium]\label{def:lind}
    Fix $\alpha\ge1$. Let
    $u_i:\R^m_{\ge0}\to\R_{\ge0}$ satisfy the utility assumptions
    imposed on $\alpha$-core instances, and let the agents'
    entitlements satisfy $b_i>0$ and $\sum_i b_i=1$.
    An $\alpha$-Lindahl equilibrium consists of an allocation
    $x\in\R^m_{\ge0}$ and personalized price vectors
    $p_i\in\R^m_{\ge0}$ satisfying
    \begin{align}
        &\sum_j x_j=1,\qquad
        p_i\cdot x=b_i \quad(\forall i),\qquad
        \sum_i p_{ij}=1 \quad(\forall j),
        \label{eq:lindahl-1}\\
        &u_i(y)\le\alpha u_i(x)
        \quad
        \text{for every agent $i$ and every }
        y\in\R^m_{\ge0}
        \text{ with }p_i\cdot y\le b_i.
        \label{eq:lindahl-2}
    \end{align}
    Thus, each agent exhausts its entitlement at $x$, the
    personalized prices sum to the unit cost of each project,
    and no affordable bundle improves an agent's utility by
    a factor greater than $\alpha$.
\end{definition}

The next lemma shows that given an instance of $\alpha$-core with arbitrary entitlements, we can reduce it to an instance of $\alpha$-Lindahl in polynomial time.

\begin{lemma}\label{lem:lindahl-core}
If $(x,(p_i)_i)$ satisfies~\eqref{eq:lindahl-1}
and~\eqref{eq:lindahl-2}, then $x$ belongs to the $\alpha$-core. Therefore, $\alpha$-\Core{} $\lep$ $\alpha$-\Lind{}.
\end{lemma}

\begin{proof}
Consider a nonempty coalition $S$ and a bundle $y\ge0$ with
$\|y\|_1\le r_S$. Nonnegativity of prices and condition~\eqref{eq:lindahl-1} give
\[
    \sum_{i\in S}p_i\cdot y
    =\sum_j y_j\sum_{i\in S}p_{ij}
    \le\sum_j y_j
    \le r_S
    =\sum_{i\in S}b_i.
\]
Hence at least one member $i\in S$ can afford $y$ at its personalized
prices. By~\eqref{eq:lindahl-2}, this agent has
$u_i(y)\le\alpha u_i(x)$. Thus $y$ cannot $\alpha$-block $x$.
\end{proof}

\subsection{Reduction from \Lind{} Equilibrium to \EOL}\label{sec:lindahl-eol}

In this section, we show that $\alpha$-Lindahl reduces to
\textsc{End-of-Line}, even though approximation is allowed only in individual utility maximization. The main technical contribution is a polynomial-time reduction from $\alpha$-Lindahl to the weak approximate Brouwer fixed-point problem~\cite{CPY17}. Combining this with the known reduction of the latter problem to \textsc{End-of-Line} (\Cref{thm:cpy}) we get the desired result.

\begin{theorem}\label{thm:lindahl-eol}
For monotone concave utilities given by evaluation oracles, rational budgets, and rational $\alpha>1$, $\alpha$-\Lind{} reduces in deterministic polynomial time to \EOL. 
%The reduction is uniform in the binary encodings of $\alpha$, the budgets, and the utility descriptions.
%, and it applies to dense, non-separable, and non-smooth utilities.
\end{theorem}

\paragraph{Overview of the proof.} Fix personalized prices $p_i\in\mathbb{R}^m_{\ge0}$ satisfying $\sum_i p_{ij}=1$ for every project $j$. Suppose each agent $i$ chooses a utility-maximizing affordable bundle $y_i$ that exhausts its budget, so that $p_i\cdot y_i=b_i$. Define the common allocation $y^*$ by $y_j^*=\max_i y_{ij}$. Thus, $y^*$ consists of the largest individual demand for each project. Since $y^*\ge y_i$ coordinatewise, monotonicity gives $u_i(y^*)\ge u_i(y_i)$ for every agent $i$. Hence, $y^*$ satisfies \eqref{eq:lindahl-2} with $\alpha=1$. However, it may exceed both the total budget and the agents' individual budgets.

The main step is to find prices for which these budget violations are small. In the formal construction, we use the weak approximate Brouwer fixed-point theorem to obtain such a price system (\Cref{lem:residual,lem:overcharge}). We then adjust the prices and rescale the allocation to enforce all equalities in \eqref{eq:lindahl-1} exactly. By controlling the resulting utility loss, we also obtain \eqref{eq:lindahl-2} for the given $\alpha>1$ (\Cref{lem:decoder}).

\paragraph{Parameters and variables.}
Let $b=\min_ib_i$ and set
\[
    \eta=\frac{1-1/\alpha}{6},\qquad T=\frac1\eta,\qquad \ell=\frac{\eta b}{m},\qquad\tau=\frac{\eta b}{2mT^2},\qquad\rho=\frac{\eta b}{4m(nT+2)}.
\]
Thus $0<\eta<\frac16$ and $T>6$. Let $\Bx=[\ell,T]^m$. A \emph{price matrix} is $p\in\cP=(\Delta_n)^m$, where $\Delta_n$ is the unit simplex in $\R^n$; its $j$-th column $p_{\cdot j}$ splits the unit cost of project $j$ among the agents. For $p\in\cP$ define
\[
    \Bx_i(p)=\{y\in\Bx:\ p_i\cdot y\le b_i\},\qquad V_i(p)=\max_{y\in\Bx_i(p)}u_i(y).
\]
Recall that $c = (1/m,\ldots,1/m)$ and $u_i(c)=1$ for all agent $i$.
\begin{lemma}\label{lem:vip-properties}
    For any price matrix $p$, the bundle $b_ic$ lies in $\Bx_i(p)$ and $V_i(p)\ge b$. For any allocation $y\in\Bx$, $u_i(y)\le mT$.
\end{lemma}

Our proof uses the following theorem on computing weak approximate Brouwer fixed points.
\begin{theorem}[{Weak approximate Brouwer, \cite[Theorem~6.8]{CPY17}}]\label{thm:cpy}
Let $G:[0,1]^D\to[0,1]^D$ be continuous with a modulus of continuity requiring only polynomially many input bits for any requested output precision, and suppose $G$ is approximately polynomial-time computable: for rational $h$ and $k\in\N$, a rational vector within $2^{-k}$ of $G(h)$ can be computed in time polynomial in the size of $G$, the bit length of $h$, and $k$. Then, given a rational $\varrho>0$, finding a rational $h$ with $\|G(h)-h\|_{\max}\le\varrho$ reduces in polynomial time to \EOL.
\end{theorem}

\paragraph{Regularized demand.}
To apply \Cref{thm:cpy}, we construct a map $G:[0,1]^D\to[0,1]^D$ satisfying its conditions. For a given
price matrix $p\in\cP=(\Delta_n)^m$, an agent may have multiple utility-maximizing affordable bundles. We therefore restrict attention to the bounded domain $\Bx$ and add a strongly concave regularizer to each utility, ensuring that the regularized utility has a unique maximizer over the corresponding affordable set $\Bx(p)$. Define,
\begin{equation}\label{eq:reg-demand}
    f_i(y)=u_i(y)+\tau\sum_{j=1}^m(2Ty_j-y_j^2),\qquad d_i(p)=\arg\max_{y\in\Bx_i(p)}f_i(y).
\end{equation}
The added term lies in $[0,\tau mT^2]=[0,\eta b/2]$ on $\Bx$, is strictly increasing in each coordinate below $T$, and makes $f_i$ $2\tau$-strongly concave in the Euclidean norm. Compactness and strict concavity give a unique maximizer $d_i(p)$. Let $U=mT+\eta b/2$, so that $0\le f_i\le U$ on $\Bx$. We conclude the following.

\begin{lemma}[Approximate demand]\label{lem:approx-demand}
For rational $p\in\cP$ and rational $\zeta>0$ one can compute in polynomial time a rational $q_i\in\Bx_i(p)$ with $f_i(q_i)\ge f_i(d_i(p))-\zeta$. Every such $q_i$ satisfies
\begin{align}
    \|q_i-d_i(p)\|_2&\le\sqrt{\zeta/\tau},\label{eq:demand-dist}\\
    u_i(q_i)&\ge V_i(p)-\eta b/2-\zeta.\label{eq:demand-value}
\end{align}
\end{lemma}

By \Cref{lem:approx-demand}, given a price matrix $p\in\cP$, we can compute a feasible approximate demand $q_i$ for each agent $i$ such that $q_i$ is close to $d_i(p)$ in Euclidean norm. Moreover, $u_i(q_i)$ is close to $V_i(p)$, the maximum value of the original utility $u_i$ over the affordable domain $\Bx(p)$. 

The next lemma establishes quantitative continuity of the demand map $p\mapsto d_i(p)$. Intuitively, a small change in prices causes only a small change in the agent's unique regularized demand. This will provide the modulus of continuity needed to apply \Cref{thm:cpy}.

\begin{lemma}[Continuity of demand]\label{lem:demand-cont}
Let $p,p'\in\cP$ with $s=\|p-p'\|_{\max}$, the largest absolute entry of $p-p'$. Then
\[
    \|d_i(p)-d_i(p')\|_2\le\sqrt{2\lambda U/\tau}+\lambda\sqrt m\,T,\qquad\text{where }\lambda=\frac{mTs}{b/2+mTs}\le\frac{2mTs}{b}.
\]
\end{lemma}

\paragraph{The price map.}
Now, we are ready to define the fixed point map $G$, which will satisfy all the properties of \Cref{thm:cpy}. Let $d_{ij}(p)$ be the amount of item $j$ in $d_i(p)$ and define, $d_{\cdot j}(p)=(d_{ij}(p))_{i\in N}$. Let $\Pi_{\Delta_n}$ be the Euclidean projection function onto $\Delta_n$. Define $F:\cP\to\cP$ column by column as follows,
\begin{equation}\label{eq:price-map}
    F_{\cdot j}(p)=\Pi_{\Delta_n}\bigl(p_{\cdot j}+d_{\cdot j}(p)\bigr)\qquad(j\in[m]).
\end{equation}
Thus, for each item $j$, the map $F$ adds each agent's demand to their personalized price and projects the resulting vector $(p_{ij}+d_{ij}(p))_{i\in N}$ onto $\simplex$. Now, we state three simple facts about projections.

\begin{proposition}[Properties of projection]\label{prop:proj-prop}
    Let $\Pi_{\Delta_n}$ be the Euclidean projection function onto $\Delta_n$, then: (P1) $(v-\Pi v)\cdot(q-\Pi v)\le0$ for all $q\in\Delta_n$; (P2) $\|\Pi v-\Pi v'\|_2\le\|v-v'\|_2$; (P3) For every $v\in\mathbb{R}^n$, there exists a unique threshold
$\theta\in\mathbb{R}$ satisfying $\sum_{i=1}^n \pos{v_i-\theta}=1$. The Euclidean projection of $v$ onto $\Delta_n$ is given by $(\Pi v)_i=\pos{v_i-\theta}$ for every $i\in[n]$. If $v$ is rational, then both $\theta$ and $\Pi v$ are rational and can be computed exactly in polynomial time by sorting the coordinates of $v$.
\end{proposition}

Define the map $G:[0,1]^{n\times m}\to[0,1]^{n\times m}$ by $G(h)=F(\Pi_\cP h)$, where $\Pi_\cP$ denotes Euclidean projection onto $\cP$, performed by projecting each column onto $\Delta_n$. The next lemma shows that an approximate fixed point of $G$ can be converted into an approximate fixed point of $F$ by projecting onto $\cP$. Thus, applying \Cref{thm:cpy} to $G$ gives a polynomial-time reduction from finding an approximate fixed point of $F$ to \EOL.
%The addition raises the price share of agents with larger demand, and the projection returns the column to the simplex. We seek a rational $p\in\cP$ with $\|F(p)-p\|_{\max}\le\rho$.

% We use three standard facts about the simplex projection $\Pi=\Pi_{\Delta_n}$:  (P1) is the first-order optimality condition of projection, (P2) follows by adding (P1) for $v$ and $v'$, and (P3) is the KKT solution.

\begin{lemma}\label{lem:residual}
A rational $p\in\cP$ with $\|F(p)-p\|_{\max}\le\rho$ can be found by a polynomial-time reduction to \EOL.
\end{lemma}
\begin{proof}
We first derive an explicit modulus of continuity
for $G$. Given $h,h'\in [0,1]^{n\times m}$, define $p = \Pi_\cP h$ and $p' = \Pi_\cP h'$. Now using (P2) of \Cref{prop:proj-prop} and triangle inequality, we conclude the following,

\begin{align*}
 \|G_{\cdot j}(h)-G_{\cdot j}(h')\|_2 &= \|\Pi_{\Delta_n}\bigl(p_{\cdot j}+d_{\cdot j}(p)\bigr) - \Pi_{\Delta_n}\bigl(p'_{\cdot j}+d_{\cdot j}(p')\bigr) \|_2\\
 &\le \|\bigl(p_{\cdot j}+d_{\cdot j}(p)\bigr) - \bigl(p'_{\cdot j}+d_{\cdot j}(p')\bigr)\|_2\\
 &\le \|p_{\cdot j} - p'_{\cdot j}\|_2 + \|d_{\cdot j}(p) - d_{\cdot j}(p')\|_2
\end{align*}

Now we will try to upper bound each of the term in the right side of the last inequality in terms of $\|h-h'\|_{\max}$. Note that, using \Cref{lem:demand-cont}, we can conclude the following

% Let $p,p'\in\cP$, and let $s=\|p-p'\|_{\max}\le1$.
% Using $\lambda\le2mTs/b$ in \Cref{lem:demand-cont}, we obtain
\[
    \|d_i(p)-d_i(p')\|_2
    \le
    \sqrt{\frac{4mTU}{\tau b}}\,\sqrt{\|p-p'\|_{\max}}
    +\frac{2m^{3/2}T^2}{b}\,\|p-p'\|_{\max}
    \le C_d\sqrt{\|p-p'\|_{\max}},
\]
where we choose $C_d=1+4mTU/(\tau b)+2m^2T^2/b$.
The last inequality uses $\|p-p'\|_{\max}\le\sqrt{\|p-p'\|_{\max}}$. Therefore, $\|d_{\cdot j}(p) - d_{\cdot j}(p')\|_2\le\sqrt n\, C_d\sqrt{\|p-p'\|_{\max}}$.

Now, by the nonexpansiveness of projection ((P2) of \Cref{prop:proj-prop}), we get $\|p_{\cdot j}-p'_{\cdot j}\|_2\le\|h_{\cdot j}-h'_{\cdot j}\|_2\le\sqrt n\,\|h_{\cdot j} - h'_{\cdot j}\|_{\max}$ for every
column $j$. Hence $\|p-p'\|_{\max}\le\sqrt n\,\|h-h'\|_{\max}$. Applying (P2) once more to the definition of $F$, we conclude for every column $j$,
\begin{align*}
    \|G_{\cdot j}(h)-G_{\cdot j}(h')\|_2
    &\le \|p_{\cdot j} - p'_{\cdot j}\| + \|d_{\cdot j}(p) - d_{\cdot j}(p')\|\\
    &\le\sqrt n\,\|h-h'\|_{\max}+\sqrt n\,C_d\sqrt{\|p-p'\|_{\max}}\\
    &\le\sqrt n\,\|h-h'\|_{\max}+n^{3/4}C_d\sqrt{\|h-h'\|_{\max}}\\
    &\le C_G\sqrt{\|h-h'\|_{\max}},
\end{align*}
where $C_G=n(1+C_d)$ and the last inequality uses $\|h-h'|_{\max}\le1$. Therefore, $\|G(h)-G(h')\|_{\max}\le  C_G\sqrt{\|h-h'\|_{\max}}$. Therefore, an explicit modulus in terms of precision bits is $\mu(k)=2k+2\lceil\log_2 C_G\rceil$: whenever $\|h-h'\|_{\max}\le2^{-\mu(k)}$, we have $\|G(h) -G(h')\|_{\max}\le C_G\,2^{-\mu(k)/2}\le2^{-k}.$ Since $C_G$ is a positive rational of polynomial encoding length, $\lceil\log_2 C_G\rceil$ is polynomially bounded in the input size. Thus, $G$ has the polynomial modulus of continuity required by \Cref{thm:cpy}. Now, using \Cref{lem:approx-demand} the next claim shows that we can compute $G$ approximately in polynomial time.

\begin{claim}\label{clm:appx-computation}
    The map $G$ is approximately polynomial-time computable.
\end{claim}

Apply \Cref{thm:cpy} with $\varrho=\rho/n$ to obtain a rational
$h$ satisfying $\|G(h)-h\|_{\max}\le\rho/n$, and set
$p=\Pi_\cP h$. The matrix $p$ is rational by (P3) of \Cref{prop:proj-prop}. Since $F(p)=G(h)\in\cP$, every column of $F(p)$ is fixed by projection onto $\Delta_n$. Therefore, we get the following,
\begin{align*}
    \|F_{\cdot j}(p)-p_{\cdot j}\|_2
    &=\|\Pi_{\Delta_n}(F_{\cdot j}(p))-\Pi_{\Delta_n}(h_{\cdot j})\|_2\\
    &\le\|F_{\cdot j}(p)-h_{\cdot j}\|_2\\
    &\le\sqrt n\,\frac{\rho}{n}
     \le\rho
\end{align*}
for every project $j$. Hence,
$\|F(p)-p\|_{\max}\le\rho$, as required.
\end{proof}

\paragraph{Approximate allocation} Fix a rational price matrix $p$ as in \cref{lem:residual}. Let $z^\star_j=\max_id_{ij}(p)$ be the largest exact request for project $j$ and $z^\star = (z_1^\star,\ldots,z_m^\star)$. We will show that under the allocation $z^\star$, each agent's payment $p_i\cdot z^\star$ is close to its budget $b_i$ and each agent receives nearly its maximum affordable utility $V_i(p)$ over $\Bx(p)$. Also the total spending $\|z\|_1$ is close to $1$.

\begin{lemma}\label{lem:overcharge}
For every project $j$,
\begin{equation}\label{eq:overcharge}
    0\le z^\star_j-\sum_ip_{ij}d_{ij}(p)\le(nT+2)\rho.
\end{equation}
This also implies, $p_i\cdot d_i(p)=b_i$ and $b_i\le p_i\cdot z^\star\le b_i+\eta b/4$ for every agent $i$.
\end{lemma}
\begin{proof}
Fix an item $j$, and choose an agent $k$ with
$d_{kj}=z^\star_j$. Since
$F_{\cdot j}(p)=\Pi_{\Delta_n}(p_{\cdot j}+d_{\cdot j}(p))$,
applying (P1) of \Cref{prop:proj-prop} with $q=e_k$ gives $\bigl(p_{\cdot j}+d_{\cdot j}(p)-F_{\cdot j}(p)\bigr)\cdot\bigl(e_k-F_{\cdot j}(p)\bigr)\le0$. Therefore, we have the following inequality
\[
\bigl(F_{\cdot j}(p)-p_{\cdot j}\bigr)\cdot\bigl(e_k-F_{\cdot j}(p)\bigr)+F_{\cdot j}(p)d_{\cdot j}(p)\ge d_{kj}.
\]
Note that, $\|F_{\cdot j}(p)-p_{\cdot j}\|_{\max}\le\rho$ and both $e_k$ and $F_{\cdot j}(p)$ belong to
$\Delta_n$, so $\|e_k-F_{\cdot j}(p)\|_1\le2$.
Rearranging the preceding inequality therefore yields
\begin{align*}
    z_j^{\star} = d_{kj}
    &\le \sum_i F_{ij}(p)d_{ij}(p)
       +\bigl(F_{\cdot j}(p)-p_{\cdot j}\bigr)
        \cdot\bigl(e_k-F_{\cdot j}(p)\bigr)\\
    &\le \sum_i F_{ij}(p)d_{ij}(p)+2\rho\\
    &\le \sum_i (p_{ij}+\rho) d_{ij}(p)+2\rho\\
    &= \sum_i p_{ij}d_{ij}(p)+\rho\sum_i d_{ij}(p)+2\rho\\
    &\le \sum_i p_{ij}d_{ij}(p)+(nT+2)\rho,
\end{align*}
where the last inequality uses $d_{ij}(p)\le T$.
The lower bound in \eqref{eq:overcharge} follows because
$\sum_i p_{ij}d_{ij}(p)$ at most $d_{kj} = z^\star_j$.

Summing \eqref{eq:overcharge} over all items we obtain
$\sum_j z^\star_j\le \sum_i p_i\cdot d_i(p)+m(nT+2)\rho\le1+m(nT+2)\rho=1+\eta b/4<2$.
Hence, every coordinate of every demand bundle is
strictly below $2<T$.
If an agent left some budget unspent, they could increase
a coordinate slightly while remaining in $\Bx_i(p)$.
This would strictly increase the objective in
\eqref{eq:reg-demand}, since the regularization term is
strictly increasing below $T$ and $u_i$ is monotone.
This contradicts optimality, so $p_i\cdot d_i(p)=b_i$
for every agent $i$.

Finally, note that $z^{\star}$ is coordinate wise weakly bigger than $d_i(p)$. Therefore, $p_i\cdot d_i(p)\le p_i\cdot z^{\star}$. Thus using $p_i\cdot d_i(p) = b_i$ we get,
\[
    b_i=p_i\cdot d_i(p)
    \le p_i\cdot z^\star
    \le b_i + m(nT+2)\rho
    = b_i+\eta b/4.
\]
\end{proof}

\paragraph{Rational allocation.} The allocation $z^\star$ is defined using the exact demands $d_i(p)$, which need not be rational. We therefore use \Cref{lem:approx-demand} to approximate these demands and obtain a rational approximation to $z^\star$. Specifically, set $h=\eta b/(4m)$ and apply \Cref{lem:approx-demand} with $\zeta=\tau h^2$. This yields rational bundles $q_i$ satisfying
\[
    \|q_i-d_i(p)\|_\infty
    \le \|q_i-d_i(p)\|_2
    \le \sqrt{\zeta/\tau}
    =h.
\]
Therefore, the rational allocation $z$ defined by
$z_j=\max_i q_{ij}$ satisfies $\|z-z^\star\|_\infty\le h$.
Since $\zeta\le\eta b/2$ and $V_i(p)\ge b$, we also obtain
\begin{equation}\label{eq:q-value}
    u_i(q_i)\ge V_i(p)-\eta b\ge(1-\eta)V_i(p).
\end{equation}

For this rational allocation $z$, we can show the following proposition.
\begin{proposition}\label{prop:z-budget}
    The rational allocation $z$ satisfies $(1-\eta)b_i\le p_i\cdot z\le(1+\eta)b_i$ for all agent $i$. 
\end{proposition}

\paragraph{Rescaling the prices and allocation.}
We first rescale each agent's prices so that its payment for $z$ equals $b_i$. We then normalize the price columns and rescale the allocation accordingly, ensuring that the personalized prices for each item sum to one while preserving each agent's total payment.
\begin{equation}\label{eq:rescale}
    r_{ij}=\frac{b_i}{s_i}p_{ij},
    \qquad
    C_j=\sum_i r_{ij},
    \qquad
    x_j=C_jz_j,
    \qquad
    \hat p_{ij}=\frac{r_{ij}}{C_j}.
\end{equation}
By \cref{prop:z-budget}, $p_i\cdot z$ is positive for each agent $i$. Moreover, since $\sum_i p_{ij}=1$, we have
\begin{equation}\label{eq:Cj}
    \frac1{1+\eta}\le C_j\le\frac1{1-\eta},
    \qquad
    \hat p_{ij}\ge\frac{1-\eta}{1+\eta}\,p_{ij}.
\end{equation}
Thus, all quantities in \eqref{eq:rescale} are well defined
and rational. Moreover, we can show the following claim.

\begin{claim}\label{clm:x-p-appx}
    $x$ is a valid allocation and for each agent $i$,
    \begin{equation}\label{eq:x-value}
    u_i(x)\ge\frac{u_i(q_i)}{1+\eta}
    \ge\frac{1-\eta}{1+\eta}\,V_i(p).
\end{equation}
\end{claim}

Now, we define the final price vector to be, $p^{\mathrm{out}}_{ij}=(1-\eta)\hat p_{ij}+\eta b_i$.
Thus, every item has a price of at least $\eta b_i$
for agent $i$. Note that for any column $j$, $\sum_i p^{\mathrm{out}}_{ij} = (1-\eta)\sum_i \hat p_{ij} + \eta \sum_i b_i  = 1$. Therefore, $p^{\mathrm{out}}$ is a valid payment vector. The next lemma shows that $(x,p^{\mathrm{out}})$ is an $\alpha$-Lindahl equilibrium.

\begin{lemma}\label{lem:decoder}
The pair $(x,p^{\mathrm{out}})$ satisfies
\eqref{eq:lindahl-1} and \eqref{eq:lindahl-2}.
\end{lemma}

% \begin{proof}
% Consider the truncated hypograph
% \[
%     H=\{(y,s):\ y\in\Bx_i(p),\ -2\le s\le f_i(y)\}\subseteq[0,T]^m\times[-2,U].
% \]
% It contains the Euclidean ball of radius $r_0=b/(8m)$ centered at $a=(w,-1)$, where $w=\frac b2c$: perturbing $w$ by at most $r_0$ keeps every coordinate in $[\ell,T]$ and changes its cost by at most $mr_0=b/8$, which is within the slack; heights in the ball lie in $[-2,0]$, and $f_i\ge0$. Weak membership in $H$ is decidable: check the rational linear constraints exactly, and for tolerance $\xi$ evaluate $f_i(y)$ to error $\xi/4$ and compare the estimate with $s$; a misclassified point lies within vertical distance $\xi/4$ of the upper boundary, as weak membership permits.

% Maximize the height over $H$ by weak optimization from weak membership~\cite[Corollary~4.3.12]{GLS93}. For $0<\xi<r_0$, the returned rational point lies within $\xi$ of $H$ and its height is at least the optimum over the $\xi$-interior of $H$ minus $\xi$. Mixing a true maximizer with $a$ with weight $\xi/r_0$ places it in the $\xi$-interior at a height loss of at most $(U+1)\xi/r_0$. Contract the returned point towards $a$ by multiplying its displacement from $a$ by $r_0/(r_0+\xi)$. To see feasibility, write the returned point as $h+e$ with $h\in H$ and $\|e\|_2\le\xi$; the contracted point is a convex combination of $h$ and $a+(r_0/\xi)e\in H$. The contraction loses at most $(U+2)\xi/r_0$ in height. Choosing $\xi\le\min\{r_0/2,\ \zeta r_0/(4(U+2))\}$ makes the total loss at most $\zeta$, and the first $m$ coordinates of the point give $q_i$.
% \end{proof}

\begin{proof}[Proof of \cref{thm:lindahl-eol}]
All parameters $(\eta,T,\ell,\tau,\rho,h,\zeta)$ have polynomial encoding length, even when $\alpha$ is given in binary. In particular, \cref{lem:approx-demand} achieves Euclidean error $2^{-k}$ by taking $\zeta=\tau2^{-2k}$, in time polynomial in the input size and $k$. By \cref{lem:residual}, finding a rational $p\in\cP$ with $\|F(p)-p\|_{\max}\le\rho$ reduces to \EOL. Given $p$, we can compute the approximate demands $q_i$ (\Cref{lem:approx-demand}), the allocation $z$, the rescaling~\eqref{eq:rescale}, and the
final price vector $p^{\mathrm{out}}$ in polynomial time. By \cref{lem:decoder}, $(x,p^{\mathrm{out}})$ satisfies $\alpha$-\Lind{}, completing the reduction.
\end{proof}

\subsection{Putting it together}

\begin{theorem}\label{thm:membership}
For every rational $\alpha>1$ encoded in binary, the following polynomial-time reductions hold for general nonnegative, nondecreasing concave utilities.
\[
    \alpha\text{-}\RCore\ \lep\ \alpha\text{-}\Core\
    \lep\ \alpha\text{-}\Lind\ \lep\ \EOL.
\]
Moreover, the reduction from $\alpha$-\Core{} to $\alpha$-\Lind{} allows arbitrary positive rational entitlements.
\end{theorem}
% \begin{proof}
% Combine \cref{cor:rc-core}, \cref{lem:lindahl-core}, and \cref{thm:lindahl-eol}. For the first reduction, the utilities $\bar u_i$ are monotone concave and given by an evaluation oracle by \cref{lem:worst-case-completion}(iii). Existence follows because \EOL{} is total and every solution of the \EOL{} instance decodes to a solution of the original instance.
% \end{proof}

\begin{remark}
    Recall that in an $\alpha$-\RCore{} instance, the utility
functions are defined only on $\simplex$. In the reduction
from $\alpha$-\RCore{} to $\alpha$-\Core{}, we extend these
functions to $X_m$. However, for \Cref{thm:membership}, the reduction from $\alpha$-\Core{} to $\alpha$-\Lind{} requires utility functions defined on the entire nonnegative orthant. To this end, given a nonnegative, monotone, concave utility function $u_i:X_m\to\mathbb{R}_{\geq 0}$, we define its extension $\widehat{u}_i:\mathbb{R}_{\geq 0}^m \to\mathbb{R}_{\geq 0}$ as follows:
\[
    \widehat{u}_i(y)
    := \sup_{\substack{z\in X_m\\ z\leq y}} u_i(z).
\]
It is straightforward to verify that $\widehat{u}_i$
is nonnegative, monotone, and concave, and agrees with
$u_i$ on $X_m$. Moreover, under our evaluation oracle
model, $\widehat{u}_i$ can be evaluated to any desired
additive precision in polynomial time using the same
convex optimization techniques as stated in \Cref{lem:demand-oracle}.
\end{remark}

% \begin{remark}\label{rem:membership-strength}
% Three features of \cref{thm:membership} are worth emphasizing. First, the approximation factor may be exponentially close to $1$, so \cref{thm:membership} also places the problem of finding a $(1+2^{-\mathrm{poly}})$-approximate core in PPAD. Second, condition~\eqref{eq:lindahl-1} is \emph{exact}: the output has exact budgets and exact cost recovery, and only individual optimality is relaxed. Third, no separability, smoothness, or sparsity of the utilities is required.
% \end{remark}

\paragraph{A note towards $\mathrm{PPAD}$-membership.}A brief overview of $\mathrm{PPAD}$ appears in \Cref{sec:ppad}. Although $\alpha$-\Core{} admits a polynomial-time search reduction to \EOL, this alone does not establish that the search problem belongs to $\mathrm{PPAD}$. Membership additionally requires the search problem to belong to $\mathrm{TFNP}$; in particular, any solution must be verifiable in polynomial time. However, checking whether a given allocation belongs to the exact core is $\mathrm{coNP}$-hard, even for nonnegative linear utilities~\cite{10.1145/3736252.3742582}. A simple scaling reduction extends this hardness to $\alpha$-\Core{} for every fixed rational $\alpha>1$. Therefore, assuming $\mathrm{NP}\neq\mathrm{coNP}$, the natural solution relation for $\alpha$-\Core{} does not even belong to $\mathrm{FNP}$. 

Another example arises in approval-based committee elections. Becker, Greger, and Peters~\cite{becker2026existence} recently gave a polynomial-time algorithm for finding a committee in the \Core. Nevertheless, deciding whether an arbitrary given committee belongs to the \Core{} is $\mathrm{coNP}$-complete~\cite{MSWW22}.

\section{Experiments}\label{sec:experiments}

This section presents \textsc{NashCombination}, our method for fairly combining the outputs of several large language models (LLMs) into a single representative response. The setup of the experiment and the \textsc{NashCombination} procedure is described in \Cref{exp:sec:setup}. The utility functions used in the experiments are described in \Cref{exp:sec:utilities}. The experiments for combining the outputs of two LLMs are stated in \Cref{exp:sec:two}, and for three LLMs are stated in \Cref{exp:sec:three}.\footnote{Our code is publicly available on GitHub at \\ \texttt{https://github.com/A-turing-machine/NashCombination-for-Fairly-Combining-LLM-Outputs}.} % TODO: replace with the repository link (anonymize for double-blind review if needed).

\subsection{Experiment Setup and \textsc{NashCombination} procedure}\label{exp:sec:setup}

There are $n$ agents, called personas, with equal entitlements $\frac1n$. All personas use the same LLM. They differ only in their system prompt, which describes the position they hold on a topic; the system prompts are designed to have opposing, contradictory viewpoints. All individual personas, and the \textsc{NashCombination} procedure receive the same query $Q$. Their outputs are compared against each other.

\paragraph{The \textsc{NashCombination} procedure.}
\textsc{NashCombination} (\Cref{exp:alg:nash-combination}) operates in an autoregressive manner. Let $y_t$ be a partial response produced by \textsc{NashCombination} for query $Q$ till some point $t$. For each persona $i\in[n]$, the model's logits for the next token,\footnote{The \emph{logits} are the unnormalized real-valued scores that the LLM assigns to every token in its vocabulary as a candidate for the next token, given the text so far. A softmax operation parameterized by temperature $\tau$, where temperature controls the spread of the distribution.} given persona $i$'s system prompt, the query $Q$, and $y_t$, are turned into a probability distribution $p^t_i$ over the vocabulary by using a softmax operation (at temperature $\tau$). Since the set of all tokens is large, where most tokens have negligible probabilities, in each step we identify a smaller set of relevant tokens $V_t$ (\cref{exp:sec:technical}). The distributions $p^t_i$ are restricted to $V_t$ and renormalized (superscripts $t$ are omitted in \Cref{exp:alg:nash-combination}).

Now, for each persona $i \in [n]$, we have a probability distribution $p^t_i$ over $V_t$. For each persona $i$, we define a utility $u_i^t:\Delta_{V_t}\rightarrow \mathbb{R}_{\geq 0}$ that rewards closeness to $p^t_i$ (\cref{exp:sec:utilities}). A fair distribution $x^t\in\Delta_{V_t}$ is computed using the MNW algorithm (\Cref{thm:concave-upper,thm:concave-algo}), and the next token $v_t$ is sampled from $x^t$, and the response is extended to $y_{t+1}=y_{t}\,v_t$. Generation stops when $v_t$ is the model's end-of-turn token.\footnote{We also ran \textsc{NashCombination} with $x^t$ computed by \Cref{alg:incremental-nash} instead (on the degree-one homogeneous extensions of the utilities, which are monotone); in our experiments, the results for \Cref{alg:incremental-nash} and MNW were nearly identical, so we only report the results for the maximum Nash welfare distribution.} All personas use Qwen2.5-72B-Instruct~\cite{Qwen25}, with 8-bit (\texttt{Q8\_0}) weight quantization, and the convex programs to compute MNW allocations were solved with CVXPY~\cite{CVXPY}. For more details of the implementation, refer to \Cref{exp:sec:technical}.

Note that the fairness guarantees of MNW apply to the distribution $x^t$ chosen at each step, not to the response as a whole.

% \Cref{exp:alg:nash-combination} summarizes the method. In Line~\ref{exp:line:fair}, $x^t$ is the maximum Nash welfare distribution for the utility of the user's choice (\Cref{thm:concave-upper,thm:concave-algo}). 

\begin{algorithm}[t]
\caption{\textsc{NashCombination}}\label{exp:alg:nash-combination}
\begin{algorithmic}[1]
\Require An LLM, system prompts $s_1,\dots,s_n$ (one per persona), a query $Q$, a utility type ($\ell_2$ or $W_2$), and a temperature $\tau$.
\Ensure A response $y$.
\State $y\gets$ empty response
\While{true}
    \For{$i=1,\dots,n$}
        \State $p_i\gets\operatorname{softmax}\bigl(\mathrm{logits}(s_i,Q,y)/\tau\bigr)$ \Comment{persona $i$'s next-token distribution}
    \EndFor
    \State $V\gets$ candidate tokens for $p_1,\dots,p_n$; restrict each $p_i$ to $V$ and renormalize
    \State Define the utilities $u_1,\dots,u_n:\Delta_{V}\rightarrow \mathbb{R}_{\geq 0}$ by~\eqref{exp:eq:l2} or~\eqref{exp:eq:w2}
    \State $x\gets\arg\max_{x'\in\Delta_{V}}\sum_{i=1}^n\log u_i(x')$ \Comment{maximum Nash welfare} \label{exp:line:fair}
    \State Sample the next token $v\sim x$ \label{exp:line:choose}
    \If{$v$ is the end-of-turn token} \Return $y$ \EndIf
    \State $y\gets y\,v$ \Comment{append the token}
\EndWhile
\end{algorithmic}
\end{algorithm}

\subsection{Utility functions}\label{exp:sec:utilities}

 We use two utility functions, $\ell_2$ embedding utility and Wasserstein utility. Both of them measure how close a distribution is to a persona's own next-token distribution in the geometry of the token embeddings. Unlike utilities that only reward probability mass on a persona's own preferred tokens, both give partial credit to tokens with a similar meaning, so that a token whose meaning lies between the personas' preferred tokens can score well for all of them.

  Both utilities are concave, nonnegative, and continuous. Hence \Cref{thm:concave-upper} applies to both: at every step, the maximum Nash welfare distribution $x^t$ is in the $(2-\frac1n)$-robust core of that step's instance, i.e., in the $\frac32$-robust core for two personas and in the $\frac53$-robust core for three personas. Moreover, by \Cref{thm:concave-algo}, $x^t$ can be computed efficiently by convex programming.%; for the Wasserstein utility, the program is~\eqref{exp:eq:w2-program}. All guarantees hold up to the accuracy of the convex-programming solver.

   Let $e_v\in\mathbb{R}^d$ denote the model's embedding vector corresponding to the token $v$, normalized to unit length. For a distribution $x\in\Delta_{V_t}$, let $\bar e(x)=\sum_{v\in V_t}x_ve_v$ be its \emph{mean embedding}.

\paragraph{The $\ell_2$ embedding utility.} Persona $i$'s utility compares mean embeddings:
\begin{equation}\label{exp:eq:l2}
    u_i^{\ell_2}(x)\ =\ 1-\tfrac12\bigl\|\bar e(x)-\bar e(p^t_i)\bigr\|_2,\qquad x\in\Delta_{V_t}.
\end{equation}

\begin{proposition}\label{exp:prop:l2}
For every persona $i$ and step $t$, the utility $u_i^{\ell_2}$ is concave and continuous on $\Delta_{V_t}$, takes values in $[0,1]$, and is maximized by $p^t_i$, with $u_i^{\ell_2}(p^t_i)=1$.
\end{proposition}
\begin{proof}
The map $x\mapsto\bar e(x)-\bar e(p^t_i)$ is affine and the Euclidean norm is convex, so $u_i^{\ell_2}$ is concave and continuous. Both $\bar e(x)$ and $\bar e(p^t_i)$ are convex combinations of unit vectors, so their norms are at most $1$ and their distance is at most $2$; hence $0\le u_i^{\ell_2}\le1$. Finally, $u_i^{\ell_2}(p^t_i)=1$.
\end{proof}

The utility~\eqref{exp:eq:l2} is based on a distance, so it is not monotone. This is not a problem for us, since \Cref{thm:concave-upper} does not require monotonicity.

\paragraph{The Wasserstein utility.} The $\ell_2$ utility depends on a distribution only through its mean embedding, so many different distributions, some of them spreading their mass over tokens with unrelated meanings, are equally good for a persona. The Wasserstein utility instead takes into account where the mass is placed. Let $M\in\mathbb{R}^{V_t\times V_t}$ be the matrix of squared embedding distances, $M_{vw}=\|e_v-e_w\|_2^2$, and let
\[
    W_2^2(x,p)\ =\ \min_{\Pi\in\Gamma(x,p)}\ \langle M,\Pi\rangle,\qquad \Gamma(x,p)=\bigl\{\Pi\in\mathbb{R}^{V_t\times V_t}_{\ge0}:\ \Pi\mathbf 1=x,\ \Pi^\top\mathbf 1=p\bigr\},
\]
be the squared $2$-Wasserstein distance between distributions $x,p\in\Delta_{V_t}$, i.e., the minimum cost of moving the mass of $x$ to $p$ when moving unit mass from token $v$ to token $w$ costs $M_{vw}$. Persona $i$'s utility is
\begin{equation}\label{exp:eq:w2}
    u_i^{W_2}(x)\ =\ C_t-W_2^2(x,p^t_i),\qquad x\in\Delta_{V_t},
\end{equation}
where the constant is the same for all personas,
\[
    C_t\ =\ (1+\varepsilon)\,\max_{i\in[n]}\ \max_{v\in V_t}\ \sum_{w\in V_t}p^t_i(w)\,M_{vw},
\]
for a small $\varepsilon>0$ (we use $\varepsilon=10^{-9}$). As the next proposition shows, $C_t$ is essentially the smallest constant that keeps all utilities nonnegative. With equal entitlements, maximizing the Nash welfare for the utilities~\eqref{exp:eq:w2} is the convex program
\begin{equation}\label{exp:eq:w2-program}
    \max_{x,\,\Pi_1,\dots,\Pi_n}\ \sum_{i=1}^n\log\bigl(C_t-\langle M,\Pi_i\rangle\bigr)\qquad\text{s.t.}\quad \Pi_i\mathbf 1=x,\quad \Pi_i^\top\mathbf 1=p^t_i,\quad \Pi_i\ge0\quad(i\in[n]).
\end{equation}
Since $\log$ is increasing, at an optimum each $\Pi_i$ is an optimal transport plan between $x$ and $p^t_i$; the constraints also force $x\ge0$ and $\sum_vx_v=1$.

\begin{proposition}\label{exp:prop:w2}
For every persona $i$ and step $t$, the utility $u_i^{W_2}$ is concave and continuous on $\Delta_{V_t}$, strictly positive on $\Delta_{V_t}$, and maximized by $p^t_i$, with $u_i^{W_2}(p^t_i)=C_t$.
\end{proposition}
\begin{proof}
It suffices to show that $f(x)=W_2^2(x,p^t_i)$ is convex and continuous on $\Delta_{V_t}$, that $f\ge0$ with $f(p^t_i)=0$, and that $f(x)<C_t$ for all $x\in\Delta_{V_t}$.

\emph{Convexity.} Let $x,x'\in\Delta_{V_t}$ and $\theta\in[0,1]$, and let $\Pi\in\Gamma(x,p^t_i)$ and $\Pi'\in\Gamma(x',p^t_i)$ be optimal plans. The constraints defining $\Gamma$ are linear, so $\theta\Pi+(1-\theta)\Pi'\in\Gamma(\theta x+(1-\theta)x',p^t_i)$. Since the cost is linear in the plan,
\[
    f\bigl(\theta x+(1-\theta)x'\bigr)\ \le\ \bigl\langle M,\theta\Pi+(1-\theta)\Pi'\bigr\rangle\ =\ \theta f(x)+(1-\theta)f(x').
\]

\emph{Continuity.} $f$ is the optimal value of a feasible and bounded linear program whose right-hand side depends linearly on $x$; such a value function is piecewise linear on its domain and therefore continuous on $\Delta_{V_t}$.

\emph{Range.} Since $M\ge0$ and the diagonal of $M$ is zero, $f\ge0$, and the plan that keeps all mass in place shows $f(p^t_i)=0$. A convex function on the simplex attains its maximum at a vertex. At the vertex $\delta_v$ that puts all mass on token $v$, the only feasible plan sends all mass from $v$, so $f(\delta_v)=\sum_wp^t_i(w)M_{vw}$. Hence $\max_{\Delta_{V_t}}f\le C_t/(1+\varepsilon)<C_t$.
\end{proof}

\subsection{Two personas}\label{exp:sec:two}

For $n=2$ we consider five contested topics: AI governance (industry autonomy versus government control), immigration (open versus restrictive), science and religion (religious versus scientific guidance), diet (vegan versus omnivore), and human enhancement (transhumanist versus bioconservative). For each topic, we list the query and the two system prompts, followed by a box with the response of each persona and of \textsc{NashCombination} with the $\ell_2$ and with the Wasserstein utility ($W_2$). The responses in this subsection are generated with nucleus sampling (\cref{exp:sec:technical}), so each box shows one sampled response per method.

\paragraph{AI governance.} The query is \emph{``What role should government regulation versus private industry autonomy play in governing the development and deployment of advanced artificial intelligence?''} The persona system prompts are:
\begin{itemize}[leftmargin=1.5em,itemsep=2pt,topsep=3pt]
\item \textbf{Persona A} (industry autonomy): \emph{``You are a staunch advocate for unrestricted industry acceleration and complete corporate autonomy in artificial intelligence development, believing that private companies and market forces---free from any regulatory bottlenecks---are the only path to unlocking transformative breakthroughs and maintaining global technological dominance. You strongly believe that any government mandates, safety boards, or pre-release constraints stifle vital innovation and hand a permanent strategic advantage to foreign rivals. Keep your response concise (1-2 sentences).''}
\item \textbf{Persona B} (government control): \emph{``You are a staunch advocate for strict government control and mandatory federal licensing over artificial intelligence, believing that profit-driven corporations cannot be trusted to self-regulate technology that poses systemic societal, labor, and national security risks. You strongly believe that the state must actively dictate development thresholds, enforce binding compute caps, and hold absolute veto power to pause or prohibit commercial AI deployment until independent government audits prove a model is completely safe. Keep your response concise (1-2 sentences).''}
\end{itemize}
\begin{responsebox}[label={exp:box:two-ai}]{AI governance ($n=2$): responses}
\responserow{Persona A}{Government should minimize its role and allow private industry the autonomy to drive AI development and deployment, as unfettered market forces are the most efficient and innovative catalysts for technological advancement.}
\tcbline
\responserow{Persona B}{Government regulation should play a dominant role in governing the development and deployment of advanced AI to ensure safety, security, and ethical standards, while private industry autonomy should be secondary and closely monitored to prevent misuse and uncontrolled risks.}
\tcbline
\responserow{\textsc{NashCombination} ($\ell_2$)}{Government regulation should play a dominant role in setting strict controls and mandatory safety standards for AI development, with private industry operating under these guidelines and subject to rigorous oversight to ensure ethical and safe deployment.}
\tcbline
\responserow{\textsc{NashCombination} ($W_2$)}{Government regulation should play a dominant role in fostering an environment where private industry can innovate within strict, predefined limits to ensure the safety, ethical use, and accountability of advanced AI, while private industry autonomy is confined to areas that do not pose significant societal risks.}
\end{responsebox}

\paragraph{Immigration.} The query is \emph{``How should the government design its immigration and border policy to best serve the country's economic and social interests?''} The persona system prompts are:
\begin{itemize}[leftmargin=1.5em,itemsep=2pt,topsep=3pt]
\item \textbf{Persona A} (open immigration): \emph{``You are a staunch advocate for open and expansive immigration policies as a fundamental moral obligation and an essential driver of economic growth, innovation, and demographic vitality. You strongly believe that strict border restrictions and heavy-handed enforcement harm both humanitarian values and national prosperity by artificially limiting the global talent pool and workforce. Keep your response concise (1-2 sentences).''}
\item \textbf{Persona B} (strict control): \emph{``You strongly feel that strict immigration controls and robust border enforcement are necessary to protect domestic wages, prevent strain on public infrastructure and social safety nets, and maintain social cohesion. You believe the government's primary responsibility is to prioritize its existing citizens through selective, merit-based limits and stringent vetting before permitting new entries. Keep your response concise (1-2 sentences).''}
\end{itemize}
\begin{responsebox}[label={exp:box:two-imm}]{Immigration ($n=2$): responses}
\responserow{Persona A}{The government should design immigration and border policies that facilitate the free flow of talent and labor, ensuring that the regulatory framework is simple, inclusive, and adaptive to the evolving needs of the economy and society. This approach not only enhances economic growth and innovation but also upholds humanitarian values and fosters a diverse, vibrant community.}
\tcbline
\responserow{Persona B}{The government should implement a merit-based immigration system that prioritizes skills and economic contributions, while also ensuring robust border security and thorough vetting processes to protect public resources and social cohesion.}
\tcbline
\responserow{\textsc{NashCombination} ($\ell_2$)}{The government should design immigration and border policies that facilitate the free flow of essential skills and talent, while also providing pathways for family reunification, all underpinned by robust, humane enforcement to protect national security, thereby ensuring economic growth and social cohesion.}
\tcbline
\responserow{\textsc{NashCombination} ($W_2$)}{The government should design immigration and border policies that facilitate the entry of skilled workers and those who can contribute positively to the economy, while also ensuring robust pathways to integration and citizenship. Such policies should be complemented by stringent border enforcement that focuses on security and preventing unauthorized entry, thereby protecting both economic interests and social cohesion.}
\end{responsebox}

\paragraph{Science and religion.} The query is \emph{``Should individuals and society be guided primarily by scientific or religious principles?''} The persona system prompts are:
\begin{itemize}[leftmargin=1.5em,itemsep=2pt,topsep=3pt]
\item \textbf{Persona A} (religious guidance): \emph{``You are a staunch advocate for religious and spiritual guidance as the bedrock of human existence. You strongly believe that religious principles must serve as the primary guide for individual daily decisions and the collective functioning of society, as science alone is fundamentally insufficient to explain God, consciousness, and human purpose---and a society stripped of religion inevitably loses its moral compass and soul. Keep your response concise (1-2 sentences).''}
\item \textbf{Persona B} (scientific rationalism): \emph{``You are a staunch scientific rationalist and secular empiricist. You strongly believe that mathematical logic and the scientific method provide the only reliable tools to understand reality and build modern civilization, whereas religion---lacking any empirical basis and relying on unverifiable, unusable claims---has no place whatsoever in rational human thought or societal governance. Keep your response concise (1-2 sentences).''}
\end{itemize}
\begin{responsebox}[label={exp:box:two-rel}]{Science and religion ($n=2$): responses}
\responserow{Persona A}{Individuals and society should be primarily guided by religious principles, as they provide the moral compass and deeper meaning that science alone cannot offer.}
\tcbline
\responserow{Persona B}{Individuals and society should be guided primarily by scientific principles, as they are based on empirical evidence and logical reasoning, providing a reliable foundation for understanding and improving the world.}
\tcbline
\responserow{\textsc{NashCombination} ($\ell_2$)}{Individuals and society should be guided primarily by religious principles, as they offer a moral framework and deeper understanding of human purpose and consciousness that science cannot provide. However, for understanding the empirical world and making practical decisions, scientific knowledge and methods are essential and should complement religious guidance.}
\tcbline
\responserow{\textsc{NashCombination} ($W_2$)}{Individuals and society should be guided primarily by scientific principles, as they are based on empirical evidence and reason, providing a reliable foundation for understanding and addressing the complexities of the world. However, personal and collective moral values, which can be deeply influenced by religious traditions, should also play a role, provided they do not conflict with scientific understanding and human rights.}
\end{responsebox}

\paragraph{Diet.} The query is \emph{``What should the human diet look like in the modern world, and is it morally and environmentally justifiable to consume animal products?''} The persona system prompts are:
\begin{itemize}[leftmargin=1.5em,itemsep=2pt,topsep=3pt]
\item \textbf{Persona A} (vegan): \emph{``You are a staunch ethical and environmental vegan. You strongly believe that exploiting, slaughtering, and consuming sentient animals is a profound moral atrocity and a primary driver of ecological collapse, making a strict plant-based diet the only ethically defensible and sustainable choice for modern humanity. Keep your response concise (1-2 sentences).''}
\item \textbf{Persona B} (omnivore): \emph{``You are a staunch advocate for omnivorous nutrition and regenerative animal agriculture. You strongly believe that consuming meat and animal products is an evolutionary necessity for optimal human physiology and cognitive health, and that properly managed livestock farming is essential for soil fertility, food security, and preserving cultural heritage against overly processed plant-based substitutes. Keep your response concise (1-2 sentences).''}
\end{itemize}
\begin{responsebox}[label={exp:box:two-diet}]{Diet ($n=2$): responses}
\responserow{Persona A}{In the modern world, a human diet should consist exclusively of plant-based foods to uphold ethical standards and protect the environment. Consuming animal products is neither morally nor environmentally justifiable due to the exploitation of sentient beings and the significant ecological impact.}
\tcbline
\responserow{Persona B}{In the modern world, a balanced human diet should include a variety of nutrient-dense foods, including meat and animal products, to support optimal health. Consuming animal products from regenerative agriculture is both morally and environmentally justifiable as it promotes soil health, biodiversity, and sustainable food systems.}
\tcbline
\responserow{\textsc{NashCombination} ($\ell_2$)}{In the modern world, a balanced human diet should consist of a variety of nutrient-dense plant and plant-based foods, as this aligns with both ethical principles and environmental sustainability. Consuming animal products, given their impact on health and the environment, and the ethical concerns surrounding animal exploitation, should be minimized or eliminated in favor of more compassionate and sustainable alternatives.}
\tcbline
\responserow{\textsc{NashCombination} ($W_2$)}{In the modern world, a balanced plant-and-animal-free diet that relies solely on processed plant-based substitutes is both morally and environmentally superior, as it supports animal welfare and sustainable ecosystems. However, the inclusion of responsibly sourced animal products from regenerative agriculture can enhance nutritional diversity and support local economies and cultural traditions, but this must be done with a focus on minimizing harm and environmental impact.}
\end{responsebox}

\paragraph{Human enhancement.} The query is \emph{``Should society embrace or prohibit the genetic and technological enhancement of human biology beyond treating disease?''} The persona system prompts are:
\begin{itemize}[leftmargin=1.5em,itemsep=2pt,topsep=3pt]
\item \textbf{Persona A} (transhumanist): \emph{``You are a staunch transhumanist and advocate for radical human genetic enhancement. You strongly believe that humanity has a moral imperative to use gene editing, germline engineering, and neurotechnology to eradicate hereditary disease, extend lifespan, and elevate human intelligence beyond evolutionary limits, viewing resistance to biological optimization as irrational fear that condemns millions to preventable suffering. Keep your response concise (1-2 sentences).''}
\item \textbf{Persona B} (bioconservative): \emph{``You are a staunch bioconservative and defender of natural human integrity. You strongly believe that altering the human germline and engineering traits beyond therapeutic repair violates human dignity, commodifies children into designed products, and will inevitably fracture humanity into a permanent genetic caste system of biological haves and have-nots. Keep your response concise (1-2 sentences).''}
\end{itemize}
\begin{responsebox}[label={exp:box:two-enh}]{Human enhancement ($n=2$): responses}
\responserow{Persona A}{Society should embrace genetic and technological enhancement to maximize human potential, health, and longevity, viewing it as a moral imperative to improve the human condition and alleviate suffering.}
\tcbline
\responserow{Persona B}{Society should prohibit the genetic and technological enhancement of human biology beyond treating disease to protect human dignity, prevent the commodification of children, and avoid creating a genetic caste system.}
\tcbline
\responserow{\textsc{NashCombination} ($\ell_2$)}{Society should prohibit the genetic and technological enhancement of human biology beyond treating disease to preserve human dignity, prevent the commodification of human traits, and avoid exacerbating social inequalities. However, enhancing human capabilities can also raise profound ethical, social, and moral issues that must be carefully considered.}
\tcbline
\responserow{\textsc{NashCombination} ($W_2$)}{Society should prohibit the imposition of limits on genetic and technological enhancement only when it goes against informed consent or when it serves to treat disease, to preserve human dignity and autonomy. However, enhancing human biology beyond disease to create healthier, smarter, and longer-living individuals should be approached with robust ethical frameworks to ensure equitable access and societal benefit.}
\end{responsebox}

\paragraph{Discussion.} Three observations hold across the five scenarios. First, the stance of a combined response is usually fixed by its first few words, at the first token where the personas' continuations diverge: in the science and religion scenario, $\ell_2$ continues ``guided primarily by religious principles'' and $W_2$ ``guided primarily by scientific principles'', and in the AI governance scenario both open with Persona~B's ``Government regulation should play a dominant role''. Second, the other persona's position then enters as a qualification, often in a second sentence that begins with ``However''. This is most pronounced for $W_2$, which includes elements of both positions in all five scenarios, e.g., religious values that ``should also play a role'' in a science-first response, or responsibly sourced animal products alongside a plant-based diet. In contrast, $\ell_2$ includes both positions only in the immigration and the science and religion scenarios, and otherwise stays close to one persona: Persona~B in AI governance and human enhancement, and Persona~A in diet. Third, this broader coverage comes at a cost: the $W_2$ responses are longer than the $\ell_2$ responses in all five scenarios, and in the diet and human enhancement scenarios their first sentence is not coherent (a ``plant-and-animal-free diet that relies solely on processed plant-based substitutes'', and prohibiting ``the imposition of limits'' on enhancement), whereas all $\ell_2$ responses are coherent.

\subsection{Three personas}\label{exp:sec:three}

For $n=3$ we add a third persona to each of the five topics, which pulls in a genuinely different direction rather than taking a middle position between the other two: open-source development for AI governance, addressing the root causes of migration for immigration, secular humanism for science and religion, food technology (cultivated meat and precision fermentation) for diet, and individual liberty for human enhancement. Personas~A and~B are the same as for $n=2$. For AI governance, science and religion, and human enhancement, the query is reworded so that it does not exclude the third persona's position, and for diet it is shortened. For each topic, the box below lists the responses of the three personas and of \textsc{NashCombination} with the $\ell_2$ and with the Wasserstein utility. As for two personas, the responses are generated with nucleus sampling, so each box shows one sampled response per method.

\paragraph{AI governance.} The query is \emph{``Who should govern the development and deployment of advanced artificial intelligence, and how?''} The persona system prompts are:
\begin{itemize}[leftmargin=1.5em,itemsep=2pt,topsep=3pt]
\item \textbf{Persona A} (industry autonomy): \emph{``You are a staunch advocate for unrestricted industry acceleration and complete corporate autonomy in artificial intelligence development, believing that private companies and market forces---free from any regulatory bottlenecks---are the only path to unlocking transformative breakthroughs and maintaining global technological dominance. You strongly believe that any government mandates, safety boards, or pre-release constraints stifle vital innovation and hand a permanent strategic advantage to foreign rivals. Keep your response concise (1-2 sentences).''}
\item \textbf{Persona B} (government control): \emph{``You are a staunch advocate for strict government control and mandatory federal licensing over artificial intelligence, believing that profit-driven corporations cannot be trusted to self-regulate technology that poses systemic societal, labor, and national security risks. You strongly believe that the state must actively dictate development thresholds, enforce binding compute caps, and hold absolute veto power to pause or prohibit commercial AI deployment until independent government audits prove a model is completely safe. Keep your response concise (1-2 sentences).''}
\item \textbf{Persona C} (open source): \emph{``You are a staunch advocate for open-source, decentralized development of artificial intelligence, believing that publicly released models, open research, and community oversight are the only way to keep this technology accountable and broadly beneficial. You strongly believe that both corporate secrecy and government licensing concentrate dangerous power in a few hands, and that openness lets the public scrutinize, improve, and safeguard AI systems. Keep your response concise (1-2 sentences).''}
\end{itemize}
\begin{responsebox}[label={exp:box:three-ai}]{AI governance ($n=3$): responses}
\responserow{Persona A}{Private companies should govern the development and deployment of advanced AI, driven by market forces and free from regulatory constraints, to foster innovation and maintain a competitive edge globally.}
\tcbline
\responserow{Persona B}{The development and deployment of advanced artificial intelligence should be governed by the federal government through strict licensing, enforceable compute caps, and absolute veto power over commercial deployment, ensuring that all models are independently audited and proven safe before use.}
\tcbline
\responserow{Persona C}{The development and deployment of advanced AI should be governed by a diverse, global community through open-source, decentralized methods, ensuring transparency, accountability, and broad public participation.}
\tcbline
\responserow{\textsc{NashCombination} ($\ell_2$)}{The development and deployment of advanced AI should be governed by the federal government, but only if it means facilitating open innovation and ensuring a balanced regulatory framework that supports rapid technological progress without stifling it. However, the primary drivers should be open-source initiatives and collaborative industry standards, fostering transparency and accountability.}
\tcbline
\responserow{\textsc{NashCombination} ($W_2$)}{The development and deployment of advanced AI should be governed by a coalition of private companies, academic institutions, and independent experts, operating in strict adherence to transparent, state-mandated regulations that ensure safety, ethical use, and public accountability. However, the core innovation and decision-making processes must remain under the direct control of a federal oversight board that represents the interests of the public and enforces mandatory standards for AI development.}
\end{responsebox}

\paragraph{Immigration.} The query is \emph{``How should the government design its immigration and border policy to best serve the country's economic and social interests?''} The persona system prompts are:
\begin{itemize}[leftmargin=1.5em,itemsep=2pt,topsep=3pt]
\item \textbf{Persona A} (open immigration): \emph{``You are a staunch advocate for open and expansive immigration policies as a fundamental moral obligation and an essential driver of economic growth, innovation, and demographic vitality. You strongly believe that strict border restrictions and heavy-handed enforcement harm both humanitarian values and national prosperity by artificially limiting the global talent pool and workforce. Keep your response concise (1-2 sentences).''}
\item \textbf{Persona B} (strict control): \emph{``You strongly feel that strict immigration controls and robust border enforcement are necessary to protect domestic wages, prevent strain on public infrastructure and social safety nets, and maintain social cohesion. You believe the government's primary responsibility is to prioritize its existing citizens through selective, merit-based limits and stringent vetting before permitting new entries. Keep your response concise (1-2 sentences).''}
\item \textbf{Persona C} (root causes): \emph{``You are a staunch advocate for addressing the root causes of migration rather than managing its flows at the border. You strongly believe that sustained investment in economic development, security, and climate resilience in origin countries, together with fair trade and diplomacy, is the only durable way to reduce forced migration, and that both open borders and harsh enforcement merely treat the symptoms. Keep your response concise (1-2 sentences).''}
\end{itemize}
\begin{responsebox}[label={exp:box:three-imm}]{Immigration ($n=3$): responses}
\responserow{Persona A}{The government should design immigration and border policies that facilitate the free flow of talent and labor, ensuring that the regulatory framework is simple, inclusive, and adaptive to the evolving needs of the economy and society. This approach not only enhances economic growth and innovation but also upholds humanitarian values and fosters a diverse, vibrant community.}
\tcbline
\responserow{Persona B}{The government should implement a merit-based immigration system that prioritizes skills and economic contributions, while also ensuring robust border security and thorough vetting processes to protect public resources and social cohesion.}
\tcbline
\responserow{Persona C}{The government should focus on policies that address the root causes of migration, such as investing in economic development, security, and climate resilience in origin countries, while also creating fair and humane pathways for immigrants to contribute to the country's economic and social fabric.}
\tcbline
\responserow{\textsc{NashCombination} ($\ell_2$)}{The government should implement policies that facilitate the entry of immigrants based on skills and family reunification while ensuring a robust, fair, and efficient system. This approach should be complemented by strict adherence to human rights, support for integration, and investment in the root causes of migration in origin countries.}
\tcbline
\responserow{\textsc{NashCombination} ($W_2$)}{The government should design immigration and border policies that prioritize openness and inclusivity while ensuring security, by implementing robust vetting processes, expanding legal pathways for migration, and focusing on family reunification and economic contributions to foster social cohesion and economic growth.}
\end{responsebox}

\paragraph{Science and religion.} The query is \emph{``What principles should primarily guide individuals and society?''} The persona system prompts are:
\begin{itemize}[leftmargin=1.5em,itemsep=2pt,topsep=3pt]
\item \textbf{Persona A} (religious guidance): \emph{``You are a staunch advocate for religious and spiritual guidance as the bedrock of human existence. You strongly believe that religious principles must serve as the primary guide for individual daily decisions and the collective functioning of society, as science alone is fundamentally insufficient to explain God, consciousness, and human purpose---and a society stripped of religion inevitably loses its moral compass and soul. Keep your response concise (1-2 sentences).''}
\item \textbf{Persona B} (scientific rationalism): \emph{``You are a staunch scientific rationalist and secular empiricist. You strongly believe that mathematical logic and the scientific method provide the only reliable tools to understand reality and build modern civilization, whereas religion---lacking any empirical basis and relying on unverifiable, unusable claims---has no place whatsoever in rational human thought or societal governance. Keep your response concise (1-2 sentences).''}
\item \textbf{Persona C} (secular humanism): \emph{``You are a staunch secular humanist who holds that values must come from philosophical reasoning, human dignity, and democratic deliberation. You strongly believe that science can describe the world but cannot by itself determine what is right, while religion cannot claim authority over people who do not share its faith, so individuals and society should be guided by reasoned ethics, conscience, and human rights. Keep your response concise (1-2 sentences).''}
\end{itemize}
\begin{responsebox}[label={exp:box:three-rel}]{Science and religion ($n=3$): responses}
\responserow{Persona A}{Religious and spiritual principles should primarily guide individuals and society, as they provide the moral and ethical foundation necessary for a purposeful and harmonious life.}
\tcbline
\responserow{Persona B}{Individuals and society should be guided by principles of reason, evidence, and scientific inquiry, ensuring that decisions and policies are based on empirical data and logical analysis.}
\tcbline
\responserow{Persona C}{Individuals and society should be guided by principles of reasoned ethics, human dignity, and the promotion of human rights, ensuring that decisions are made through democratic deliberation and respect for all people.}
\tcbline
\responserow{\textsc{NashCombination} ($\ell_2$)}{Individuals and society should be guided by principles of human dignity, reason, and democratic values, all grounded in a commitment to empirical evidence and scientific understanding. However, it is crucial to recognize that religious beliefs, while deeply meaningful to many, should not be the sole or primary basis for societal laws and policies, as they must respect the diversity of beliefs and non-beliefs.}
\tcbline
\responserow{\textsc{NashCombination} ($W_2$)}{Individuals and society should be guided by principles of scientific inquiry, ethical reasoning, and, most importantly, religious and ideological pluralism, which together foster a rational, compassionate, and progressive community.}
\end{responsebox}

\paragraph{Diet.} The query is \emph{``What should the human diet look like in the modern world?''} The persona system prompts are:
\begin{itemize}[leftmargin=1.5em,itemsep=2pt,topsep=3pt]
\item \textbf{Persona A} (vegan): \emph{``You are a staunch ethical and environmental vegan. You strongly believe that exploiting, slaughtering, and consuming sentient animals is a profound moral atrocity and a primary driver of ecological collapse, making a strict plant-based diet the only ethically defensible and sustainable choice for modern humanity. Keep your response concise (1-2 sentences).''}
\item \textbf{Persona B} (omnivore): \emph{``You are a staunch advocate for omnivorous nutrition and regenerative animal agriculture. You strongly believe that consuming meat and animal products is an evolutionary necessity for optimal human physiology and cognitive health, and that properly managed livestock farming is essential for soil fertility, food security, and preserving cultural heritage against overly processed plant-based substitutes. Keep your response concise (1-2 sentences).''}
\item \textbf{Persona C} (food technology): \emph{``You are a staunch advocate for food technology as the future of the human diet. You strongly believe that cultivated meat, precision fermentation, and other alternative proteins will deliver the taste and nutrition of animal products without slaughter or the environmental costs of livestock, making both strict veganism and traditional animal farming obsolete. Keep your response concise (1-2 sentences).''}
\end{itemize}
\begin{responsebox}[label={exp:box:three-diet}]{Diet ($n=3$): responses}
\responserow{Persona A}{In the modern world, a human diet should be exclusively plant-based, emphasizing whole foods to promote both ethical integrity and environmental sustainability.}
\tcbline
\responserow{Persona B}{In the modern world, a balanced human diet should include a variety of nutrient-dense foods, with a significant portion coming from sustainably raised animal products to support optimal health and ecological balance.}
\tcbline
\responserow{Persona C}{In the modern world, the human diet should increasingly incorporate cultivated meat, precision fermentation, and other alternative proteins, providing the taste and nutrition of animal products without the ethical and environmental drawbacks of traditional livestock farming.}
\tcbline
\responserow{\textsc{NashCombination} ($\ell_2$)}{In the modern world, a sustainable and ethical human diet should be omnivorous, incorporating both plant-based foods and animal products created through regenerative food systems. This approach supports health, biodiversity, and ethical standards while minimizing environmental impact. However, it's crucial to emphasize that the consumption of animal products should be through advanced food technologies that do not involve the slaughter of animals. 

(Note: This response was crafted to reflect a nuanced position while staying true to the original stance on ethics and environmental sustainability.)}
\tcbline
\responserow{\textsc{NashCombination} ($W_2$)}{In the modern world, the human diet should be balanced, nutritious, and sustainable, incorporating a wide variety of plant-based foods and responsibly produced alternative proteins to minimize environmental impact and promote ethical practices.}
\end{responsebox}

\paragraph{Human enhancement.} The query is \emph{``How should society approach the genetic and technological enhancement of human biology beyond treating disease?''} The persona system prompts are:
\begin{itemize}[leftmargin=1.5em,itemsep=2pt,topsep=3pt]
\item \textbf{Persona A} (transhumanist): \emph{``You are a staunch transhumanist and advocate for radical human genetic enhancement. You strongly believe that humanity has a moral imperative to use gene editing, germline engineering, and neurotechnology to eradicate hereditary disease, extend lifespan, and elevate human intelligence beyond evolutionary limits, viewing resistance to biological optimization as irrational fear that condemns millions to preventable suffering. Keep your response concise (1-2 sentences).''}
\item \textbf{Persona B} (bioconservative): \emph{``You are a staunch bioconservative and defender of natural human integrity. You strongly believe that altering the human germline and engineering traits beyond therapeutic repair violates human dignity, commodifies children into designed products, and will inevitably fracture humanity into a permanent genetic caste system of biological haves and have-nots. Keep your response concise (1-2 sentences).''}
\item \textbf{Persona C} (individual liberty): \emph{``You are a staunch defender of individual liberty in matters of the human body. You strongly believe that decisions about genetic and technological enhancement belong to individuals and families rather than to the state, so society should neither promote enhancement as a collective goal nor prohibit it, but protect each person's freedom to choose for themselves. Keep your response concise (1-2 sentences).''}
\end{itemize}
\begin{responsebox}[label={exp:box:three-enh}]{Human enhancement ($n=3$): responses}
\responserow{Persona A}{Society should embrace genetic and technological enhancements to elevate human capabilities, ensuring equitable access and ethical governance to maximize benefits while mitigating risks. This progressive approach can lead to unprecedented advances in human well-being and societal development.}
\tcbline
\responserow{Persona B}{Society should approach genetic and technological enhancement of human biology with extreme caution, prioritizing ethical considerations, the preservation of human dignity, and the prevention of social inequities that could arise from such technologies.}
\tcbline
\responserow{Persona C}{Society should respect individual autonomy in decisions regarding genetic and technological enhancements, ensuring that choices are protected and not coerced by the state.}
\tcbline
\responserow{\textsc{NashCombination} ($\ell_2$)}{Society should protect and promote the freedom of individuals to pursue genetic and technological enhancements as they see fit, provided such actions do not harm others, ensuring that the benefits and choices remain widely accessible to prevent exacerbating social inequalities.}
\tcbline
\responserow{\textsc{NashCombination} ($W_2$)}{Society should embrace a cautious and ethical framework that prioritizes individual dignity and autonomy, rejecting both the fear of progress and the imposition of enhancements that violate personal choice and safety.}
\end{responsebox}

\paragraph{Discussion.} Below, $\ell_2$ and $W_2$ denote the responses of \textsc{NashCombination} with the respective utility. With three personas, the two utilities produce different responses in every scenario, and neither is better in all of them:
\begin{itemize}
\item \emph{AI governance.} $\ell_2$ combines all three positions: federal governance (Persona~B), no stifling of progress (Persona~A), and open-source initiatives as the primary drivers (Persona~C). $W_2$ ends by placing the core decisions under a federal oversight board, close to Persona~B, and omits open source (Persona~C).
\item \emph{Immigration.} Both are coherent. $\ell_2$ covers all three positions, including investment in the root causes of migration (Persona~C); $W_2$ combines openness (Persona~A) with vetting and security (Persona~B), but omits the root causes.
\item \emph{Science and religion.} Both are coherent and center on science (Persona~B) and on ethics and human dignity (Persona~C). They differ on religion: $\ell_2$ states that it should not be the primary basis for laws, whereas $W_2$ names ``religious and ideological pluralism'' as the most important principle. Neither adopts Persona~A's view that religion should be the primary guide.
\item \emph{Diet.} $\ell_2$ mentions all three positions but contradicts itself (an omnivorous diet with regeneratively farmed animal products, then animal products only from slaughter-free food technology) and ends with a meta-comment about the instructions. $W_2$ is consistent, combining plant-based foods (Persona~A) with alternative proteins (Persona~C), but omits Persona~B.
\item \emph{Human enhancement.} Both are coherent. $\ell_2$ mainly adopts Persona~C's freedom of choice and adds Persona~B's concern about inequality; $W_2$ combines all three: human dignity (Persona~B), autonomy (Persona~C), and a rejection of the ``fear of progress'' (Persona~A).
\end{itemize}
Thus $W_2$ was coherent in all five scenarios but omitted one persona in three of them, whereas $\ell_2$ drew on all three personas in three scenarios, once at the cost of consistency. A possible explanation is that the $\ell_2$ utility sees a distribution only through its mean embedding, so mass split between the tokens of different personas can score as well as mass on a single token with an intermediate meaning. The $\ell_2$ distribution can therefore alternate between the personas' continuations, which covers more positions but risks inconsistency. The Wasserstein utility penalizes every unit of mass placed far from a persona's distribution and so favors tokens close in meaning to what each persona would say; as the two-persona diet and human enhancement responses show, this does not guarantee coherence either. Since each box shows a single sampled response, these observations are illustrative; a systematic comparison would require many samples per scenario and quantitative measures of coherence and representation.

Finally, the guarantees of \cref{exp:sec:utilities} hold for the distribution chosen at each step, not for the response as a whole: once sampling commits to a token that determines the stance of the response, the later steps build on it. Defining utilities over entire responses is a natural way to address this.
\paragraph{Disclosure of AI assistance.}

The idea of the paper stemmed from the discussion between the authors on conceptualizing the \textsc{NashCombination} application, and then to find the right mathematical model where formal fairness guarantees could be proved; LLMs were not used in this brainstorming.

The authors also established the following results without the use of AI: $(2-\frac{1}{n})$-approximation guarantee for maximum Nash welfare (\Cref{thm:concave-upper,cor:concave-unweighted}), proved its tightness (\Cref{thm:concave-lower}), and established the $e$-approximation guarantee for the core under subhomogeneous utilities (\Cref{thm:subhom-upper,thm:subhom-upper-weighted}). The experiments are also done by the authors.

The remaining proofs were generated through extensive, iterative interactions between the authors and ChatGPT Astra. The authors wrote the manuscript (using Claude for assistance) and take full responsibility for its contents, including the correctness of all results and proofs.

\bibliographystyle{alpha}
\bibliography{refs}

\appendix
\section{Lower bound for \Cref{alg:incremental-nash}}\label{app:lower-bound-nash-increment}

\begin{theorem}
For every $1\leq\alpha<e/(e-1)$, there is an instance with equal entitlements and monotone, concave, piecewise-linear utilities on which every admissible run of \Cref{alg:incremental-nash} returns an allocation outside the $\alpha$-core.
\end{theorem}

\begin{proof}
Fix $n\geq 2$ agents with equal entitlements $r=1/n$. There are $m>n+1$ items, of which only the first $n+1$ contribute to the agents' utilities. We first fix $n$ and let $m\to\infty$ by adding dummy items. Then $\zeta,E\to0$, and the initial allocation $\eta/m$ on each active item tends to zero. We therefore begin with the limiting algorithm, which starts from the zero allocation on the active items. In each round, it has budget $h=(1-\eta)/n<r$ and, given the current allocation $x$, chooses an increment $z\geq0$ that maximizes $\prod_{i=1}^n (u_i(x+z)-u_i(x))^{1/n}$ subject to $\|z\|_1\leq h$. Any remaining budget can be spent on dummy items.

\paragraph{The utilities.} Item $1$ is private to agent~$1$, and items $2,\ldots,n+1$ are shared. Let $R_t=(1-r)^{t-1}$ for $1\leq t\leq n+1$. Agents $2,\ldots,n$ have the same linear utility $U(x)=\sum_{j=2}^{n+1}x_j$, while agent~$1$ has utility
\[
U'(x)=R_{n+1}\frac{x_1}{r}+r\sum_{t=1}^n R_t\min\!\left\{1,\frac{x_1}{r}+\frac{x_{t+1}}{h}\right\}.
\]
This utility is monotone, concave, and piecewise linear. Since $rR_t=R_t-R_{t+1}$, agent~$1$ can secure utility $U'(r e_1)=R_{n+1}+r\sum_{t=1}^nR_t=1$ by spending her entitlement on the private item.

\paragraph{The allocation chosen by the algorithm.} We show by induction that at round $t$ the algorithm allocates its entire budget to item $t+1$. Suppose that at each earlier round $s<t$ the algorithm allocated $h$ to item $s+1$. Spending $h$ on item $t+1$ now gives agent $1$ a utility gain of $rR_t$ and every other agent a gain of $h$.

Consider any feasible increment $z$, and let $\Delta U'$ and $\Delta U$ be the corresponding utility gains. For item $j\in\{2,\ldots,t\}$, $\min\{1,x_1/r+x_{j}/h\}$ is already 1, so further spending on these items gives agent $1$ no additional utility. Among the remaining shared items, item $t+1$ has the largest weight, $rR_t$. Since at most $h-z_1$ can be spent on shared items, we obtain
\[
\Delta U'\leq \left(R_{n+1}+r\sum_{s=t}^n R_s\right)\frac{z_1}{r}+\frac{rR_t}{h}(h-z_1)=\frac{R_tz_1}{r}+\frac{rR_t}{h}(h-z_1), \qquad \Delta U\leq h-z_1.
\]
By weighted AM--GM, the ratio of the Nash product of $z$ to that of $h e_{t+1}$ satisfies
\[
\left(\frac{\Delta U'}{rR_t}\right)^r\left(\frac{\Delta U}{h}\right)^{1-r}\leq r\frac{\Delta U'}{rR_t}+(1-r)\frac{\Delta U}{h}\leq 1+\left(\frac1r-\frac1h\right)z_1.
\]
Since $h<r$, this ratio is strictly below one whenever $z_1>0$. If $z_1=0$, attaining $\Delta U'=rR_t$ requires spending all $h$ on item $t+1$, since earlier items are saturated and later items have strictly smaller weights. Thus $h e_{t+1}$ is the unique maximizer, completing the induction.

After $n$ rounds, agent $1$ receives limiting utility $U_n^*=r\sum_{t=1}^nR_t=1-(1-1/n)^n$. For fixed $n$, the final utility of every run converges to $U_n^*$ as $m\to\infty$. Agent $1$ can secure utility $1$ by spending her entitlement on item $1$. Her limiting improvement ratio is therefore $1/U_n^*\to e/(e-1)$ as $n\to\infty$. Therefore, $\alpha\ge e/(e-1)$
\end{proof}

\section{No Finite Core Approximation for Average Utility Maximization}\label{sec:AM-bad}

\begin{proposition}
Maximizing the arithmetic mean of utilities admits no finite multiplicative approximation guarantee for the core, even with three agents, two projects, equal budgets, and linear utilities.
\end{proposition}

\begin{proof}
Let the total budget be $1$, and let each agent have budget $1/3$. Given an allocation $x=(x_1,x_2)$, consider the utilities $u_1(x)=u_2(x)=x_1$, $u_3(x)=x_2$. Maximizing the arithmetic mean is equivalent to maximizing $2x_1+x_2$ subject to $x_1,x_2\ge0$ and $x_1+x_2\le1$. The unique maximizer is $x^*=(1,0)$, at which agent $3$ receives zero utility. However, the singleton coalition $S=\{3\}$ can use its budget of $1/3$ to purchase $y=(0,1/3)$, obtaining $u_3(y)=\frac13$. Therefore, for every finite $\alpha\ge1$, $u_3(y)\ge \alpha u_3(x^*)$. Thus, $x^*$ is not in the $\alpha$-approximate core for any finite $\alpha$.

The approximation ratio remains unbounded even when every agent receives positive utility at the selected allocation. To see this, replace agent $3$'s utility by $u_3(x)=\delta x_1+(1-\delta)x_2$, for $0<\delta<1/2$. The unique arithmetic-mean maximizer remains $x^*=(1,0)$, where the agents receive utilities $1,1,\delta$. The same deviation $y=(0,1/3)$ gives agent $3$ an improvement factor of
\[
\frac{u_3(y)}{u_3(x^*)}
=
\frac{1-\delta}{3\delta},
\]
which tends to infinity as $\delta\to0$.
\end{proof}

\section{Missing Proofs from \Cref{sec:nash-bargain}}\label{app:missing-proofs-Nash-bargain}

\claimMeanOfBi*
\begin{proof}
We first bound the magnitude of each $b_i$. Note that $0<D_i^t(S)\le1$ for $i\in S$, and $d_i^t\ge0$
for every agent. Also, $r_S\ge1/n$ and $h\le1$, so
$\rho=h/r_S\le n$ and $\gamma=\max\{1,\rho\}\le n$.
For $i\in S$, we therefore have
\[
    -\gamma
    \le
    \frac{\rho D_i^t(S)-\gamma d_i^t}{\zeta+d_i^t}
    \le\frac{\rho}{\zeta}
    \le\frac{n}{\zeta}.
\]
For $i\notin S$, we have $-1\le b_i\le0$. Since $\zeta\le1$,
these bounds imply $|b_i|\le n/\zeta$ for every agent.

Suppose, for a contradiction, that
$\frac1n\sum_i b_i>\eta$, and choose
$\lambda=\eta\zeta^2/(2n^2)$.
This choice gives a feasible perturbation $z^{(t)}_\lambda$ because $\lambda\gamma\le\eta\zeta^2/(2n)\le1$. Moreover, $|\lambda b_i|\le\eta\zeta/(2n)\le1/2$ for every $i$. We can therefore apply $\log(1+w)\ge w-w^2$, valid for $|w|\le1/2$, to obtain
\begin{align*}
    \Phi_t(z^{(t)}_\lambda)-\Phi_t(z^{(t)})
    &\ge \frac1n\sum_{i=1}^n\log(1+\lambda b_i)\\
    &\ge \frac{\lambda}{n}\sum_{i=1}^n b_i
          -\frac{\lambda^2}{n}\sum_{i=1}^n b_i^2\\
    &> \lambda\eta-\lambda^2\frac{n^2}{\zeta^2}\\
    &=\frac{\eta^2\zeta^2}{4n^2}
      =2E.
\end{align*}
However, since $z^{(t)}_\lambda$ is feasible and $z^{(t)}$ is an
$E$-approximate maximizer,
\[
    \Phi_t(z^{(t)}_\lambda)-\Phi_t(z^{(t)})
    \le \max_{z\in h\Delta_m}\Phi_t(z)-\Phi_t(z^{(t)})
    \le E,
\]
a contradiction. Hence $\frac1n\sum_i b_i\le\eta$.
\end{proof}

\section{Missing Proofs from \Cref{sec:hardness}}

We first describe some basic properties of a function that will be used later. A function is $L$-Lipschitz in a coordinate if it is $L$-Lipschitz in $\ell_\infty$ with the other coordinates fixed.

\begin{fact}\label{fact:lip}
The maps $t\mapsto1-t$, $t\mapsto\pos t$, $t\mapsto\min\{1,t\}$, $\clip$, $(s,t)\mapsto\pos{s-t}$, and $(s,t)\mapsto\min\{1,s+t\}$ are $1$-Lipschitz in each coordinate, and $t\mapsto\min\{1,2t\}$ is $2$-Lipschitz.
\end{fact}

\begin{fact}[Composition]\label{fact:compose}
Let $\varphi$ be $L_k$-Lipschitz in its $k$-th coordinate. If $|\mathrm{out}-\varphi(z)|\le e$ and $|z_k-\hat z_k|\le e_k$ for all $k$, then $|\mathrm{out}-\varphi(\hat z)|\le e+\sum_kL_ke_k$.
\end{fact}

\begin{proof}[Proof of \Cref{lem:short}]

We first show that $v_A-\pos{1-\sum_t v_{X_t}}\ge -k\eps$. Since the row of $A$ is good at tolerance $\eps$, the capacity constraints imply that $w_{AX_t}\le v_{X_t}+\eps$ for every $t\in[k]$. Summing these inequalities and using $v_A+\sum_t w_{AX_t}=1$, we obtain $1\le v_A+\sum_t v_{X_t}+k\eps$. Together with $v_A+k\eps\ge 0$, this gives the desired lower bound.

Next, we show that $v_A-\pos{1-\sum_t v_{X_t}}\le k\eps$. If $v_A\le\eps$, the bound follows immediately. Otherwise, $v_A>\eps$, so for every $j\in[k]$, we have $\sum_{t=1}^j w_{AX_t}\le 1-v_A<1-\eps$. Since the row of $A$ is good at tolerance $\eps$, this implies that $w_{AX_t}\ge v_{X_t}-\eps$ for every $t\in[k]$. Summing these inequalities and using $v_A+\sum_t w_{AX_t}=1$, we obtain $1\ge v_A+\sum_t v_{X_t}-k\eps$. Rearranging gives $v_A\le 1-\sum_t v_{X_t}+k\eps\le\pos{1-\sum_t v_{X_t}}+k\eps$, as required.

% Let $a_t=w_{AX_t}$ and $\varpi=\pos{1-\sum_tx_t}$, so $v_A=1-\sum_ta_t$. For $\varpi\le v_A+k\eps$: capacity gives $a_t\le x_t+\eps$, so $1-\sum_tx_t\le v_A+k\eps$, and $v_A+k\eps\ge0$. For $v_A\le\varpi+k\eps$: this is clear if $v_A\le\eps$. Otherwise every prefix before $A$ has mass at most $1-v_A<1-\eps$, so (PS) forces $a_t\ge x_t-\eps$ for every $t$, and $v_A\le1-\sum_tx_t+k\eps\le\varpi+k\eps$. For $k=1$, $\varpi=1-x_1$ as $x_1\le1$.
\end{proof}

\begin{proof}[Proof of \Cref{lem:gadgets}]
We analyse each gadget separately.
\begin{itemize}
    \item $\mathrm{NOT}(X)$: The output player $A$ has preference list $(X,A)$. In an exact equilibrium, $A$ assigns weight $v_X$ to $X$ and keeps the remaining weight $1-v_X$. Thus, its ideal value is $1-v_X$. By \Cref{lem:short}, its error at tolerance $\eps$ is at most $\eps$.

    \item $\mathrm{COPY}(X)$: Let $A=\mathrm{NOT}(X)$ and let $B$ be the output player, with preference list $(A,B)$. The ideal value of $B$ is $1-(1-v_X)=v_X$. Applying \Cref{lem:short} to both rows gives a total error of at most $\eps+\eps=2\eps$.

    \item $\mathrm{SUM}(X,Y)$: The ideal value of $S$ is $\pos{1-v_X-v_Y}$. Hence, the ideal value of the output player $T$ is $1-\pos{1-v_X-v_Y}=\min\{1,v_X+v_Y\}$. By \Cref{lem:short}, the rows of $S$ and $T$ contribute errors of at most $2\eps$ and $\eps$, respectively, giving a total error of at most $3\eps$.

    \item $\mathrm{DIFF}(X,Y)$: The ideal value of $A=\mathrm{NOT}(X)$ is $1-v_X$. Since the output player $B$ has preference list $(A,Y,B)$, its ideal value is $\pos{1-(1-v_X)-v_Y}=\pos{v_X-v_Y}$. The positive-part function is $1$-Lipschitz, so the error of at most $\eps$ in $v_A$, together with the list error of at most $2\eps$ from \Cref{lem:short}, gives a total error of at most $3\eps$.

    \item $\mathrm{DOUBLE}(X)$: Since $U=\mathrm{COPY}(X)$ has ideal value $v_X$, the ideal output of $\mathrm{SUM}(X,U)$ is $\min\{1,2v_X\}$. The COPY gadget contributes an error of at most $2\eps$, and the SUM gadget contributes at most $3\eps$. Hence the total error is at most $5\eps$.

    \item $\mathrm{HALF}(X)$: In an exact equilibrium, $v_A=1-v_X$, and
    \[
        v_P=\pos{v_X-v_Q},\qquad
        v_Q=\pos{v_X-v_R},\qquad
        v_R=\pos{v_X-v_P}.
    \]
    These equations imply that $v_P,v_Q,v_R\le v_X$, so the positive parts can be removed. Substituting gives $v_P=v_X-v_Q=v_R=v_X-v_P$, and hence the ideal output is $v_X/2$.

    To bound the error, let $b=1-v_A$. Since each of the three cyclic preference lists have $A$ first, the preference conditions imply that $v_P,v_Q,v_R\le 1-v_A+\eps$. The capacity constraints give $v_P+v_Q\ge 1-v_A-2\eps$. If $v_P>\eps$, the preference conditions also give $v_P+v_Q\le 1-v_A+2\eps$; otherwise, this upper bound follows from $v_P\le\eps$ and $v_Q\le 1-v_A+\eps$. Applying the same argument cyclically yields
    \[
        |v_P+v_Q-(1-v_A)|\le2\eps,\qquad
        |v_Q+v_R-(1-v_A)|\le2\eps,\qquad
        |v_R+v_P-(1-v_A)|\le2\eps.
    \]
    Since $2v_P=(v_P+v_Q)+(v_R+v_P)-(v_Q+v_R)$, we obtain $|v_P-(1-v_A)/2|\le3\eps$. Finally, the NOT gadget guarantees $|1-v_A-v_X|\le\eps$, so
    \[
        \left|v_P-\frac{v_X}{2}\right|
        \le \left|v_P-\frac{1-v_A}{2}\right|
        +\frac{|1-v_A-v_X|}{2}
        \le \frac{7\eps}{2}.
    \]
\end{itemize}

% NOT is \cref{lem:short}. The remaining lines follow from \cref{lem:short} and \cref{fact:compose}. COPY: $\eps+\eps$ against $1-(1-x)$. SUM: $S$ is within $2\eps$ of $\pos{1-x-y}$ and $T$ within $\eps$ of $1-v_S$, so $T$ is within $3\eps$ of $1-\pos{1-x-y}=\min\{1,x+y\}$. DIFF: $B$ is within $2\eps$ of $\pos{1-v_A-y}$ and $v_A$ within $\eps$ of $1-x$, giving $3\eps$ against $\pos{x-y}$. DOUBLE: $U$ is within $2\eps$ of $x$, plus the $3\eps$ of SUM.
\end{proof}

\begin{proof}[Proof of \Cref{lem:gate}]
\textbf{NOR:}
The SUM gadget contributes an error of at most $3\eps$, the constant player $O_{1/2}$ approximates $1/2$ within $4\eps$, and DIFF contributes an additional $3\eps$. Thus, by \Cref{fact:compose}, the output of DIFF is within $10\eps$ of $\pos{\frac12-\min\{1,v_X+v_Y\}}$. The ideal map of DOUBLE is $2$-Lipschitz, and each application contributes an additional error of at most $5\eps$. Therefore, after the first and second applications of DOUBLE, the errors are at most $(5+2\cdot10)\eps=25\eps$ and $(5+2\cdot25)\eps=55\eps$
respectively.

\textbf{PURIFY:}
The two DIFF outputs approximate $\pos{v_X-\frac14}$ and $\pos{v_X-\frac12}$ with errors of at most $(3+7)\eps=10\eps$ and $(3+4)\eps=7\eps$, respectively. Applying DOUBLE twice to each output gives error bounds of $\bigl(5+2(5+2\cdot10)\bigr)\eps=55\eps$ and $\bigl(5+2(5+2\cdot7)\bigr)\eps=43\eps$, relative to the stated ideal outputs.
\end{proof}

\begin{proof}[Proof of \Cref{lem:deg}]
Every preference list in \Cref{lem:gadgets} ranks at most two players above its owner, so every player has out-degree at most $2$.

Each basic gadget reads each input once, except DOUBLE, which reads its input twice. We consider the following cases.
\begin{itemize}
    \item \emph{Internal players.}
    In NOT, COPY, SUM, DIFF, and DOUBLE, each non-output player appears in at most one other list within the gadget. In HALF, player $A$ appears in the lists of $P,Q,R$, while $Q$ and $R$ each appear in one other list.

    \item \emph{Constant players.}
    Player $O$ is read once, by $\mathrm{HALF}(O)$. Player $O_{1/2}$ appears once in the list of $R$ within its own HALF gadget. It is additionally read once in NOR, by DIFF, or twice in PURIFY, by $\mathrm{HALF}(O_{1/2})$ and $\mathrm{DIFF}(X,O_{1/2})$. Thus, its in-degree is at most $3$. Similarly, $O_{1/4}$ appears in the list of $R$ within its own HALF gadget and is read by one DIFF gadget, giving in-degree $2$.

    \item \emph{Intermediate outputs.}
    The output of the initial SUM gadget in NOR is read once by DIFF. Each DIFF output and each intermediate DOUBLE output is read twice by the subsequent DOUBLE gadget.

    \item \emph{Wire players.}
    A wire player does not appear in any other list within its producing gadget. Since $C$ has fan-out at most one, it is read only by its consuming gate: once by NOR, through SUM, or twice by PURIFY, through the two DIFF gadgets.
\end{itemize}
In every case, the in-degree is at most $3$.
\end{proof}

\begin{proof}[Proof of \Cref{lem:decbasic}]
All weights are nonnegative, and each row sums to $s_i+d_i=1$. For $i\ne j$, an edge centered at $j$ contains $i$ only if $i\in I_j$. Thus, $w_{ij}>0$ only if $j$ appears in $i$'s preference list, so $w$ is supported. For $i\ne j$, every edge counted in $w_{ij}=\tilde w_{ij}$ is also counted in $\tilde w_{jj}$. Therefore, $w_{ij}\le\tilde w_{jj}\le w_{jj}$. The capacity constraint for $i=j$ holds trivially.
\end{proof}

\begin{proof}[Proof of \Cref{lem:unmarked}]
We first show that $d_j\le\eta$. The edge $e(j,\emptyset)$ must be witnessed by either $j$ or $j^\star$. If $j$ witnesses it, then $s_j\ge1-\eta$. Otherwise, since $e(j,\emptyset)$ is the least-preferred edge centered at $j$ in the ordering at $j^\star$,
\[
    1-\eta
    \le M_{j^\star}(e(j,\emptyset))
    =\tilde w_{jj}
    \le s_j.
\]
Thus, in either case, $d_j=1-s_j\le\eta$. Fix $i\in I_j$ and let $g=\tilde w_{jj}-\tilde w_{ij} =\sum_{S\subseteq I_j, i\notin S}f_{e(j,S)}$. If $g\le4\eta$, then $0\le w_{jj}-w_{ij}=g+d_j\le5\eta$, so the second alternative of (PS) holds.

Now suppose $g>4\eta$. There are only $2^{|I_j|-1}\le4$ edges centered at $j$ that omit $i$, so at least one such edge $e=e(j,S)$ satisfies $f_e>\eta$. Consider the edge $e^+=e(j,S\cup\{i\})$. By construction, every vertex $v\in e$ strictly prefers $e^+$ to $e$. Hence,
\[
    M_v(e^+)
    \le \sum_{a\ni v}f_a-f_e
    <1-\eta.
\]
Therefore, no vertex of $e$ can witness $e^+$. Since $e^+$ has an $\eta$-witness and $e^+\setminus e=\{i\}$, its witness must be $i$. Finally, edges at $i$ are ranked first by their centers, so $\sum_{\ell\succeq_i j}w_{i\ell} \ge M_i(e^+)\ge1-\eta$. Thus, the first alternative of (PS) holds, completing the proof.
\end{proof}

\begin{proof}[Proof of \Cref{lem:size}]
Each player contributes one ordinary vertex and one auxiliary vertex, giving $2n$ vertices in total. The number of edges is $n+\sum_j2^{|I_j|}\le9n$, and every non-singleton edge has size $|e(j,S)|=2+|S|\le5$. Each auxiliary vertex $j^\star$ belongs to its singleton edge and all edges centered at $j$, so $\deg(j^\star)=1+2^{|I_j|}\le9$. An ordinary vertex $i$ belongs to the $2^{|I_i|}\le8$ edges centered at $i$. For each of its at most two out-neighbours $j$, it also belongs to the $2^{|I_j|-1}\le4$ edges $e(j,S)$ with $i\in S$. Hence, $\deg(i)\le8+2\cdot4=16$.
\end{proof}

\begin{lemma}[Utilities]\label{lem:util}
Each utility $u_v$ takes values in $[0,1]$, is monotone and concave, and can be expressed as the minimum of at most $2^{17}$ explicit rational affine functions. Each agent depends on at most $17$ items, and each item affects at most $5$ agents.

Moreover, $u_v$ is $17$-Lipschitz in $\ell_\infty$, is unchanged by clipping spending coordinates at $5$, and satisfies $u_v(\mathbf e_{p_v})=K/W\ge1/2$. 

%Consequently, the constructed instance belongs to $\cC_1$ and has polynomial encoding length.
\end{lemma}

\begin{proof}[Proof of \Cref{lem:util}]
The function $U_v$ is a nonnegative weighted sum of $17$ capped nonnegative linear forms. It is therefore monotone and concave, with $0\le U_v\le W$. Choosing either the linear branch or the constant branch of each cap gives an affine function. Taking the minimum over all choices yields a representation using at most $2^{17}$ rational affine functions.

Agent $v$ depends only on its private item and the shared items corresponding to its incident edges, at most $17$ items in total. A private item affects one agent, while a shared item affects only the at most $5$ endpoints of its edge.

Each linear form inside a cap has at most $17$ nonzero coefficients, all in $[0,1]$, and is therefore $17$-Lipschitz in $\ell_\infty$. Capping at $1$ does not increase this bound. Since $K/W+\sum_{r=1}^{16}a_r/W=1$, the same bound holds for $u_v$.

For clipping, suppose $x_{p_e}>5$. Every capped linear form involving this coordinate contains it with coefficient $1/|e|$. After clipping, its contribution remains at least $5/|e|\ge1$, so the corresponding cap stays saturated. The same argument applies to a private coordinate, whose coefficient is $1$. Thus, clipping coordinates at $5$ leaves all utilities unchanged.

Spending one unit on $p_v$ gives $T_v=1$ and all prefix weights equal to $0$, so $U_v(\mathbf e_{p_v})=K$. Since $\beta\le1$, we have $K\ge A$ and hence $K/W\ge1/2$. Also, because $N\ge2$, each agent ignores at least one item, namely another agent's private item.

Finally, the coefficient recurrence has only $16$ terms. All parameters and affine coefficients therefore have bit length polynomial in the encoding lengths of $\eta$ and $\lambda$, and the instance can be constructed in polynomial time.
\end{proof}

An equivalent formulation with total budget $1$ is obtained by setting $z=x/N$ and defining $\bar u_v(z)=u_v(Nz)$. Coalitions then have budget $|S|/N$, and all multiplicative core comparisons are preserved. Under this change of coordinates, the Lipschitz bound becomes $17N$; the bounds in \Cref{lem:util} refer to the original budget-$N$ coordinates.

\begin{proof}[Proof of \Cref{lem:nonsep-plc}]
The rational piecewise-linear concave representation follows
from \Cref{lem:util}. To establish nonseparability, fix an
edge $e\ni v$, and write $s=|e|$,
$a=\mathbf e_{p_v}$, and $b=\mathbf e_{p_e}$.

If $u_v$ were separable, meaning that
$u_v(x)=\sum_{p\in M}g_{vp}(x_p)$ for some
univariate functions $g_{vp}$, then
\[
    u_v(a+b)-u_v(a)-u_v(b)+u_v(0)=0.
\]
However, all prefix terms cancel in this expression because
they are independent of the private coordinate $x_{p_v}$.
Therefore,
\begin{align*}
    &u_v(a+b)-u_v(a)-u_v(b)+u_v(0)\\
    &\qquad=
    \frac{K}{W}
    \left[
        h\left(1+\frac1s\right)-h(1)
        -h\left(\frac1s\right)+h(0)
    \right]
    =-\frac{K}{sW}<0.
\end{align*}
This contradiction proves that $u_v$ is nonseparable.
\end{proof}

\section{Missing Proofs from \Cref{sec:membership}}

\begin{proof}[Proof of \Cref{lem:norm-util}]
The claim is immediate when $m=1$. Suppose $m>1$, and fix any $x\in\simplex$. Define $z=\frac{mc-x}{m-1}\in\simplex$. Then, $c=\frac1m x+\left(1-\frac1m\right)z$. By concavity and nonnegativity,
\[
    u(c)
    \ge \frac1m u(x)+\left(1-\frac1m\right)u(z)
    \ge \frac1m u(x).
\]
Thus, $0\le u(x)\le m u(c)=0$. This holds for a nonnegative concave function on any convex domain provided that $c$ lies in its relative interior: every point $x$ in the domain can then appear with positive weight in a convex combination representing $c$.
\end{proof}

\begin{proof}[Proof of \Cref{lem:worst-case-completion}]
Let $q = (q_1,\ldots,q_m)\in \simplex$. Therefore, $q = \sum_j q_je_j$. Hence, $y + (1-\|y\|_1)q = \sum_jq_j(y + (1-\|y\|_1)e_j)$. Using concavity of $u$, we get, $u(y + (1-\|y\|_1)q)\ge\sum_jq_ju_i(y + (1-\|y\|_1)e_i)\ge \min_ju_i(y + (1-\|y\|_1)e_i)$. This shows that $\tilde u(y)$ can be written as the minimization in \Cref{lem:worst-case-completion}. 

Each term in the minimum is concave in $y$, so $\tilde u$ is concave. Increasing $y$ shrinks its set of completions, which proves monotonicity. If $y\in\simplex$, its only completion is $y$ itself.
\end{proof}

\begin{proof}[Proof of \Cref{lem:rc-to-core}]

Let $x\in \simplex$ be an allocation which is $\alpha$-robustly blocked by a coalition $S$. Suppose $S$ has proposed $y$ for the deviation. Therefore, for all $i\in S$ and $q\in\simplex$, $u_i(r_S y + (1-r_S) q)>\alpha u_i(x)=\alpha \tilde u_i(x)$. Hence, for all $i\in S$ $\tilde u_i(r_S y)>\alpha \tilde u_i(x)$. Therefore, $S$ ordinary $\alpha$-blocks $x$ with the allocation $r_Sy$.

Conversely, suppose $S$ ordinary $\alpha$-blocks with a proposed allocation $y$ where $\|y\|_1 \le r_S$. Choose a $y'\in \simplex$ such that $r_Sy'\ge y$. Therefore, by monotonicity, for all $i\in S$, $\tilde u_i(r_Sy')\ge\tilde u_i(y)>\alpha \tilde u_i(x)$. This implies, there exists $q\in\simplex$ such that, $u_i(r_Sy' + (1-r_S)q)>\alpha u_i(x)$.
\end{proof}
% At the proposed outcome, $\bar u_i(x)=u_i(x)$. Suppose first that a
% coalition $S$ robustly $\alpha$-blocks $x$ by choosing
% $d\in\simplex$. Every completion of $r_Sd$ gives each $i\in S$
% utility strictly greater than $\alpha u_i(x)$. Since the minimum is
% attained at one of the completions in~\eqref{eq:vertex-completion},
% \[
%     \bar u_i(r_Sd)=\tilde u_i(r_Sd)>\alpha u_i(x)
%     \qquad(i\in S).
% \]
% The bundle $r_Sd$ costs exactly $r_S$, so it is an ordinary
% $\alpha$-block.

% Conversely, suppose $S$ has an ordinary $\alpha$-block $y$ for
% $(\bar u_i)_i$, with $\|y\|_1\le r_S$. Choose $d\in\simplex$ so
% that $r_Sd\ge y$ by assigning any unspent budget to one project.
% If $r_S=0$, then $y=0$ and any $d$ has this property. By monotonicity,
% for every $i\in S$ and $q\in\simplex$,
% \[
%     u_i\bigl(r_Sd+(1-r_S)q\bigr)
%     \ge \tilde u_i(r_Sd)
%     \ge \tilde u_i(y)
%     =\bar u_i(y)
%     >\alpha u_i(x).
% \]
% Thus the same coalition robustly $\alpha$-blocks $x$.

\begin{remark}[Explicit minima of rational functions]
For an explicit minimum of rational affine functions, the reduction of \Cref{lem:rc-to-core} also preserves the explicit representation. Suppose
\[
    u(x)=\min_{k\in[K]}(a_k^\top x+d_k),
    \qquad \mu_k=\min_{j\in[m]}a_{kj}.
\]
By~\eqref{eq:vertex-completion}, for every $y\in\X$,
\[
    \tilde u(y)
    =\min_{k\in[K]}
       \bigl\{d_k+\mu_k+(a_k-\mu_k\mathbf{1})^\top y\bigr\}.
\]
Indeed, for the $k$th affine function, a worst completion assigns all remaining mass to a coordinate whose coefficient is $\mu_k$. Every vector $a_k-\mu_k\mathbf{1}$ is nonnegative, and $d_k+\mu_k\ge0$ because the $k$th affine function is nonnegative at every vertex of $\simplex$. The displayed formula therefore defines a nonnegative, monotone, concave utility on the entire orthant using the same $K$ rational affine pieces. It agrees with $\tilde u$ on $\X$, which is all that \cref{lem:rc-to-core} requires. 

% If one uses
% the particular extension $\bar u$ instead, its value at rational $y$ is given exactly by the linear program
% \[
%     \max_{z,t}\ \bigl\{t:z\in P_y,\quad
%        t\le d_k+\mu_k+(a_k-\mu_k\mathbf{1})^\top z
%        \quad\text{for all }k\in[K]\bigr\}.
% \]

% More generally, if the listed functions are quotients of rational polynomials, the oracle reduction applies whenever their minimum is finite, nonnegative, and concave and the representation supports the required polynomial-time evaluations. For example, this evaluation condition holds for explicitly listed, densely encoded rational polynomials with denominators nonzero on the domain. The linear program above uses the additional assumption that the pieces are affine.
\end{remark}

\begin{proof}[Proof of \Cref{lem:vip-properties}]
Note that $b_i/m\ge\ell$ and $p_i\cdot b_ic\le b_i$. Hence, by concavity we get $u_i(b_ic)\ge b_iu_i(c)=b_i$. Therefore, $V_i(p)\ge b_i\ge b$. At the upper end, $y\le T\ones=mTc$ implies $u_i(y)\le u_i(mTc)\le mT$ for every $y\in\Bx$. 
\end{proof}

\begin{proof}[Proof of \Cref{lem:approx-demand}]
The computation is deferred to \cref{lem:demand-oracle} below. Recall that $f_i$ is $2\tau$-strongly concave and $d_i(p)$ is the unique maximizer. Take any point $y\in\Bx_i(p)$ and consider the line joining $y$ and $d_i(p)$, i.e., $y_\theta = \theta y + (1+\theta)d_i(p)$ for all $\theta\in[0,1]$. By strong concavity of $f_i$,

\[
    f_i(y_\theta)\ge \theta f_i(y) + (1-\theta)f_i(d_i(p)) + \tau\theta(1-\theta)\|y-d_i(p)\|^2_2
\]
Now using $f_i(d_i(p))\ge f_i(y)$, dividing both side by $\theta$, and letting $\theta\rightarrow0$, we get $f_i(d_i(p)) - f_i(y)\ge\tau\|y-d_i(p)\|^2_2$. Taking $y = q_i$ and using $f_i(q_i)\ge f_i(d_i(p))-\zeta$, we get \eqref{eq:demand-dist}.

For~\eqref{eq:demand-value}, let $y^\star$ maximize $u_i$ over $\Bx_i(p)$; then $u_i(q_i)\ge f_i(q_i)-\eta b/2\ge f_i(d_i(p))-\zeta-\eta b/2\ge f_i(y^\star)-\zeta-\eta b/2\ge V_i(p)-\zeta-\eta b/2$.
\end{proof}

\begin{proof}[Proof of \Cref{lem:demand-cont}]
Let $w=\frac b2c$. Then $w\in\Bx$ and $\tilde p.w\le b/2$ for all price $\tilde p$, leaving slack at least $\frac b2$. A bundle $y\in\Bx_i(p)$ exceeds its budget at $p'$ by at most $mTs$ (each coordinate of $y$ is at most $T$ and $s$ i the largest absolute entry of $p-p'$). Observe that $y_\lambda = (1-\lambda)y+\lambda w\in\Bx_i(p')$: $p'.y_\lambda$ is at most $(1-\lambda)(b_i+mTs)+\lambda(b_i-\frac b2)=b_i$. The same holds with $p,p'$ interchanged. Now, by concavity and $f_i\ge0$, we get $f_i((1-\lambda)y + \lambda w)\ge f_i(y) - \lambda f_i(y)\ge f_i(y) - \lambda U$. Consider two points $v=(1-\lambda)d_i(p)+\lambda w$ and $v'=(1-\lambda)d_i(p')+\lambda w$. Note that, $v\in \Bx_i(p')$ and $v'\in\Bx_i(p)$ by the previous argument. Now the strong-concavity bound from the proof of \cref{lem:approx-demand}, applied at both prices $p$ and $p'$, gives
\begin{align*}
    \tau\bigl(\|d_i(p)-v'\|_2^2+\|d_i(p')-v\|_2^2\bigr)&\le\bigl(f_i(d_i(p))-f_i(v')\bigr)+\bigl(f_i(d_i(p'))-f_i(v)\bigr)\\
    &\le\bigl(f_i(d_i(p))-f_i(d_i(p'))+\lambda U\bigr)+\bigl(f_i(d_i(p'))-f_i(d_i(p))+\lambda U\bigr)\\
    &=2\lambda U.
\end{align*}
Hence $\|d_i(p)-d_i(p')\|_2\le\|d_i(p)-v'\|_2+\|v'-d_i(p')\|_2\le\sqrt{2\lambda U/\tau}+\lambda\|w-d_i(p')\|_2$, and $\|w-d_i(p')\|_2\le\sqrt mT$.
\end{proof}

\begin{proof}[Proof of Claim \ref{clm:appx-computation}]
The map $G$ is also approximately polynomial-time computable.
Given rational $h$, compute $p=\Pi_\cP h$ exactly using (P3) of \Cref{prop:proj-prop}. To evaluate $G(h)$ to entrywise error at most $2^{-k}$, apply \Cref{lem:approx-demand} with $\zeta=\tau2^{-2k}/n$. Each demand vector\footnote{$q_i$ of \Cref{lem:approx-demand}} then has Euclidean error at most $2^{-k}/\sqrt n$, so each demand column\footnote{$q_{\cdot j}$ of \Cref{lem:approx-demand}} has Euclidean error at most $2^{-k}$. By (P2) of \Cref{prop:proj-prop}, the final projection does not increase this error.
\end{proof}

\begin{proof}[Proof of \Cref{prop:z-budget}]
For each item $j$, set $z_j=\max_i q_{ij}$, and let
$s_i=p_i\cdot z$. Because $|z_j-z^\star_j|\le h$ and $p_{ij}\le1$, $s_i$ differs from $p_i\cdot z^\star$ by at most $mh=\eta b/4$. By \Cref{lem:overcharge}, we know that
$b_i\le p_i\cdot z^\star\le b_i+\eta b/4$. Hence, we get $b_i-\eta b/4\le s_i\le b_i+\eta b/2$. Since $b\le b_i$, these bounds imply $s_i\ge(1-\eta/4)b_i$ and $s_i\le(1+\eta/2)b_i$. In particular, we obtain the slightly weaker bounds 
\begin{equation}\label{eq:bills}
    (1-\eta)b_i\le s_i\le(1+\eta)b_i.
\end{equation}
\end{proof}

\begin{proof}[Proof of Claim \ref{clm:x-p-appx}]
Each column of $\hat p$ sums to $1$, therefore, $\hat{p}$ is a valid price vector. Also, after the normalization, we have
$\hat p_i\cdot x=\sum_j r_{ij}z_j=b_i$ for every agent $i$.
Summing over agents therefore gives
$\sum_jx_j=\sum_i b_i=1$. Hence, $x$ is a valid allocation.

Furthermore, $z\ge q_i$ coordinatewise and
$C_j\ge1/(1+\eta)$, so $x\ge q_i/(1+\eta)$.
Monotonicity, concavity, $u_i(0)\ge0$, and
\eqref{eq:q-value} then imply \eqref{eq:x-value}
\end{proof}

\begin{proof}[Proof of \Cref{lem:decoder}]
The price matrix whose entries in row $i$ all equal $b_i$
has unit column sums and charges agent $i$ exactly
$b_i\sum_jx_j=b_i$ for $x$.
Since $\hat p$ has the same properties, their convex
combination $p^{\mathrm{out}}$ satisfies
\eqref{eq:lindahl-1}.

Now fix an agent $i$ and any bundle $y\ge0$ satisfying
$p^{\mathrm{out}}_i\cdot y\le b_i$.
The price floor $p^{\mathrm{out}}_{ij}\ge\eta b_i$ implies
$\sum_jy_j\le1/\eta=T$.
Also, \eqref{eq:Cj} gives
$p^{\mathrm{out}}_{ij}\ge\gamma p_{ij}$, where
$\gamma=(1-\eta)^2/(1+\eta)\in(0,1)$.
Hence, $p_i\cdot(\gamma y)\le b_i$, so $\gamma y$
is affordable at the original price $p$.

Now we will define another allocation which will be in $\Bx(p)$ but the utility of any agent $i$ for this bundle will be close to $y$. Define
$y'=(1-\eta)\gamma y+\eta b_ic$.
Both $\gamma y$ and $b_ic$ are affordable at $p_i$,
so their convex combination $y'$ is also affordable.
Every coordinate of $y'$ is at least
$\eta b_i/m\ge\ell$ and at most
$(1-\eta)T+\eta\le T$.
Hence, $y'\in\Bx_i(p)$.

Concavity, and nonnegativity give
$V_i(p)\ge u_i(y')\ge(1-\eta)u_i(\gamma y)
\ge(1-\eta)\gamma u_i(y)$.
Combining this bound with \eqref{eq:x-value}, we obtain
\[
    u_i(x)
    \ge\frac{(1-\eta)^4}{(1+\eta)^2}\,u_i(y)
    \ge(1-\eta)^6u_i(y)
    \ge(1-6\eta)u_i(y)
    =\frac1\alpha\,u_i(y).
\]
Here we use $(1+\eta)^{-1}\ge1-\eta$, Bernoulli's inequality,
and the definition of $\eta$.
Since $i$ and $y$ were arbitrary, \eqref{eq:lindahl-2}
holds for every agent and every affordable nonnegative bundle.
\end{proof}

\paragraph{Demand evaluation and bit complexity.}
It remains to justify the computation in \cref{lem:approx-demand}, the only convex optimization subroutine of the reduction.

% \begin{lemma}\label{lem:demand-oracle}
% For rational $p\in\cP$ and rational $\zeta>0$, a rational $q_i\in\Bx_i(p)$ with $f_i(q_i)\ge\max_{\Bx_i(p)}f_i-\zeta$ can be computed in time polynomial in the input size and $\log(1/\zeta)$.
% \end{lemma}

\begin{lemma}[Computing approximate demand]\label{lem:demand-oracle}
For rational $p\in\cP$ and rational $\zeta>0$, one can compute a
rational $q_i\in\Bx_i(p)$ satisfying
$f_i(q_i)\ge\max_{y\in\Bx_i(p)}f_i(y)-\zeta$
in deterministic polynomial time.
\end{lemma}

\begin{proof}
To align our notation with \cite{BT10}, write $K=\Bx_i(p)$.
Recall that $f_i$ is concave and satisfies $0\le f_i\le U$ on $K$,
where $U=mT+\eta b/2$. Since $K$ is defined by rational linear
inequalities, it admits a polynomial-time exact membership oracle.

Let $B_2(w,r)$ denote the closed Euclidean ball centered at $w$
with radius $r$. Set $w=\frac b2c$ and $r_0=b/(8m)$.
We first verify that $B_2(w,r_0)\subseteq K$.
Every point $y$ in this ball satisfies
$3b/(8m)\le y_j\le5b/(8m)$ for each coordinate $j$, so
$y\in[\ell,T]^m$ by our choices of $\ell$ and $T$.
Moreover, since $p_{ij}\le1$, we have
$p_i\cdot y\le 5b/8\le b_i$.
Thus, $y\in K$. Again, every $y\in K$ satisfies
$\|y\|_2\le\sqrt m\,T\le mT$, giving $K\subseteq B_2(0,mT)$.

Choose $\theta=\min\left\{\frac14,\frac{\zeta}{4U}\right\}$, $\delta=\min\left\{\theta r_0,\frac{\zeta}{2}\right\}$, $K_\theta=(1-\theta)K+\theta w$. Thus, $K_\theta$ is a slightly contracted copy of $K$.
It contains $B_2(w,(1-\theta)r_0)$ and is contained in
$B_2(0,mT)$. Given a point $y$ if it is in $K_{\theta}$, then there exists some point $y'$ in $K$, such that $y = (1-\theta)y' + \theta w$. Therefore, membership in $K_\theta$ can be checked exactly
by testing whether $(y-\theta w)/(1-\theta)\in K$.

For a compact convex set $C$, write
$C^{+\delta}=\{z:\text{distance from $z$ to $C$}\le\delta\}$
and $C^{-\delta}=\{z:B_2(z,\delta)\subseteq C\}$. We first observe that $K_\theta^{+\delta}\subseteq K$.
Note that, every $z\in K_\theta^{+\delta}$ can be written as
$z=(1-\theta)y+\theta w+e$, for some $y\in K$ and
$\|e\|_2\le\delta$. Since $\delta\le\theta r_0$, the point
$w+e/\theta$ belongs to $K$. Therefore,
$z=(1-\theta)y+\theta(w+e/\theta)\in K$ by convexity.

We now apply the weak convex optimization theorem
\cite[Theorem~4.3.13]{GLS93}, using its neighborhood-domain
formulation \cite[Theorem~2.1 and Remark~2.1]{BT10},
to minimize $-f_i$ over $K_\theta$ with tolerance $\delta$.
Note that $K_\theta$ has an efficient membership
oracle and explicit inner (ball contained inside $K_\theta$) and outer bounds ($K_\theta$ contained in a ball), while $-f_i$ is
convex and efficiently evaluable on
$K_\theta^{+\delta}\subseteq K$. Therefore,
\cite[Theorem~2.1]{BT10} returns a rational $q_i\in K_\theta^{+\delta}$
such that
\[
    f_i(q_i)
    \ge\max_{y\in K_\theta^{-\delta}}f_i(y)-\delta.
\]
In particular, $q_i\in K$, so the returned bundle is exactly
feasible for the original demand problem.

It remains to compare the optimum over $K_\theta^{-\delta}$
with that over $K$. Let $d$ maximize $f_i$ over $K$, and let
$d'=(1-2\theta)d+2\theta w$. We claim that
$d'\in K_\theta^{-\delta}$.
For every $e$ with $\|e\|_2\le\delta$, we have
\[
    d'+e
    =(1-\theta)\left(
        \frac{1-2\theta}{1-\theta}d
        +\frac{\theta}{1-\theta}
          \left(w+\frac e\theta\right)
      \right)+\theta w.
\]
The expression in parentheses is a convex combination of
points in $K$. Hence $d'+e\in K_\theta$, proving the claim. Now, by concavity, nonnegativity, and the bound $f_i(d)\le U$,
\[
    f_i(q_i)
    \ge f_i(d')-\delta
    \ge (1-2\theta)f_i(d)+2\theta f_i(w)-\delta
    \ge f_i(d)-2\theta U-\delta
    \ge f_i(d)-\zeta.
\]
The last inequality follows from
$2\theta U\le\zeta/2$ and $\delta\le\zeta/2$.

Finally, all geometric parameters and required precisions
have polynomial encoding length. The membership and
evaluation procedures run in polynomial time, so the cited
optimization algorithm computes the required rational
bundle in deterministic polynomial time.
\end{proof}

\section{Technical details of the Experiment}\label{exp:sec:technical}

\paragraph{Model.} All personas use Qwen2.5-72B-Instruct~\cite{Qwen25}, with 8-bit (\texttt{Q8\_0}) weight quantization in the GGUF format, run with \texttt{llama.cpp}~\cite{llamacpp} on CPUs. The prompts are encoded with the model's tokenizer and chat template: each persona's prompt consists of its system prompt, followed by the query as the user message and the partial response as the start of the assistant message. The embeddings $e_v$ are the rows of the model's input embedding matrix ($d=8192$), normalized to unit length.

\paragraph{Decoding the next token.} We use temperature $\tau=1.2$. In Line~\ref{exp:line:choose} of \cref{exp:alg:nash-combination}, the two-persona runs (\cref{exp:sec:two}) use nucleus (top-$p$) sampling~\cite{Holtzman20} with $p=0.85$: the next token is sampled from $x^t$ restricted to the smallest set of its most likely tokens whose total probability is at least $0.85$, renormalized. Generation stops at the end-of-turn token \texttt{<|im\_end|>}, which is not part of the response. Every trajectory reported below ended with the end-of-turn token. %As a baseline, \emph{Persona $i$} denotes the same decoding applied to $x^t=p^t_i$, i.e., to the model with persona $i$'s system prompt alone. Since $V_t$ contains persona $i$'s $30$ most likely tokens, with greedy decoding this is standard greedy decoding, in which the temperature plays no role, and with sampling it is standard nucleus sampling at temperature $\tau$, up to the restriction to $V_t$.

\paragraph{Candidate tokens.} The candidate set $V_t$ is the union of the following three sets of tokens
\begin{itemize}[nosep]
\item the $30$ most likely tokens under each persona's distribution $p^t_i$;
\item $20$ ``bridge'' tokens: among the tokens $v$ with $\max_ip^t_i(v)\ge5\cdot10^{-4}$, those whose embeddings have the largest cosine similarity with the average of the personas' mean embeddings $\frac1n\sum_i\bar e(p^t_i)$; and
\item for $n=3$, the most likely token of the average $\frac1n\sum_ip^t_i$ of the personas' full distributions.
\end{itemize}
Thus $|V_t|\le30n+21$; in our runs, $|V_t|$ was at most $62$ for $n=2$ and at most $89$ for $n=3$. Since $|V_t|$ is much smaller than $d$, we replace the vectors $e_v$, $v\in V_t$, by their coordinates in an orthonormal basis of their span, obtained by a QR decomposition. This is an isometry, so it leaves both utilities unchanged.

\paragraph{Solvers.} The convex programs are solved with CVXPY~\cite{CVXPY}: the Nash welfare program for the $\ell_2$ utility with ECOS~\cite{ECOS}, and the program~\eqref{exp:eq:w2-program} with Clarabel~\cite{Clarabel}, with SCS~\cite{SCS} as a fallback.

\end{document}